\documentclass[11pt,letterpaper]{article}
\usepackage[letterpaper,textwidth=6.60in,textheight=9.15in,centering,footskip=28pt]{geometry}
\usepackage{amsmath,amssymb,mathtools,amsthm}
\usepackage{microtype,booktabs,array,enumitem,caption,xcolor,tikz}
\usetikzlibrary{arrows.meta,positioning,calc}
\usepackage[english]{babel}
\usepackage[fixlanguage]{babelbib}
\usepackage{hyperref}
\definecolor{linkblue}{HTML}{173E68}
\definecolor{accent}{HTML}{126566}
\definecolor{umber}{HTML}{974D20}
\hypersetup{pdftitle={Parallel (Delta+1)-Edge Coloring with Near-Linear Work and Polylogarithmic Span},
 pdfsubject={Parallel graph algorithms and edge coloring},pdfauthor={Nairen Cao and Zihui Liu},
 colorlinks=true,linkcolor=linkblue,citecolor=linkblue,urlcolor=linkblue,bookmarksnumbered=true}
\setlist{leftmargin=1.7em,itemsep=2pt,parsep=0pt,topsep=4pt}
\setlist[itemize]{label=$\bullet$}
\newtheorem{theorem}{Theorem}
\newtheorem{lemma}{Lemma}[section]
\newcommand{\EE}{\mathbb E}
\newcommand{\en}{\mathcal E}
\newcommand{\polylog}{\operatorname{polylog}}
\newcommand{\vx}{\mathbf 1}
\newcommand{\norm}[1]{\left\lVert#1\right\rVert}

\begin{document}
% !TeX root = ../Parallel-Edge-Coloring.tex
\begin{center}
  {\LARGE\bfseries Parallel \texorpdfstring{$(\Delta+1)$}{(Delta+1)}-Edge Coloring\\[.22em]
    with Near-Linear Work and Polylogarithmic Span\par}
  \vspace{9pt}
  {\large
  \begin{tabular}{@{}c@{\hspace{3.4em}}c@{}}
    Nairen Cao & Zihui Liu\\[2pt]
    {\small\ttfamily\href{mailto:caonairen@sufe.edu.cn}{caonairen@sufe.edu.cn}} &
    {\small\ttfamily\href{mailto:240320049@fzu.edu.cn}{240320049@fzu.edu.cn}}
  \end{tabular}\par}
  \vspace{4pt}
  {\normalsize Shanghai University of Finance and Economics, Shanghai, China\par}
  \vspace{6pt}
  {\normalsize December 31, 2026\par}
\end{center}

% !TeX root = ../Parallel-Edge-Coloring.tex
\begin{abstract}
Vizing's theorem states that every simple graph with $n$ vertices, $m$ edges,
and maximum degree $\Delta$ admits a proper $(\Delta+1)$-edge coloring.
Assadi et al.\ showed how to find such a coloring sequentially in
$O(m\log\Delta)$ time with high probability.
Recently, Chae et al.\ gave the first parallel algorithm with
polylogarithmic span for arbitrary $\Delta$, using a reduction to
weighted perfect matching. Mohammadi subsequently improved the span.
Both randomized parallel algorithms have polynomial work bounds
that far exceed the best known sequential running time.

We give a randomized CREW PRAM algorithm for $(\Delta+1)$-edge coloring
that uses $\widetilde O(m)$ work and $\polylog(n)$ span with high probability.
For every $\Delta$, the algorithm achieves near-linear work, matching
the best known sequential running time up to polylogarithmic factors.

In the challenging regime of large $\Delta$, we
temporarily remove selected vertices and set aside a collection of
edge-disjoint matchings, reserving one color for each. Constructing these
matchings requires perfect matchings only in unweighted bipartite graphs of
polylogarithmic size. We choose them so that the remaining graph can be split
into bipartite subgraphs using the remaining colors in total. To respect the
degree limit of each subgraph, we solve grounded Laplacian systems to obtain
a fractional assignment of edges to cuts and round it along alternating trails.
We then use the reserved colors both to restore the matchings and to coordinate
recolorings along alternating paths in parallel.
\end{abstract}

% !TeX root = ../Parallel-Edge-Coloring.tex
\section{Introduction}\label{sec:intro}

A proper edge coloring assigns distinct colors to edges that share an
endpoint. Each color class is a matching. For example, if an edge
represents a task that occupies both endpoints for one time step,
the colors specify a schedule in which no vertex has to perform two
tasks at once. A vertex of degree $\Delta$ requires at least $\Delta$
time steps. Vizing's theorem guarantees that $\Delta+1$ suffice for
every simple graph of maximum degree $\Delta$ (see
Diestel~\cite{DBLP:books/daglib/0030488-6}).

The complete graph $K_{2k+1}$ shows how little freedom even this
extra color can leave. A matching contains at most $k$ of its
$k(2k+1)$ edges. Hence we need at least $2k+1=\Delta+1$ colors.
To meet this bound, every color must appear on exactly $k$ edges.
Each color misses exactly one vertex, and each vertex misses
exactly one color.

The best known sequential algorithm is already nearly optimal.
For a graph with $n$ nonisolated vertices and $m$ edges,
Assadi et al.~\cite{DBLP:conf/stoc/AssadiBBCS025} gave a randomized
algorithm that finds a $(\Delta+1)$-edge coloring in $O(m\log\Delta)$
time with high probability. Writing down the color of each edge takes
$\Omega(m)$ time, so the algorithm is within a logarithmic factor of
optimal. A natural next question is how much faster we can find a
coloring by working on many edges at once.

\paragraph{The difficulty of parallel edge coloring.}
In parallel, we aim to shorten the longest chain of dependent
operations, the \emph{span}, while keeping the total number of operations,
the \emph{work}, close to the sequential running time. To see where the
dependencies arise, consider an edge whose endpoints have no free color
in common. Making a color available can require exchanging two colors
along a path~\cite{DBLP:journals/ipl/MisraG92}. Such a path can
extend far beyond the endpoints. A change made for one edge may therefore
invalidate a choice made for a distant edge.

Processing the edges one at a time incurs a large span. Searching for all
the paths at once can instead lead to many searches through the same
colored edges. An efficient parallel algorithm must both coordinate the
changes and limit the work spent finding them.

\paragraph{Previous work and the remaining gap.}
Karloff and Shmoys~\cite{DBLP:journals/jal/KarloffS87} achieved
polylogarithmic span for graphs of polylogarithmic maximum degree.
Subsequent improvements by Khuzman and Elkin~\cite{DBLP:conf/spaa/KhuzmanE26}
and Fineman and Mohammadi~\cite{DBLP:journals/corr/abs-2609-35693}
also give near-linear work in this regime. The polynomial dependence
of their bounds on $\Delta$ limits the benefit on high-degree graphs.
Giliberti et al.~\cite{CoRR:abs-2611-38343} obtained the first sublinear
span bound for every $\Delta$, at the cost of using $O(n^3\Delta)$ processors.

Recently, Chae et al.~\cite{CoRR:abs-2612-22370} obtained polylogarithmic
span for arbitrary $\Delta$. They reduced the problem of extracting
entire color classes to weighted perfect matching, placing
$(\Delta+1)$-edge coloring in $\mathsf{RNC}$. Mohammadi%
~\cite{CoRR:abs-2612-33606} improved the randomized span to
$O(\log^6 n(\log\log n)^3)$. The polynomial work bounds for these
algorithms remain much larger than the near-linear sequential bound.

A different tradeoff in Mohammadi's work explains the remaining gap.
His deterministic algorithm uses $\widetilde O(m\min\{\Delta,\sqrt n\})$
work and $\widetilde O(\min\{\Delta,\sqrt n\})$ span. This reduces the
work substantially, but both bounds still depend on $\Delta$ up to
$\sqrt n$. Mohammadi~\cite{CoRR:abs-2612-33606} asked whether low
work and polylogarithmic span can be achieved simultaneously for arbitrary
maximum degree. The sequential bound of Assadi et al.\ suggests the
following quantitative form of this question.
\begin{quote}
\itshape Can we compute a $(\Delta+1)$-edge coloring of every simple graph
with near-linear work and polylogarithmic span?
\end{quote}

\subsection{Our results}\label{sec:result}

We answer this question in the affirmative.

\begin{theorem}\label{thm:main}
There is a randomized CREW PRAM algorithm that, given a simple undirected
graph with $n$ nonisolated vertices, $m$ edges and maximum degree $\Delta$, computes
a proper $(\Delta+1)$-edge coloring using $\widetilde O(m)$ work and
$\polylog(n)$ span with high probability.
\end{theorem}

As Table~\ref{tab:comparison} shows, the improvement is in the work
needed to achieve polylogarithmic span. For every maximum degree,
the work matches the sequential running time up to polylogarithmic
factors.

% !TeX root = ../Parallel-Edge-Coloring.tex
\begin{table}[h]
\centering
\caption{Selected bounds for parallel $(\Delta+1)$-edge coloring of simple graphs.
When only time and processor bounds are given, we use their product to bound work.
The notation $\widetilde O$ hides polylogarithmic factors in $n$.}
\label{tab:comparison}
\small
\setlength{\tabcolsep}{3pt}
\renewcommand{\arraystretch}{1.17}
\begin{tabular*}{\linewidth}{@{\extracolsep{\fill}}llcc@{}}
\toprule
Algorithm & Type & Work & Span\\
\midrule
Khuzman and Elkin~\cite{DBLP:conf/spaa/KhuzmanE26} & Det. & $\widetilde O(m\Delta^5)$ & $\widetilde O(\Delta^4)$\\
Fineman and Mohammadi~\cite{DBLP:journals/corr/abs-2609-35693} & Det. & $\widetilde O(m\Delta^3)$ & $\widetilde O(\Delta^3)$\\
Fineman and Mohammadi~\cite{DBLP:journals/corr/abs-2609-35693} & Rand. & $\widetilde O(m\Delta^2)$ & $\widetilde O(\Delta^2)$\\
Giliberti et al.~\cite{CoRR:abs-2611-38343} & Det. & $\widetilde O(n^3\Delta\min\{\Delta,\sqrt n\})$ & $\widetilde O(\min\{\Delta,\sqrt n\})$\\
Chae et al.~\cite{CoRR:abs-2612-22370} & Rand. & $n^{O(1)}$ & $\polylog(n)$\\
Chae et al.~\cite{CoRR:abs-2612-22370,CoRR:abs-2612-33606} & Det. & $n^{O(\log^2 n)}$ & $\polylog(n)$\\
Mohammadi~\cite{CoRR:abs-2612-33606} & Det. & $\widetilde O(m\min\{\Delta,\sqrt n\})$ & $\widetilde O(\min\{\Delta,\sqrt n\})$\\
Mohammadi~\cite{CoRR:abs-2612-33606} & Det. & $n^{O(\log^2 n)}$ & $O(\log^7 n)$\\
Mohammadi~\cite{CoRR:abs-2612-33606} & Rand. & $n^{O(1)}$ & $O(\log^6 n(\log\log n)^3)$\\
\midrule
\textbf{This paper (Theorem~\ref{thm:main})} & Rand. & $\widetilde O(m)$ & $\polylog(n)$\\
\bottomrule
\end{tabular*}
\end{table}

\subsection{Technical contributions}\label{sec:contributions}

To achieve the bounds of Theorem~\ref{thm:main}, we need to color
many edges at once without repeatedly searching the same parts of
the graph. Our starting point is to choose which edges to color
last. We first partition a subgraph of $G$ into bipartite graphs
and color them independently. We then extend this partial coloring
to all of $G$. The colors we use in the first stage determine which
edges we can handle together in the second.

To see why, recall the classical sequential approach to Vizing's
theorem~\cite{DBLP:journals/ipl/MisraG92}. If some color is unused
at both endpoints of an uncolored edge, we can use it immediately.
Otherwise, we may be able to free a common color by exchanging two
colors along a maximal path on which they alternate. The algorithm
then chooses its next step using the updated coloring.

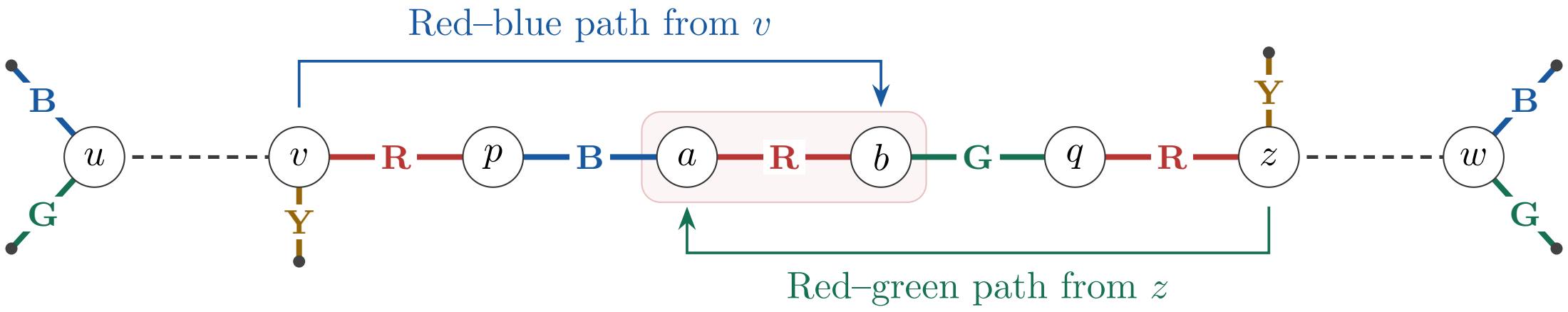
\begin{figure}[h]
\centering
\definecolor{tcRed}{HTML}{B73532}
\definecolor{tcBlue}{HTML}{1858A0}
\definecolor{tcGreen}{HTML}{167053}
\definecolor{tcGold}{HTML}{976609}
\begin{tikzpicture}[x=1cm,y=1cm,>=Stealth,font=\small,
  vert/.style={circle,draw=black!78,fill=white,inner sep=0pt,minimum size=5.6mm},
  end/.style={circle,fill=black!74,inner sep=0pt,minimum size=3.2pt},
  ink/.style={line width=1.5pt,line cap=round},
  lab/.style={fill=white,inner sep=1.5pt,font=\footnotesize\bfseries},
  route/.style={line width=.7pt,->}]
\foreach \x/\name in {0/u,1.9/v,3.7/p,5.5/a,7.3/b,9.1/q,10.9/z,12.8/w}
  \coordinate (\name) at (\x,0);
\draw[rounded corners=5pt,draw=tcRed!30,fill=tcRed!5]
  (5.08,-.42) rectangle (7.72,.42);
\draw[densely dashed,black!77,line width=.96pt] (u)--(v) (z)--(w);
\foreach \l/\r/\cc/\letter in {v/p/tcRed/R,p/a/tcBlue/B,a/b/tcRed/R,
                               b/q/tcGreen/G,q/z/tcRed/R}
  \draw[ink,\cc] (\l)--node[lab,text=\cc]{\letter}(\r);
\foreach \l/\x/\y/\cc/\letter in {u/-.77/.85/tcBlue/B,u/-.77/-.85/tcGreen/G,
  v/1.9/-.97/tcGold/Y,z/10.9/.97/tcGold/Y,
  w/13.57/.85/tcBlue/B,w/13.57/-.85/tcGreen/G}
  \draw[ink,\cc] (\l)--node[lab,pos=.62,text=\cc]{\letter}(\x,\y) node[end]{};
\foreach \name in {u,v,p,a,b,q,z,w} \node[vert] at (\name) {$\name$};
\draw[route,tcBlue] (1.9,.46)--(1.9,.89)--node[above=1pt]
  {Red--blue path from $v$}(7.3,.89)--(7.3,.46);
\draw[route,tcGreen] (10.9,-.46)--(10.9,-.89)--node[below=1pt]
  {Red--green path from $z$}(5.5,-.89)--(5.5,-.46);
\end{tikzpicture}
\caption{Two valid exchanges that conflict. Dashed edges are
uncolored. Red is missing at $u$ and $w$. Exchanging red and blue
on $vpab$ frees red at $v$ for $uv$. Exchanging red and green on
$zqba$ frees red at $z$ for $wz$. The first exchange would color
$ab$ blue, the second green. The letters R, B, G and Y denote
red, blue, green and yellow.}
\label{fig:tc-conflict}
\end{figure}

In parallel, we would like to plan many such exchanges using the
same partial coloring. Two exchanges, however, can prescribe
different colors for the same edge, even when the uncolored edges
are far apart (Figure~\ref{fig:tc-conflict}). Even finding the
paths can be expensive if many searches traverse the same edges.

Both difficulties suggest organizing the computation by pairs of
colors. For any fixed pair, the edges of those colors form paths
and even cycles. We can find these components once and decide which
of them to recolor. Disjoint pairs can be processed independently.
Thus, if the exchanges use \emph{identical or disjoint pairs of
colors}, a single computation per component suffices, and each
colored edge participates in at most one computation.

\paragraph{Reserving colors for the extension.}
The difficulty is that the colors missing at the endpoints of an
edge determine which exchanges are useful. We can influence these
choices because we construct the partial coloring ourselves.
We hold back some colors and introduce them in groups during the
extension. At a vertex that uses a new color and lacks an old one,
exchanging the two colors along the alternating path starting
there frees the new color. Coordinating these changes at many
endpoints lets us use a common collection of disjoint pairs for
the final exchanges.

Reserving $w$ colors leaves only $\Delta+1-w$ for the first stage.
For $w\ge 2$, this is already too few at a vertex of degree
$\Delta$. We therefore set aside a matching for each reserved
color. A matching reduces the initial degree by one at each vertex
it covers. At a vertex it misses, the benefit comes later. When
we put back the matching in its reserved color, that vertex gains
a color without receiving another edge.

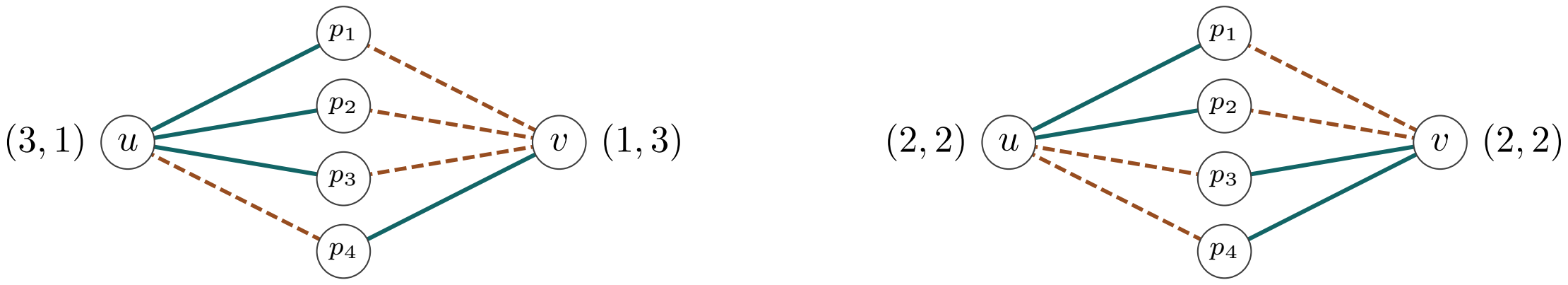
\begin{figure}[htbp]
\centering
\begin{tikzpicture}[x=1cm,y=1cm,font=\small,
  pt/.style={circle,draw=black!75,fill=white,minimum size=5mm,inner sep=0pt},
  one/.style={line width=1.12pt,accent},
  two/.style={line width=1.04pt,umber,dash pattern=on 3.2pt off 1.4pt}]
\foreach \offset/\limit/\lefta/\leftb in {0/3/3/1,8.25/2/2/2}{
  \begin{scope}[xshift=\offset cm]
  \coordinate (u) at (-2.02,0);
  \coordinate (v) at (2.02,0);
  \foreach \i in {1,...,4}{
    \coordinate (p\i) at (0,{(2.5-\i)*.68});
    \ifnum\i>\limit
      \draw[two] (u)--(p\i); \draw[one] (p\i)--(v);
    \else
      \draw[one] (u)--(p\i); \draw[two] (p\i)--(v);
    \fi
  }
  \foreach \i in {1,...,4} \node[pt] at (p\i) {$\scriptstyle p_{\i}$};
  \node[pt] at (u) {$u$}; \node[pt] at (v) {$v$};
  \node[anchor=east] at (-2.27,0) {$(\lefta,\leftb)$};
  \node[anchor=west] at (2.27,0) {$(\leftb,\lefta)$};
  \ifnum\limit=3
    \node at (0,-1.67) {(a) $3+3=6$ colors};
  \else
    \node at (0,-1.67) {(b) $2+2=4$ colors};
  \fi
  \end{scope}
}
\end{tikzpicture}
\caption{Two partitions of the same graph of maximum degree four.
The ordered pairs give the degrees in the solid and dashed parts.
In (a) the maxima occur at different vertices, so disjoint palettes
require six colors. In (b) switching the parts of $up_3$ and $vp_3$
reduces both maxima to two while preserving the counts at $p_3$.}
\label{fig:tc-split}
\end{figure}

\paragraph{Dividing the remaining colors among bipartite graphs.}
It remains to color the initial subgraph with the reduced palette.
A bipartite graph can be edge-colored in parallel with as many
colors as its maximum degree~\cite{DBLP:journals/tc/LevPV81}.
Thus we can color several bipartite parts independently using
disjoint sets of colors. The cost is the \emph{sum} of their
maximum degrees. Since different vertices can attain these maxima,
even a small imbalance can take us beyond the available number of
colors (Figure~\ref{fig:tc-split}).

We fix the number of colors for each part in advance. The challenge
is to meet the resulting degree limits at both endpoints of every
edge. Moving an edge to correct an imbalance at one vertex can
create another imbalance at the other. Such changes are particularly
difficult in a dense region where nearly every vertex needs every
color and few edges leave the region.

In such a region, temporarily removing a vertex reduces the degree
of each remaining neighbor by one without costing a color. We call
the vertices we remove \emph{centers}. The resulting freedom lets
us balance many vertices simultaneously. We first divide each
edge fractionally between two eligible parts, use flows to adjust
the degree counts, and round the assignment to put each edge in
one part.

\paragraph{Choosing the centers and matchings together.}
The reserved matchings already have colors assigned to them.
Every other edge left out of the initial coloring is incident to
a center. Recoloring at a center can change which of its incident
edges is uncolored. We therefore need a spare color even at a
neighbor whose edge to the center is already colored. If a neighbor
would otherwise have none, we arrange for a matching that misses
it to return at the same time as the edge to the center.

This is why we choose the centers and matchings together. The
centers must enable a partition using just $\Delta+1-w$ colors,
and the matchings must make the other $w$ colors available at
the vertices where the extension needs them.

\subsection{Additional related work}\label{sec:related}

\paragraph{Sequential algorithms.}
Vizing's proof yields an algorithm that extends a partial coloring
one edge at a time in $O(mn)$ total time~\cite{DBLP:journals/ipl/MisraG92}.
The $\widetilde O(m\sqrt n)$ bound obtained independently by Arjomandi
and by Gabow et al.\ stood for four decades~\cite{DBLP:conf/stoc/AssadiBBCS025}.
Randomized algorithms improved this bound to $\widetilde O(n^2)$ on
dense graphs~\cite{DBLP:conf/soda/Assadi25} and
$\widetilde O(mn^{1/4})$ on general graphs~\cite{DBLP:conf/soda/BhattacharyaCSZ25}.
After their $O(m\log\Delta)$ randomized algorithm, Assadi et al.%
~\cite{DBLP:conf/soda/AssadiBBCS026} gave a deterministic
$m^{1+o(1)}$-time algorithm.

\paragraph{Parallel algorithms.}
Karloff and Shmoys~\cite{DBLP:journals/jal/KarloffS87} achieved
polylogarithmic span for polylogarithmic $\Delta$. Liang et al.%
~\cite{DBLP:journals/jpdc/LiangSH96} subsequently studied parallel
updates to an edge coloring. Khuzman and Elkin~\cite{DBLP:conf/spaa/KhuzmanE26}
obtained $\widetilde O(\Delta^4)$ span. Fineman and Mohammadi%
~\cite{DBLP:journals/corr/abs-2609-35693} improved this to
$\widetilde O(\Delta^3)$ deterministically and $\widetilde O(\Delta^2)$
with randomization. These span bounds all depend on $\Delta$ and
become large as the maximum degree grows. Giliberti et al.~\cite{CoRR:abs-2611-38343}
obtained the first sublinear span bound for every maximum degree.
They set aside a small set of vertices and restored their incident
edges after coloring the rest of the graph, achieving
$\widetilde O(\min\{\Delta,\sqrt n\})$ span with $O(n^3\Delta)$ processors.

Recently, Chae et al.~\cite{CoRR:abs-2612-22370} and Mohammadi%
~\cite{CoRR:abs-2612-33606} obtained polylogarithmic span for every
maximum degree. Both works give randomized algorithms with
polynomial work and deterministic algorithms with quasipolynomial
work. Table~\ref{tab:comparison} records the resulting tradeoffs.

\paragraph{Larger palettes.}
Allowing more colors changes the dependence on $\Delta$.
Khuzman and Elkin~\cite{DBLP:conf/spaa/KhuzmanE26}
quantify how the cost depends on the number of extra colors.
With $\Delta+\mu$ colors, $1\le\mu<\Delta$, their deterministic
algorithm uses $O(m\Delta/\mu)$ processors for $O((\Delta/\mu)^4\log^4 n)$
steps. Taking $\mu=1$ gives the first bound in Table~\ref{tab:comparison}.
With $\Delta+O(\sqrt{\Delta\log n})$ colors, Ghaffari and Grunau%
~\cite{DBLP:conf/stoc/0001G24a} achieve near-linear
work and polylogarithmic span deterministically.

\paragraph{Other computational models.}
In online edge coloring, decisions are irrevocable. For known $n$ and
$\Delta=\omega(\log n)$,
Blikstad et al.~\cite{DBLP:conf/focs/BlikstadSVW25} use $(1+o(1))\Delta$
colors deterministically. W-streaming permits delayed output with limited
memory. Chechik et al.~\cite{DBLP:conf/icalp/ChechikC025} use
$\widetilde O(n)$ space and $\widetilde O(\Delta^{4/3+\eta})$ colors in one
deterministic pass for any fixed $\eta>0$.

For a fixed degree bound $\Delta$, Christiansen~\cite{DBLP:conf/soda/Christiansen26}
maintains a $(\Delta+1)$-edge coloring deterministically in
$(\Delta+1)^{\widetilde O(\sqrt{\log n})}$ worst-case time per insertion
or deletion. In distributed models, coordinating recolorings incurs a
communication cost. Bernshteyn and Dhawan~\cite{DBLP:journals/jctb/BernshteynD25}
and Brandt et al.~\cite{DBLP:conf/wdag/BrandtNN26} achieve
deterministic $(\Delta+1)$-edge coloring in $\operatorname{poly}(\Delta,\log n)$
rounds in LOCAL and CONGEST, respectively.

\subsection{Paper organization}

Section~\ref{sec:overview} explains the four steps of the algorithm.
After the preliminaries in Section~\ref{sec:prelim},
Section~\ref{sec:framework} gives the complete algorithmic framework,
including the conditions needed to color the remaining graph and
those needed to extend its coloring. Sections~\ref{sec:core}--\ref{sec:finish}
develop the framework one part at a time. Section~\ref{sec:core} gives
the coloring procedure used in both the first and third steps.
Section~\ref{sec:reserve} locates the dense subgraphs and constructs
the centers and matchings that make the second application possible.
Section~\ref{sec:finish} extends the coloring, analyzes the work and
span, and proves Theorem~\ref{thm:main}. Section~\ref{sec:conclusion}
discusses further directions. The appendices contain the supporting
proofs and parameter estimates.
%
% !TeX root = ../Parallel-Edge-Coloring.tex
\section{Technique overview}\label{sec:overview}

The choice of centers links the two stages of
Section~\ref{sec:contributions}. Removing a center lowers the
degree of each remaining neighbor without using a color, which
helps us partition the graph. Yet if many centers share a
neighbor, their edges compete for colors there during the
extension. We must therefore place centers where they help most
while keeping the number of centers in each neighborhood small.

For polylogarithmic $\Delta$, existing algorithms already give the
desired bounds~\cite{DBLP:journals/corr/abs-2609-35693,CoRR:abs-2612-33606}.
For large $\Delta$, let $C$ be the set of centers and $F$ the union
of $w$ edge-disjoint matchings, each with its own reserved color.
Write
\[
       J=G-F,\qquad H=J-C,\qquad d=\Delta+1-w.
\]
Once we color $H$ with $d$ colors, the edges of $F$ can return in
their reserved colors. Only the edges of $J$ incident to centers
still need colors.

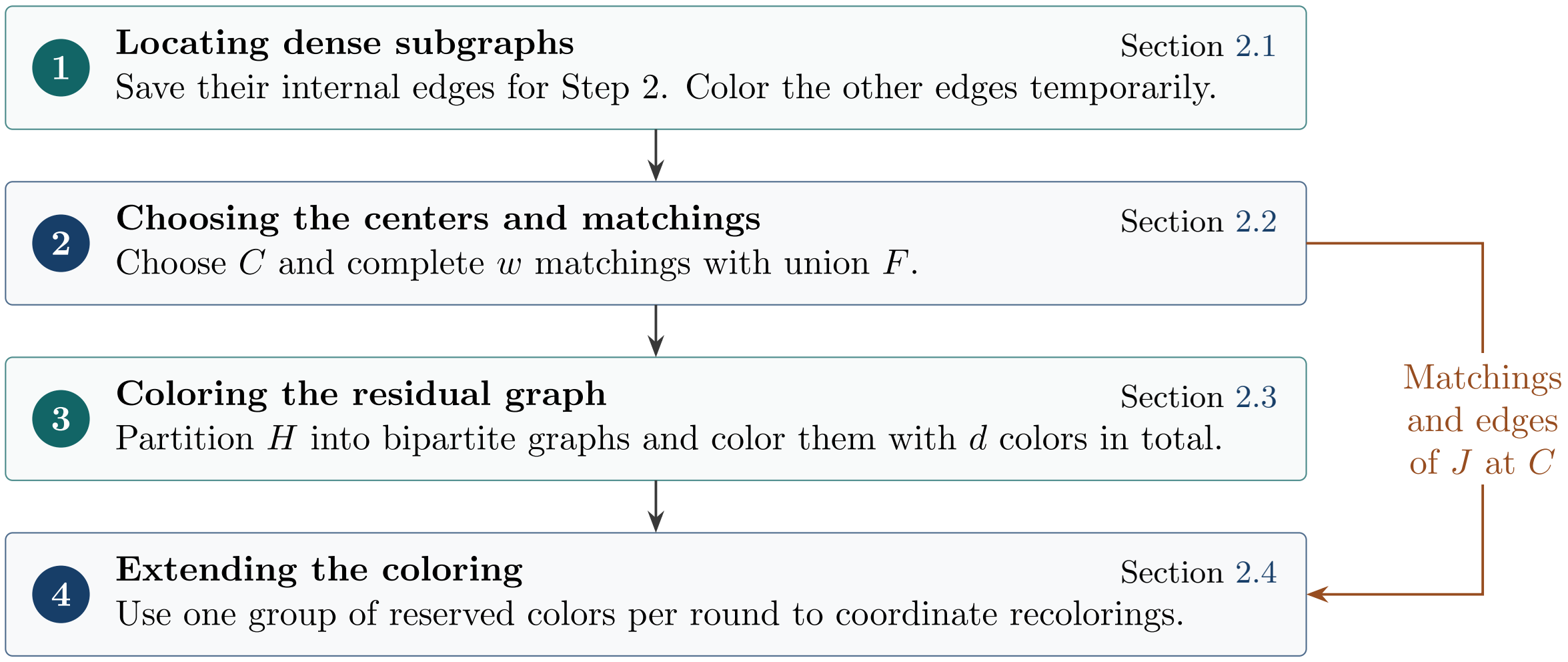
\begin{figure}[htbp]
\centering
\begin{tikzpicture}[x=1cm,y=1cm,>=Stealth,font=\small,
  line/.style={->,line width=.72pt,draw=black!78},
  heading/.style={anchor=west,inner sep=0pt,font=\small\bfseries},
  body/.style={anchor=west,inner sep=0pt},
  sec/.style={anchor=east,font=\footnotesize,inner sep=0pt}]
\foreach \y/\num/\col in {0/1/accent,-1.74/2/linkblue,-3.48/3/accent,-5.22/4/linkblue}{
  \draw[draw=\col!75,fill=\col!3,rounded corners=2pt] (0,\y+.61) rectangle (12.9,\y-.61);
  \node[circle,fill=\col,text=white,font=\small\bfseries,inner sep=0pt,minimum size=5.7mm] at (.55,\y) {\num};
}
\node[heading] at (1.08,.225) {Locating dense subgraphs};
\node[sec] at (12.62,.225) {Section~\ref{ov:temp}};
\node[body] at (1.08,-.215) {Save their internal edges for Step 2. Color the other edges temporarily.};
\node[heading] at (1.08,-1.515) {Choosing the centers and matchings};
\node[sec] at (12.62,-1.515) {Section~\ref{ov:reserve}};
\node[body] at (1.08,-1.955) {Choose $C$ and complete $w$ matchings with union $F$.};
\node[heading] at (1.08,-3.255) {Coloring the residual graph};
\node[sec] at (12.62,-3.255) {Section~\ref{ov:residual}};
\node[body] at (1.08,-3.695) {Partition $H$ into bipartite graphs and color them with $d$ colors in total.};
\node[heading] at (1.08,-4.995) {Extending the coloring};
\node[sec] at (12.62,-4.995) {Section~\ref{ov:extension}};
\node[body] at (1.08,-5.435) {Use one group of reserved colors per round to coordinate recolorings.};
\foreach \y in {0,-1.74,-3.48}{\draw[line] (6.45,\y-.61)--(6.45,\y-1.13);}
\draw[line,draw=umber] (12.9,-1.74)--(14.65,-1.74)--(14.65,-5.22)--(12.9,-5.22);
\node[align=center,fill=white,text=umber,inner sep=3pt,font=\small] at (14.65,-3.48)
  {Matchings\\and edges\\of $J$ at $C$};
\end{tikzpicture}
\caption{The algorithm for large $\Delta$. In Step~1 we use
Lemma~\ref{lem:core} to obtain partial matchings. In Step~3 we use
it to obtain the coloring that we extend to $G$.}
\label{fig:framework}
\end{figure}

The first two steps of Figure~\ref{fig:framework} determine $C$
and $F$ together. We set aside the internal edges of dense regions
and temporarily color the other edges to see which vertices still
need partners. We can then choose the centers and complete the
matchings inside the regions. The last two steps color $H$ and
extend its coloring to $G$.

% !TeX root = ../Parallel-Edge-Coloring.tex

\subsection{Locating dense subgraphs}\label{ov:temp}

To see where a center helps, consider dividing the $d$ colors
among bipartite parts of $H$. Every part must use its full
allotment at a vertex of degree $d$. At a vertex $v$ of smaller
degree, the $d-\deg_H(v)$ unused positions provide \emph{slack}
that can absorb local changes when we round a fractional assignment
of edges to parts. A vertex with no slack relies on its neighbors
for this flexibility, so Lemma~\ref{lem:core} requires each
degree-$d$ vertex to have at least $d/2$ neighbors of smaller degree.

For a set of vertices, outgoing edges provide a second way to
adjust the counts. Reassigning an internal edge can correct the
count at one endpoint while upsetting it at the other, whereas
an outgoing edge affects just one vertex in the set. The lemma
requires the total slack plus the number of outgoing edges to be
large for sets of size between $d/2$ (rounded up) and a
polylogarithmic multiple of this lower bound
(Section~\ref{sec:two-calls}).

A set can fail this test only if its internal edges occupy nearly
all the available positions. Placing a center in such a dense set
excludes the set from the test in $H$. To handle overlapping
sets, we find disjoint dense subgraphs, called \emph{patches},
so that every set at risk contains almost all of some patch.
Choosing enough centers in that patch ensures that at least one
lies in the set.

We grow regions from sampled neighborhoods and split them along
sparse cuts. To keep the cut searches within the work bound,
we use star contraction~\cite{DBLP:conf/focs/ApersEGLMN22} to
reduce each search to a graph of polylogarithmic size.

We save the \emph{internal} edges of each patch for completing the
matchings. These are either all induced edges or the edges between
two specified sides. The remaining \emph{exterior} edges need only
a temporary coloring, so we can use extra colors to give every
vertex enough slack to apply Lemma~\ref{lem:core}.

\subsection{Choosing the centers and matchings}\label{ov:reserve}

To leave room for the uncolored edges at centers, we require
$\Delta(J)\le d$ even before removing $C$. Each vertex of degree
$\Delta$ must therefore belong to at least $\Delta-d=w-1$
matchings. The odd complete graph in the introduction shows why
we must allow one matching to miss such a vertex.

\begin{figure}[htbp]
\centering
\begin{tikzpicture}[x=1cm,y=1cm,>=Stealth,font=\small,
 v/.style={circle,draw=black!80,fill=white,minimum size=5mm,inner sep=0pt},
 endpt/.style={fill=black!75,circle,inner sep=0pt,minimum size=3.1pt},
 lab/.style={fill=white,inner sep=1pt,font=\footnotesize},
 spine/.style={line width=.9pt,line cap=round}]
\foreach \shift/\stage in {0/1,5.45/2,10.9/3}{
 \begin{scope}[xshift=\shift cm]
  \coordinate (p) at (0,.35);
  \foreach \xx/\cc in {-1.8/1,-.61/2,.61/3,1.8/4}{
    \node[endpt] (e\cc) at (\xx,-.97) {};
    \ifnum\stage=1
      \draw[spine,black!60] (p)--(e\cc);
    \else
      \draw[spine,accent] (p)--node[lab,pos=.61,text=accent] {$\cc$} (e\cc);
    \fi
  }
  \ifnum\stage=1
    \draw[spine,umber] (p)--node[lab,right,text=umber] {$M_1$} (0,1.49);
    \node[v,draw=umber] at (0,1.49) {$x$};
    \node at (0,-1.45) {(a) $v$ has degree five in $G$};
  \fi
  \ifnum\stage=2
    \node[align=center,text=accent] at (0,1.25) {All four colors\\are used at $v$};
    \node at (0,-1.45) {(b) $H$ uses colors $1$--$4$};
  \fi
  \ifnum\stage=3
    \draw[spine,umber] (p)--node[lab,right,text=umber] {$5$} (0,1.49);
    \node[v,draw=umber] at (0,1.49) {$x$};
    \node at (0,-1.45) {(c) Color $6$ is missing at $v$};
  \fi
  \node[v] at (p) {$v$};
 \end{scope}
}
\foreach \xx in {2.1,7.55}{\draw[->,black!70,thick] (\xx,0)--++(1.23,0);}
\end{tikzpicture}
\caption{The degree identity illustrated with $\Delta=5$ and $w=2$. Here $x$ is a center,
$xv$ belongs to $M_1$, and $M_2$ misses $v$. The other four edges at $v$
belong to $H$. Releasing both matchings gives $v$ two more colors and
only one more edge.}
\label{fig:counts}
\end{figure}
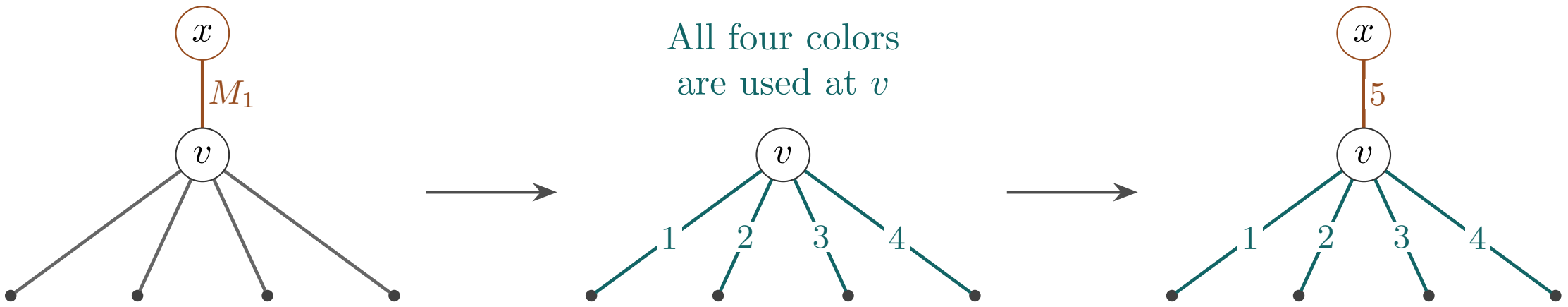

Recoloring at a center $x$ can change which edge is uncolored,
so a neighbor $v$ needs a spare color as soon as $xv$ appears.
If $\deg_J(v)=d$, the degree bound alone gives no spare color.
We therefore return matchings in groups, so that the matching
containing $xv$ can return alongside one that misses $v$. Together
they add two colors but only one edge at $v$ (Figure~\ref{fig:counts}).

% !TeX root = ../Parallel-Edge-Coloring.tex

We first \emph{select the exterior edges}. If a temporary color
class misses many high-degree vertices in one neighborhood, they
may compete for the same few partners. We therefore balance the
classes by exchanging colors along alternating paths before
sampling $w$ of them.

Next we \emph{choose the centers}. We sample candidates in each
patch and discard those with too many others within distance two,
so we can process the centers in a few parallel batches.
To choose partners for the survivors inside the patch, we remove
their edges from the sampled matchings. We then use short
alternating paths to repair gaps in coverage outside the patches.

In an induced patch we keep all survivors, with at most one
vertex left unmatched per matching because of parity. A bipartite
patch requires one refinement. Each internal matching edge covers
one vertex per side, so we want the centers' internal neighbors
on the side with fewer unmatched vertices in total. Since repairs
can change these totals, we wait until the repairs are complete
and keep the candidates on the side with the larger total.
Two-color exchanges~\cite{DBLP:journals/jgaa/ShiouraY10} then
limit the excess on the neighbors' side to one per matching.

Finally, we \emph{complete the matchings}. For a neighbor $v$ with
$\deg_J(v)=d$, we must put the edges from centers to $v$ in
different matchings, all in the same group as the matching that
misses $v$. A cyclic shift within the group avoids conflicts
at both ends. If matching $i$ misses $v$, we assign $xv$ to
matching $i+j_x$. Distinct nonzero shifts $j_x$ separate the centers at
$v$, while a fixed shift preserves distinct indices at $x$.
We choose $v$ so that these matchings are free there and no
exterior edge joins it to a center. The remaining edges of the
matchings can now be found in parallel on
bipartite graphs of polylogarithmic size%
~\cite{DBLP:journals/siamcomp/HopcroftK73}.

Section~\ref{sec:residual} shows that few vertices in each
neighborhood still have degree $d$ and that the sets surviving
in $H$ retain enough slack and outgoing edges. Thus $H$ satisfies
both conditions of Lemma~\ref{lem:core}.

\subsection{Coloring the residual graph}\label{ov:residual}

We now apply Lemma~\ref{lem:core} with exactly $d$ colors, divided
among $\polylog(n)$ random cuts. Assigning each edge to a cut it
crosses makes every part bipartite. The difficulty is to keep the
degree at every vertex within each cut's allotment.

\begin{figure}[htbp]
\centering
\begin{tikzpicture}[x=1cm,y=1cm,>=Stealth,font=\small,
 chosen/.style={circle,fill=accent,text=white,inner sep=1pt,minimum size=16pt},
 dropped/.style={circle,draw=black!55,inner sep=1pt,minimum size=16pt},
 amt/.style={fill=white,inner sep=1pt,font=\footnotesize}]
\begin{scope}
\node[font=\small\bfseries] at (0,1.18) {An edge keeping $j$ and $k$};
\node[dropped] (i) at (-2.05,.10) {$i$};
\node[chosen] (j) at (0,.57) {$j$};
\node[chosen] (k) at (0,-.37) {$k$};
\node[dropped] (l) at (2.05,.10) {$l$};
\foreach \from/\to in {i/j,i/k,l/j,l/k}
 \draw[->,line width=.7pt,linkblue] (\from)--node[amt] {$1/8$} (\to);
\node at (0,-1.04) {$i$ transfers $1/8$ to $j$.};
\end{scope}
\begin{scope}[xshift=7.6cm]
\node[font=\small\bfseries] at (0,1.18) {An edge keeping $i$ and $j$};
\node[chosen] (i2) at (-1.68,.1) {$i$};
\node[chosen] (j2) at (1.68,.1) {$j$};
\draw[->,line width=.85pt,umber] (j2)--node[above,font=\footnotesize] {correction} (i2);
\node[below=3pt of i2] {$1/2+\delta$};
\node[below=3pt of j2] {$1/2-\delta$};
\node at (0,-1.04) {We may shift mass from $j$ to $i$.};
\end{scope}
\end{tikzpicture}
\caption{Each edge starts with four equal shares. On the left the two discarded
shares are split equally. On the right both labels remain available. The amount
$\delta$ depends on the required counts at both endpoints.}
\label{fig:pair}
\end{figure}
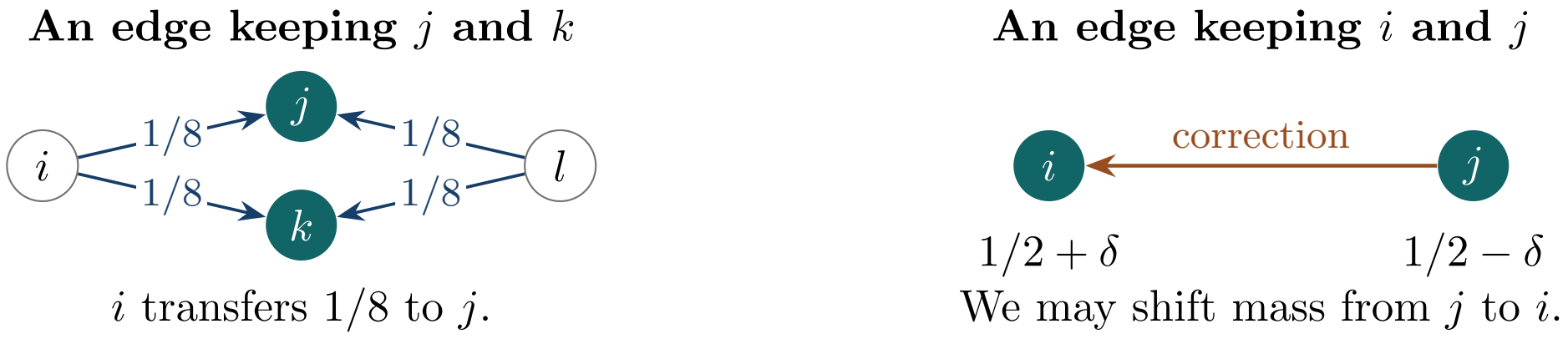

A fractional assignment proportional to the allotments meets
the degree limits but gives edges shares in cuts they do not
cross. Each edge therefore keeps two random cuts it crosses
and divides its other shares between them. This lets us correct
imbalances one pair at a time, since shifting shares on edges
that kept the pair leaves all other cuts unchanged
(Figure~\ref{fig:pair}).

% !TeX root = ../Parallel-Edge-Coloring.tex

Both endpoints must agree on how much of an edge's share to
move. To turn these adjustments into a flow problem, observe
that increasing the share in cut $i$ raises both endpoint counts
equally. Since the edge crosses the cut, reversing signs on one
side converts these increases into equal inflow and outflow.
Edges to a common auxiliary vertex let vertices with slack
absorb or supply flow.

After rounding the target counts to integers, we seek a flow whose net
inflow at each vertex equals the required signed adjustment.
Expressing each edge's flow as the difference of its endpoint
potentials and fixing the auxiliary potential at zero gives
one grounded Laplacian system per pair%
~\cite{DBLP:conf/spaa/SachdevaZ23}.

No edge can give up more than its available share. To limit the
initial imbalances, we pair vertices along short paths in a
sampled spanning tree and place partners on opposite sides of
each cut so their contributions partially cancel.

To show that enough edges survive sampling to carry the flow,
we use a \emph{double cover} with one copy of each vertex on
each side and a common auxiliary vertex. Each edge joins opposite
sides in both possible ways, so keeping the copy on each vertex's
chosen side retains exactly the crossing edges. This representation,
as in Chae et al.~\cite{CoRR:abs-2612-22370}, lets us use the
neighborhood and cut conditions to bound the corrections after
sampling.

Finally, we round shares alternately up and down along trails so
the changes cancel at each vertex whose count must be preserved%
~\cite{DBLP:conf/swat/DoerrFKO06,DBLP:journals/jacm/GandhiKPS06}.
The same procedure recursively splits each bipartite part into
matchings, giving a $d$-edge coloring of $H$.

\subsection{Extending the coloring}\label{ov:extension}

To separate local recolorings, we join centers at distance at most
two and repeatedly remove a maximal independent set%
~\cite{DBLP:journals/siamcomp/Luby86} as the next batch.
The bound on nearby candidates gives $\polylog(n)$ batches,
each with disjoint closed neighborhoods. For each batch we insert
the edges of $J$ from its centers to $H$ and earlier centers,
leaving these edges uncolored.

\begin{figure}[htbp]
\centering
\begin{tikzpicture}[x=1cm,y=1cm,>=Stealth,font=\small,
 v/.style={circle,draw=black!75,fill=white,minimum size=5.2mm,inner sep=0pt},
 a/.style={line width=1.15pt,accent},b/.style={line width=1.15pt,umber},
 blank/.style={densely dashed,black!65,line width=.86pt},
 lab/.style={inner sep=1pt,fill=white}]
\foreach \shift/\phase in {0/0,8.65/1}{
 \begin{scope}[xshift=\shift cm]
   \coordinate (x) at (0,0);
   \coordinate (y) at (-2.30,0);
   \coordinate (p) at (-1.15,1.33);
   \coordinate (z) at (2.30,0);
   \coordinate (t) at (2.30,1.33);
   \draw[blank] (x)--(y);
   \draw[a] (z)--node[lab,right] {$\alpha$} (t);
   \ifnum\phase=0
     \draw[b] (x)--node[lab,above right] {$\beta$} (p);
     \draw[a] (p)--node[lab,above left] {$\alpha$} (y);
     \draw[blank] (x)--(z);
     \node at (0,-.64) {(a) $x$ lacks $\alpha$ and both $y,z$ lack $\beta$};
   \else
     \draw[a] (x)--node[lab,above right] {$\alpha$} (p);
     \draw[b] (p)--node[lab,above left] {$\beta$} (y);
     \draw[b] (x)--node[lab,above] {$\beta$} (z);
     \node at (0,-.64) {(b) Exchange on $xpy$ and color $xz$};
   \fi
   \foreach \u in {x,y,p,z,t}{\node[v] at (\u) {$\u$};}
 \end{scope}
}
\draw[->,thick,black!70] (3.61,.55)--(5.02,.55);
\end{tikzpicture}
\caption{A recoloring request with two choices. Dashed edges are uncolored.
Exchanging $\alpha$ and $\beta$ along $xpy$ makes $\beta$ available at $x$
and uses it at $y$. The other candidate $z$ still lacks $\beta$, so $xz$ can
receive it.}
\label{fig:exchange}
\end{figure}
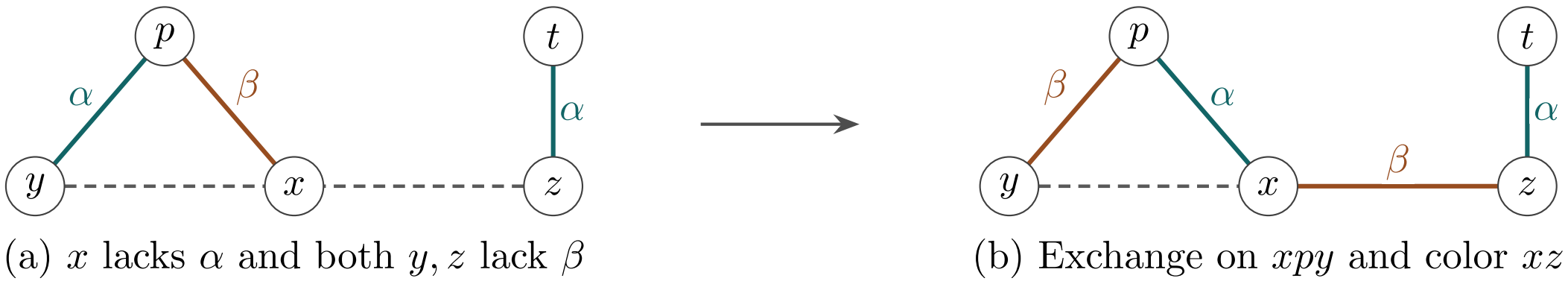

An exchange can free a color at a center while using it up at the
neighbor that needs it. Two choices of neighbor suffice to avoid
this problem. Suppose $x$ lacks $\alpha$ and uses $\beta$, and
two uncolored edges $xy,xz$ lead to neighbors missing $\beta$.
The $\alpha,\beta$-alternating path from $x$ can reach at most
one of $y,z$, since either would have to be its other endpoint.
Exchanging colors frees $\beta$ at $x$ for the other neighbor
(Figure~\ref{fig:exchange}).

% !TeX root = ../Parallel-Edge-Coloring.tex

Even with a single uncolored edge, we can sometimes obtain two
choices by a \emph{fan rotation}, which shifts colors among edges
at $x$ to change which edge is uncolored%
~\cite{DBLP:journals/ipl/MisraG92}. Each shift needs a spare
color at the receiving neighbor, even if its edge was initially
colored. A reversible rotation can give two candidate neighbors
missing the same color. These choices and a missing color at
the center form a \emph{request}.

Alternating paths can still meet far from their centers. To give
many requests a common collection of disjoint color pairs, we
restore one group of matchings per round and split their colors
into lists $A,B$. We exchange old and new colors to make $A[i]$
missing at a center and $B[j]$ at both candidates.

Because the lists are shorter than the old palette, we reuse
them for successive groups of requests. An exchange can use up
a color that a pending request needs or move a color needed for
its fan rotation. To limit this interference, we independently
randomize which end of each pending fan holds the uncolored edge.
Tracing an alternating path in both directions%
~\cite{CoRR:abs-2611-38343} shows that a path through many fans
would repeatedly need a fresh random choice to put the next
color at the vertex just reached. A single exchange is therefore
unlikely to disrupt many requests.

Two requests with the same $i$ but different $j$ still share one
color. For a subset of requests we eliminate this overlap by
making $i$ and $j$ agree bit by bit. Within each list we pair
colors whose indices differ only in the current bit. Exchanging
them toggles just that bit, so we can make the current bits agree
without undoing earlier agreements. We coordinate the two
neighbors' exchanges so they keep the same missing color.

The pairs $(A[i],B[i])$ are now identical or disjoint, as required
in Section~\ref{sec:contributions}. Each such request can choose
a neighbor outside the center's two-color component. Exchanging
colors on exactly one of their components gives the two endpoints
a common missing color. By making one decision per component,
we can satisfy a constant fraction of these requests simultaneously,
even when several use the same path.

Each successful round colors an $\Omega(1/\log^3 n)$ fraction of
the remaining uncolored edges in the batch. Thus $\polylog(n)$
rounds suffice, after which we restore any unused matchings in
their own colors. Section~\ref{sec:finish} gives the overall bounds
of $\widetilde O(m)$ work and $\polylog(n)$ span with high probability.
%
% !TeX root = ../Parallel-Edge-Coloring.tex
\section{Preliminaries}\label{sec:prelim}

\paragraph{Problem and guarantees.}
The input is an edge list of a simple undirected graph $G=(V,E)$ of maximum degree
$\Delta$. We write $m=|E|$ and let $n$ count the nonisolated vertices. The output is
a map $\chi:E\to\{1,\ldots,\Delta+1\}$ with $\chi(e)\ne\chi(f)$ whenever distinct
edges $e,f$ share an endpoint. Isolated vertices require no processing, so $n\le 2m$.
For $\Delta\le1$ the edges form a matching and one color suffices. We assume
$\Delta\ge2$ in running times involving $\log\Delta$.

An event holds \emph{with high probability} if for every fixed $c>0$ its probability
is at least $1-n^{-c}$ for all sufficiently large $n$. In Theorem~\ref{thm:main}
the work and span bounds hold on the same event and include verification of the
output. The algorithm always returns a proper coloring. A failed check or an
exhausted resource limit triggers a sequential Vizing algorithm on
the original graph~\cite{DBLP:journals/ipl/MisraG92}.

We check the spanning trees and matchings used by the algorithm,
bound list lengths before expanding them and test that required
choices exist. We enforce the time, storage, precision and address
bounds and check arithmetic preconditions before each operation.
At termination we sort by edge identifier to check completeness
and the color range, then by vertex and color to check properness.
Section~\ref{sec:finish} bounds the probability of invoking the
sequential algorithm.

\paragraph{Graphs and edge sets.}
Auxiliary graphs may have parallel edges
with distinct identifiers. In a graph $B$, write $N_B(v)$ for the neighbors of $v$,
$N_B[v]=N_B(v)\cup\{v\}$, and $\partial_B X$ for the edges with exactly one endpoint in
$X$. We omit the subscript for $G$. Write $B[X]$ for the subgraph induced by $X$.
Deleting an edge set $F$ gives $B-F$, on the same vertex set. Deleting a vertex set $C$
gives $B-C$, which also removes every edge incident to $C$. The square $G^2$ joins
distinct vertices at distance at most two in $G$. Thus vertices independent in $G^2$
have pairwise disjoint closed neighborhoods in $G$. For an edge set
$F$, we write $\partial_F X$ for the edges of $F$ with exactly one
endpoint in $X$. We write $\vx$ for the all-ones vector and $\vx_X$
for the indicator vector of $X$. For an event $A$, $\vx_A$ denotes its
indicator.

\paragraph{Partial colorings.}
A \emph{palette} is a set of colors. In a proper partial edge coloring each present
edge is either colored or uncolored, and incident colored edges have distinct colors.
Each color class is a matching, that is, a set of edges with no common
endpoints. A matching \emph{covers} a vertex if one of its edges is
incident to the vertex and \emph{misses} it otherwise. A \emph{hole} is a present uncolored edge. An absent
edge contributes nothing to the current degree, whereas a hole counts toward the degree
and uses no color. A \emph{star} consists of edges from one center to distinct leaves.

At any point the \emph{active palette} consists of the colors available
for use at that point. A color $i$ in the active palette is \emph{missing} at $v$ if no edge at $v$ has color
$i$. We call $(v,i)$ a missing slot. A hole $uv$ can be filled directly when the same
color is missing at $u$ and $v$. For two colors, every vertex is incident to at most one
edge of each color. Their subgraph therefore consists of alternating paths, even cycles
and isolated vertices. A \emph{flip} exchanges the two colors on an entire component,
preserving properness.

A \emph{fan} at $x$ is an ordered list of distinct edges
$xu_0,\ldots,xu_t$ in which $xu_0$ is uncolored and the color of each
$xu_i$ for $i\ge1$ is missing at $u_{i-1}$. A \emph{rotation} moves
each such color to the preceding edge, leaving $xu_t$ uncolored.
This preserves properness and the set of colors used at $x$.

\paragraph{Slack and deficit.}
For a graph $B$ with a budget of $r$ colors, the \emph{slack} at $v$ is $r-\deg_B(v)$.
With $z$ incident holes, $v$ has $r-\deg_B(v)+z$ missing colors.
A vertex of degree $r$ is \emph{full} relative to this budget. Its slack is zero,
but it has one missing color for each incident hole.

The \emph{deficit} of a set $X$ counts the degree positions in $X$ that its internal
edges do not use. Each internal edge uses two positions, so
\begin{equation}\label{eq:deficit}
 b_{B,r}(X):=r|X|-2|E(B[X])|
   =|\partial_B X|+\sum_{v\in X}(r-\deg_B(v)).
\end{equation}
Thus even a set of full vertices can have large deficit if many edges leave it.
We use $h(v)=\Delta-\deg_G(v)$ and $b_G=b_{G,\Delta}$.

\paragraph{Parallel computation.}
We use the concurrent-read, exclusive-write (CREW) PRAM model with $O(\log n)$-bit words.
The work is the total number of operations and the span is the length of a longest
chain of dependent operations. A step with $p$ active processors costs $p$ work and
one unit of span. Each endpoint identifier fits in one word. We use
$\ell=\lceil\log_2(n+2)\rceil$ for the entire computation, including subproblems.
All logarithms are binary. We write $\polylog(n)$ for a polynomial in
$\log n$ of constant degree and use $\widetilde O$ to suppress such factors.

Sorting, segmented sums, list ranking, connectivity and forest operations take
polylogarithmic span and polylogarithmic work per input record%
~\cite{DBLP:books/aw/JaJa92,DBLP:journals/jal/ShiloachV82}. For maximal independent
sets we use random priorities~\cite{DBLP:journals/siamcomp/Luby86}.
In each round we draw fresh independent priorities, select the strict local
maxima, delete their closed neighborhoods and filter the edge list by
sorting and segmented scans. We allow $O(\log n)$
rounds per attempt and verify independence and maximality. If necessary,
we repeat with independent priorities, up to $O(\ell^2)$ attempts as
in Section~\ref{sec:finish}.

\paragraph{Pairing incidences.}
We use the same elementary operation to round fractional values in
Appendix~\ref{app:integral} and to balance matchings in
Appendix~\ref{app:reserve}. At each vertex, pair any number of its
incident edge ends, using each end at most once. Keep the two ends
of a loop distinct. Following an edge and then its pairing partitions
the edges into open and closed trails. To see this, make a node for
each edge and join two nodes for each pairing of their ends. This
multigraph has degree at most two. Its paths, including singletons,
give the open trails, and its cycles, including loops, give the
closed trails. Sorting the ends and pairing consecutive entries
implements arbitrary pairings. We can order each trail by list
ranking, breaking a cycle at an arbitrary pairing first.

\paragraph{Concurrent writes.}
Some parallel graph algorithms allow concurrent writes.
To simulate one step with $p$ active processors on a CREW PRAM, we
form one record per processor. A processor issuing no write contributes a
dummy record with a separate address outside the write range.
We sort by destination address and then by processor
identifier, ignoring the dummy records in the write phase.
A request writes if it is first in this order or its
address differs from that of its predecessor. This selects an allowed value
under the arbitrary-write rule and the unique proposed value under
the common-write rule.

For $p\ge1$, a bitonic sorting network has $O(\log^2(p+1))$ layers
with $O(p)$ disjoint comparisons per layer. After padding to the next power of two, we sort the halves in parallel
in opposite orders. A bitonic merge halves the sequence length at each
layer and thus takes $O(\log(p+1))$ layers per level of recursion. Including the final comparisons and writes, the
simulation uses $O(p\log^2(p+1))$ work and $O(\log^2(p+1))$ span.
Since $p\le n^{O(1)}$ throughout, these bounds are $O(p\log^2 n)$
and $O(\log^2 n)$, respectively. All subsequent bounds include this cost.

We store used colors by sorted incidence lists. Gaps in a list give indexed access to
missing colors without an array of length $\Delta$ at every vertex.

\paragraph{Randomness and representation.}
We use independent random bits. A uniform integer in a
prescribed range is generated by binary rejection, allowing $\ell^2$ attempts. For uniform
orders of polynomially many items use independent $\lceil4\ell^2\rceil$-bit priorities and
reject ties. We store numbers of polylogarithmic bit length in multiple words and charge
polylogarithmic work and span for arithmetic on them. For any two colors we store only the
edges of those colors and their endpoints. If an operation needs the
component of a vertex incident to neither color, we represent that vertex
as a singleton component. This avoids listing all vertices for every
color pair.

For sufficiently large $n$ all estimates below hold
with the displayed parameters. The finitely many smaller sizes can be handled sequentially.
Appendix~\ref{app:core} records the concentration bounds, and Appendix~\ref{app:solver}
gives the precision bounds for the linear systems.
%
% !TeX root = ../Parallel-Edge-Coloring.tex
\section{Algorithmic framework}\label{sec:framework}

In the first two steps of Figure~\ref{fig:framework} we choose a set
$C$ of centers and edge-disjoint matchings $M_1,\ldots,M_w$.
Step~3 colors the residual graph $H$ left after removing both.
In Step~4 each matching returns in its own color, so we need
to find colors only for the remaining edges at the centers.

Recall that $\ell=\lceil\log_2(n+2)\rceil$. Write $q=\Delta+1$,
$t=\ell^2$, and let $R$ be the least power of two at least $t^7$.
For $\Delta<R^{410}$ we can extend the empty coloring directly
with all $q$ colors active. The cost per edge of the procedure in
Appendix~\ref{sec:small} is polynomial in $q$ and $\ell$, hence
polylogarithmic in $n$ in this range.

For larger degrees we need two color budgets. The temporary
coloring uses $D$ colors to help us choose $w$ matchings. Reserving
one color for each leaves $d$ colors for $H$. With $\lfloor z\rfloor_2$
denoting the largest power of two at most $z$, set
\begin{equation}\label{eq:parameters}
 D=\Delta+R^2,\qquad
 w=\lfloor\Delta/R^{395}\rfloor_2,\qquad
 d=q-w,\qquad s=w/(2R^9).
\end{equation}
Write $[r]=\{1,\ldots,r\}$. Matching $M_i$ has reserved color $d+i$.
We release the matchings in groups of size $2s$, adding their edges
and activating their colors together. Algorithm~\ref{alg:main}
uses $P$ for the graph already present, $\chi$ for its partial
coloring, and $\mathcal D$ for the active palette. A \emph{hole}
is a present edge that has yet to receive a color.

\newcounter{colorprocedure}
\begin{center}
\begin{minipage}{\linewidth}
\refstepcounter{colorprocedure}\label{alg:main}
\small
\hrule height .8pt\relax
\smallskip
\textbf{Algorithm \thecolorprocedure}\quad
Parallel $(\Delta+1)$-edge coloring of a simple graph $G$
\smallskip\hrule\smallskip
\textbf{Input}\quad Edge list of $G=(V,E)$.\qquad
\textbf{Output}\quad A proper edge coloring with palette $[q]$.
\begin{enumerate}[label=\arabic*.,leftmargin=1.95em,itemsep=1.65pt,topsep=4pt]
\item \textbf{if} $\Delta\le1$ \textbf{then return} the coloring assigning $1$ to every edge.
\item \textbf{if} $\Delta<R^{410}$ \textbf{then return} the direct extension of Appendix~\ref{sec:small}.
\item Set $D,w,d,s$ by~\eqref{eq:parameters}. Split $[w]$ into consecutive groups $I_1,\ldots,I_{R^9}$ of size $2s$.
\item \textbf{Step 1.} Find the patches $\mathcal U\gets\textsc{Patches}(G)$ and their internal graphs $B_U$.
\item Set $B\gets G-\bigcup_{U\in\mathcal U} E(B_U)$ and temporarily color the exterior edges by $\psi\gets\textsc{Color}(B,D)$.
\item \textbf{Step 2.} $(C,M_1,\ldots,M_w)\gets\textsc{Reserve}(G,\mathcal U,\psi)$ with the grouping above.
\item \textbf{Step 3.} Set $J\gets G-\bigcup_{i=1}^w M_i$, $H\gets J-C$ and $\chi\gets\textsc{Color}(H,d)$.
\item \textbf{Step 4.} Set $P\gets(V,E(H))$, $\mathcal D\gets[d]$, $T\gets C$ and $j\gets1$.
\item \textbf{while} unprocessed centers remain ($T\ne\varnothing$) \textbf{do}
\item \hspace*{1.25em} Choose a maximal independent set $X$ of $G^2[T]$ as the next batch.
\item \hspace*{1.25em} Insert the $J$-edges from $X$ to $V\setminus T$ into $P$ as holes.
\item \hspace*{1.25em} \textbf{while} $P$ has a hole \textbf{do}
\item \hspace*{2.50em} $(P,\chi,\mathcal D)\gets\textsc{Round}(P,\chi,\mathcal D,X,I_j)$
\hfill\emph{Release group $I_j$ and fill holes.}
\item \hspace*{2.50em} $j\gets j+1$.
\item \hspace*{1.25em} $T\gets T\setminus X$.
\item \textbf{for each} unused group $I_a$ and $i\in I_a$ \textbf{in parallel do} color $M_i$ with $d+i$ in $\chi$.
\item \textbf{return} $\chi$.
\end{enumerate}
\hrule height .8pt\relax
\end{minipage}
\end{center}

We analyze the large-degree branch in two parts. First we identify
the guarantees that let us color $H$ with just $d$ colors. We then
show why the same choice of centers and matchings allows the inner
loop to extend the coloring. We use $d\ge\Delta/2$, the fact that
$s$ is a power of two, and $q/s=\ell^{O(1)}$. Appendix~\ref{app:scales}
derives these bounds.

\subsection{Requirements for the initial coloring}\label{sec:two-calls}

\paragraph{The coloring procedure.}
The two calls to $\textsc{Color}(B,r)$ differ in how they meet its
requirements. In Step~1 we can increase the budget $r$, since the
coloring is temporary. In Step~3 the budget is fixed, so we must
use the choice of $C$ and the matchings to change the graph.

The input is a simple graph $B$ on at most $n$ vertices and an
integer $R^4<r\le 2n$ with $\Delta(B)\le r$. The procedure needs
two further conditions.
\begin{enumerate}
\item \emph{Neighborhood condition.} Each vertex of degree $r$ has
at least $r/2$ neighbors of degree less than $r$.
\item \emph{Cut condition.} Put $b=\lceil r/2\rceil$. For every
$X\subseteq V(B)$,
\begin{equation}\label{eq:cut}
 b\le |X|\le Rb
 \quad\Longrightarrow\quad
 b_{B,r}(X)=|\partial_B X|+\sum_{v\in X}(r-\deg_B(v))
 \ \ge\ R^2r/16 .
\end{equation}
\end{enumerate}
Under these conditions Lemma~\ref{lem:core} gives a proper
$r$-edge coloring in $\widetilde O(|E(B)|+n)$ work and
$\polylog(n)$ span, except with probability $n^{-\Omega(\ell)}$.
We verify the conditions by construction, without enumerating
the sets in~\eqref{eq:cut}.

\paragraph{Step 1. Dense subgraphs and temporary coloring.}
By Lemma~\ref{lem:patch}, $\textsc{Patches}(G)$ returns disjoint
vertex sets $U\in\mathcal U$. Each has an internal graph $B_U$
consisting of all edges of $G[U]$ or all edges between two
specified sides of $U$. We save these edges so that Step~2 can
choose partners for the centers. The remaining edges form the
exterior graph $B$.

In $\textsc{Color}(B,D)$ each vertex has slack at least $R^2$.
Thus no vertex is full. Moreover, every set tested in~\eqref{eq:cut}
has size at least $D/2$, so $b_{B,D}(X)\ge R^2|X|\ge R^2D/2$.
Since $R^4<D\le 2n$, both the budget and the graph meet the
requirements. The color classes of the resulting coloring $\psi$
give the initial matchings for Step~2.

\paragraph{Step 2. Centers and reserved matchings.}
The procedure \textsc{Reserve} balances the classes of $\psi$,
samples $w$ of them and repairs their coverage. It then chooses
the centers in the patches and completes the matchings with
internal edges. Write
\[
 F=\bigcup_{i=1}^w M_i,\qquad J=G-F,\qquad H=J-C .
\]
Although Step~3 colors only $H$, the edges of $J$ at the centers
will return as holes. We therefore need a degree bound on all
of $J$. Recall that $h(v)=\Delta-\deg_G(v)$. If $a_v$ matchings
miss $v$, the other $w-a_v$ remove exactly that many edges at $v$.
Substituting $d=\Delta+1-w$ gives
\begin{equation}\label{eq:slack}
 h_J(v):=d-\deg_J(v)=1+h(v)-a_v .
\end{equation}
Thus a vertex of degree $\Delta$ can miss at most one matching
if $\Delta(J)\le d$. Missing one leaves it full in $J$. In that
case the timing of the release matters, as expressed by part~(iii)
of the following lemma.

\begin{lemma}[Centers and reserved matchings]\label{lem:interface}
The first two steps produce $C$ and $w$ pairwise edge-disjoint
matchings of $G$, with the prescribed grouping, such that
\begin{enumerate}[label=\textup{(\roman*)}]
\item $\Delta(J)\le d$, and $H$ satisfies the neighborhood and cut
conditions with budget $d$.
\item Every neighborhood in $G$ contains at most $R^4$ centers,
and $\Delta(G^2[C])\le R^7$.
\item For each $xv\in E(G)$ with $x\in C$ and $h_J(v)=0$, there
are indices $i,j$ in the same group with $xv\in M_i$ and $M_j$
missing $v$.
\end{enumerate}
The steps take $\widetilde O(m)$ work and $\polylog(n)$ span
and fail with probability at most $n^{-\Omega(\ell)}$.
\end{lemma}

\paragraph{Step 3. Residual coloring.}
We can now discard $\psi$. By Lemma~\ref{lem:interface}(i),
$\Delta(H)\le d$ and $H$ meets both conditions. Since
$R^4<d\le 2n$, Lemma~\ref{lem:core} gives the coloring
$\chi=\textsc{Color}(H,d)$. We restore the vertices of $C$ as
isolated vertices. At this point every present edge is colored,
and all $w$ reserved colors are still available for Step~4.

\subsection{Extending the coloring to the centers}\label{sec:edges-enter}

\paragraph{Step 4. Batches and rounds.}
The outer loop of Algorithm~\ref{alg:main} chooses a batch $X$
of centers independent in $G^2[C]$. Their closed neighborhoods
in $G$ are disjoint. We insert all $J$-edges from $X$ to $V(H)$
and to earlier batches at once. These are the only holes in $P$.
The inner loop fills them before the next batch starts. The index
$j$ advances after every round and carries over to the next batch.

A round can move a hole by a \emph{rotation}, which shifts colors
along a fan at the center and leaves its last edge uncolored.
Consequently, even a neighbor on a currently colored edge may
need a spare color. The next lemma states the slack needed at
each endpoint and the progress guaranteed by one group of colors.

\begin{lemma}[One round of extension]\label{lem:restore}
Let a spanning subgraph $P$ of $G$ have a proper partial coloring with active
palette $\mathcal D$ and $\lambda>0$ holes, all incident to a set
$X$ independent in $G^2$. Counting holes in the degrees, suppose
\[
 \deg_P(x)\le|\mathcal D|\quad(x\in X),\qquad
 \deg_P(v)\le|\mathcal D|-1\quad(x\in X,\ v\in N_P(x)).
\]
Suppose the next group consists of $2s$ new colors and their pairwise
edge-disjoint matchings in $E(G)\setminus E(P)$, where $s$ is a
power of two, $q/s=\ell^{O(1)}$, and $|\mathcal D|+2s\le q$.
Then \textnormal{\textsc{Round}} releases this group and returns
a proper partial coloring of the enlarged graph with at most
\[
       \left(1-\frac{1}{2^{20}\ell^3}\right)\lambda
\]
holes, all still at their respective centers in $X$. It uses
$\widetilde O(m)$ work and $\polylog(n)$ span and fails with
probability at most $n^{-\Omega(\ell)}$.
\end{lemma}

Section~\ref{sec:finish} proves the lemma. Each call to
\textsc{Round} prepares recolorings using the active colors, then
releases one group $I_j$ and uses its new colors to coordinate
the exchanges. When $M_i$ enters in color $d+i$, this color was
previously inactive. Thus the release itself preserves properness
even at centers still in $T$.

\paragraph{The degree invariant.}
The slack requirements of \textsc{Round} must hold \emph{before}
the next release. Let $I$ be the indices released so far and
$F_I=\bigcup_{i\in I}M_i$. The present graph $P$ is a subgraph of
$J+F_I$, the graph with edge set $E(J)\cup F_I$. Since the active
palette has size $d+|I|$, counting holes in the degrees gives
\begin{equation}\label{eq:release}
 |\mathcal D|-\deg_P(v)
 \ \ge\ d+|I|-\deg_{J+F_I}(v)
 =h_J(v)+|\{i\in I:M_i\text{ misses }v\}| .
\end{equation}
Each released matching that misses $v$ adds a color without adding
an edge there. Recoloring cannot change this count.

By Lemma~\ref{lem:interface}(i) the right-hand side is nonnegative
everywhere, in particular at each $x\in X$. Consider any present
edge $xv$. If $h_J(v)>0$, the first term already gives the extra
unit of slack required at $v$. Otherwise part~(iii) puts $xv$ in
a matching that returns with one missing $v$. Since $xv$ is
present, that group has already been released, so the second term
is positive. This includes a colored edge $xv$ that a later
rotation may leave uncolored.

\paragraph{Order of insertion.}
Before a batch, let $T$ be the unprocessed centers. The present
edges are precisely those of $J[V\setminus T]$ and the released
matchings, all colored. This holds initially for $T=C$. Since
there are no edges within $X$, its $J$-edges to $V\setminus T$
are exactly the new edges needed to enlarge $J[V\setminus T]$
to $J[(V\setminus T)\cup X]$. Lemma~\ref{lem:restore}
keeps all holes at $X$ until the batch finishes. Removing $X$
from $T$ therefore restores the assertion for the next batch.

% !TeX root = ../Parallel-Edge-Coloring.tex
\begin{center}
\begin{minipage}{\linewidth}
\captionsetup{type=table}
\caption{The four insertion cases in Algorithm~\ref{alg:main}. A reserved edge always follows its matching.}\label{tab:entry}
\small
\renewcommand{\arraystretch}{1.16}
\begin{tabular*}{\linewidth}{@{\extracolsep{\fill}}lll@{}}
\toprule
Edge & Time of insertion & Initial assignment\\
\midrule
$uv\in E(H)$ & Step~3 & Color in $[d]$\\
$xv\in E(J)$, $x\in C$, $v\notin C$ & Start of the batch of $x$ & Uncolored\\
$xy\in E(J)$, $x,y\in C$ & Start of the later batch & Uncolored\\
$uv\in M_i$ & Release of the group containing $i$ & Color $d+i$\\
\bottomrule
\end{tabular*}
\end{minipage}
\end{center}

Each edge thus enters exactly once (Table~\ref{tab:entry}).
When $T=\varnothing$, all of $J$ is colored, and the unused
matchings can enter in parallel in their own colors.

The three parts of Lemma~\ref{lem:interface} now fit together.
Part~(i) lets us apply Lemma~\ref{lem:core} to $H$. Together
with part~(iii), it also guarantees the slack needed for
Lemma~\ref{lem:restore} in every round. Finally, part~(ii)
bounds the number of batches. Section~\ref{sec:progress} combines
this bound with the progress per round to show that the groups
suffice and to derive the total work and span.
%
% !TeX root = ../Parallel-Edge-Coloring.tex
% \clearpage
\section{Parallel coloring under degree and cut conditions}\label{sec:core}

Both calls to \textsc{Color} solve the following problem. In this
section and Appendices~\ref{app:core} and~\ref{app:integral}, $d$
denotes the budget of the call. It equals $D$ in Step~1 and $q-w$
in Step~3.

\begin{lemma}[Parallel edge coloring]\label{lem:core}
Let $B$ be a simple graph on at most $n$ vertices with
$\Delta(B)\le d$, where $R^4<d\le2n$ is an integer. Put
$b=\lceil d/2\rceil$. Suppose that each vertex of degree $d$
has at least $d/2$ neighbors of smaller degree and that
\[
  |\partial_B X|+\sum_{v\in X}(d-\deg_B(v))\ge R^2d/16
   \qquad\text{for all }X\subseteq V(B)\text{ with } b\le |X|\le Rb.
\]
Then $\textnormal{\textsc{Color}}(B,d)$ computes a proper
$d$-edge coloring in $\widetilde O(|E(B)|+n)$ work and
$\polylog(n)$ span, except with probability $n^{-\Omega(\ell)}$.
\end{lemma}

If we formed the bipartite parts first and gave each part as
many colors as its maximum degree, the sum of these maxima could
exceed $d$ (Figure~\ref{fig:tc-split}). We therefore fix the color
budgets first. The main task is to put each edge in one eligible
part while meeting every budget at both endpoints. Once we have
this partition, we can color the parts independently.

\subsection{Assigning edges to cuts}\label{sec:assign}

Divide $[d]$ into $t=\ell^2$ palettes of sizes $r_1,\ldots,r_t$
differing by at most one. Each label $i$ specifies a cut of $V(B)$
and the palette for its crossing edges. An edge is \emph{eligible}
for label $i$ if it crosses cut $i$. Assigning the label uses
one of the $r_i$ positions at each endpoint.

\paragraph{Representing unused positions.}
A vertex of degree less than $d$ may leave positions unused.
To let the algorithm choose which labels these positions belong
to, we add $h_v=d-\deg_B(v)$ auxiliary edges from $v$ to a common
vertex called \emph{ground}. Each auxiliary edge is eligible for
every label. There are now exactly $d$ incidences at each original
vertex. Calling each real or auxiliary edge an \emph{object}, we
seek a zero--one array $x$ supported on eligible labels with
\begin{equation}\label{eq:allocation}
 \sum_i x_{ei}=1\quad\text{for each object }e,\qquad
 \sum_{e\ni v}x_{ei}=r_i\quad\text{for each original }v
                     \text{ and each }i .
\end{equation}
There is no equation at ground. Discarding the auxiliary edges
converts the equalities into the required upper bounds.

We need to enforce the vertex equations only on
$S=\{v:\deg_B(v)>\min_i r_i\}$. Elsewhere even assigning all
incident real edges to one label respects its budget. This
saves work on sparse inputs. For $m_B=|E(B)|$, the definition of
$S$ and $\min_i r_i=\lfloor d/t\rfloor$ give $d|S|\le 2m_Bt$,
so we can list the auxiliary edges at $S$ explicitly. Outside $S$
we keep only their multiplicities for sampling and discard them
afterwards. Once we draw the cuts, we can give each real edge
with both endpoints outside $S$ any eligible label. If $S$ is
empty, this completes the partition.

\paragraph{Two choices per object.}
We allow an object to split one unit fractionally between
two eligible labels. Its share in one determines its share
in the other. We can therefore satisfy
its first equation in~\eqref{eq:allocation} throughout, while
adjusting its shares to meet the vertex equations. Moreover, all
real edges that keep a given pair cross a common cut. This is
the bipartite structure we will use to coordinate the adjustments.

\paragraph{Choosing the cuts.}
One random choice of side for a vertex affects the eligibility
of every edge at that vertex. As a result, many contributions to
a degree correction can vary together. We arrange for nearby
vertices to contribute with opposite signs, so that the common
part of their contributions cancels. A tree gives us short paths
between partners without using any tree edge twice.

Specifically, in a sampled spanning tree rooted at ground we
pair vertices along edge-disjoint paths of length at most two.
In each cut a fair coin places the two partners on opposite sides.
Each singleton receives a fair sign. We use the same pairing
in every cut and independent coins across pairs, singletons and
cuts. Appendix~\ref{app:core} gives the construction and shows
that, with probability $1-n^{-\Omega(\ell)}$, every object has
at least $t/3$ eligible labels. Independently for each retained
object $e$, choose a uniform pair $P_e$ of distinct eligible labels.

\subsection{Correcting the degree counts}\label{sec:correct}

For a pair $\{i,j\}$ we need to decide how many of its objects at
each vertex receive $i$. There are two consistency requirements.
The counts for different pairs must add up to the budget at each
vertex, and the two endpoints of an edge must agree on its label.
We first compute target counts that meet the budgets. We then
use one flow per pair to realize those counts at both endpoints.

\paragraph{Fractional counts.}
Initially give each object share $\theta_i=r_i/d$ in every label
$i$. The total at each constrained vertex is exactly $r_i$, but
we must move all shares to the two retained labels. Splitting
each discarded share equally would suffice for equal budgets.
When the $r_i$ differ, we want transfers in opposite directions
to have the same magnitude, so that their contributions can
still cancel.

For $P_e=\{j,k\}$, transfer the share of each discarded label $i$
to $j$ and $k$, respectively, in amounts
\[
 \frac{\theta_i+\theta_j-\theta_k}{2}
 \qquad\text{and}\qquad
 \frac{\theta_i+\theta_k-\theta_j}{2}.
\]
These amounts sum to $\theta_i$. If the object had kept $\{i,k\}$
instead, it would have sent exactly the first amount from $j$
to $i$. Thus when the two choices are equally likely,
their signed contributions have mean zero. This cancellation
is what makes the net transfers small. Each retained
share lies in $[1/4,3/4]$, leaving room for corrections.
The binary rounding rule in Appendix~\ref{app:shares} changes
each initial share by at most $\gamma=2^{-\ell^2}$ while preserving the symmetry
exactly.

\paragraph{Returning the net transfers.}
Let $b_{ij}(v)$ be the net amount sent from $i$ to $j$ by all
objects at $v$, and write $a_{ei}$ for the share after transfer.
An object that sent a share from $i$ to $j$ no longer has $i$
as an option. We therefore ask the objects that \emph{kept}
$\{i,j\}$ to return this amount collectively. Their target count
for label $i$ is
\[
 z_{ij}(v)=\sum_{\substack{e\ni v\\P_e=\{i,j\}}}a_{ei}+b_{ij}(v).
\]
Since $b_{ji}(v)=-b_{ij}(v)$, the two targets add up to the
number of objects in the pair. Summing $z_{ij}(v)$ over $j\ne i$
undoes every transfer involving $i$, recovering $r_i$ up to the
$O(d\gamma)$ error in the initial shares.

\paragraph{Rounding the counts.}
Rounding each target separately could change a pair total or a
label total. To preserve both, at each constrained vertex form a
bipartite graph with pairs on one side and labels on the other.
The edges from $\{i,j\}$ to $i$ and $j$ carry $z_{ij}(v)$ and
$z_{ji}(v)$. Independently at each vertex, use unbiased binary
rounding along trails%
~\cite{DBLP:conf/swat/DoerrFKO06,DBLP:journals/jacm/GandhiKPS06}.
Each entry rounds to an adjacent integer. Pair totals are integral
and stay fixed, while each label total rounds to its floor or
ceiling. Since its expectation is within $O(d\gamma)$ of $r_i$,
the probability of missing $r_i$ is $O(d\gamma)$ per constraint.
Denote the rounded counts by $\widehat z_{ij}(v)$.

\paragraph{One linear system per pair.}
For $i<j$, let $U$ have one row per constrained vertex and one
column per object that kept $\{i,j\}$. A column has a one at each
constrained endpoint and zeros elsewhere. Let $a$ collect the
shares $a_{ei}$. The vector $Ua$ gives the current counts for
$i$, so the change we need at the vertices is $\widehat z_{ij}-Ua$.
We solve
\begin{equation}\label{eq:mainflow}
        UU^\top p=\widehat z_{ij}-Ua,\qquad x=a+U^\top p .
\end{equation}
Indeed, $Ux=Ua+UU^\top p=\widehat z_{ij}$, and $\vx-x$ gives
the complementary counts for $j$.

To see the flow interpretation, reverse the signs of the rows
of $U$ on one side of cut $i$. Each two-ended column now has
opposite signs at its endpoints, and a column with a single entry
represents an edge to ground. With the corresponding sign changes
to the unknowns and the right-hand side, the system is a grounded
Laplacian system. The correction on an edge is a difference of
endpoint potentials, up to sign.

\paragraph{Feasibility.}
The equations alone do not ensure that $x$ stays in $[0,1]$.
The right-hand side is $b_{ij}+(\widehat z_{ij}-z_{ij})$. We
analyze the transfers and the rounding errors separately, although
the algorithm solves just once for their sum.

\begin{lemma}[Feasibility of the corrections]\label{lem:adjust}
Assume $S\ne\varnothing$. Except with probability
$n^{-\Omega(\ell)}$, for every pair $i<j$ the matrix $UU^\top$
is invertible and
\[
 \bigl\|U^\top(UU^\top)^{-1} b_{ij}\bigr\|_\infty\le 1/16,\qquad
 \bigl\|U^\top(UU^\top)^{-1}(\widehat z_{ij}-z_{ij})\bigr\|_\infty
       \le 1/16 .
\]
The first bound holds before rounding the counts.
\end{lemma}

The first bound justifies the rounding of the targets. Adding
this correction to $a$ realizes the fractional
counts $z_{ij}$ with shares in $[0,1]$, so the targets are valid
inputs to the rounding step. The two corrections together change
a share by at most $1/8$. Since every retained share started in
$[1/4,3/4]$, the exact shares in~\eqref{eq:mainflow} lie in
$[1/8,7/8]$. Appendix~\ref{app:integral} proves the lemma.

\subsection{The role of the neighborhood and cut conditions}\label{sec:energy}

Each correction in~\eqref{eq:mainflow} is a potential difference,
so it suffices to bound the potential at each vertex relative to
ground. The difficulty is that many neighboring vertices might
have almost the same large value. The edges between them then
contribute little to the sum of squared differences. The
neighborhood and cut conditions ensure that enough edges lead
to ground or to vertices with smaller values. We first explain
this for the original graph and then for the edges available to
a single pair of labels.

\paragraph{Energy on the original graph.}
Give ground value zero. For vertex values $z$, the sum of squared
differences across real and auxiliary edges is
\[
 \en(z)=\sum_{uv\in E(B)}(z_u-z_v)^2+\sum_v h_v z_v^2 .
\]
For $z=\vx_X$ an edge contributes one exactly when it leaves $X$,
including edges to ground. Thus $\en(\vx_X)=b_{B,d}(X)$, the
quantity in the cut condition~\eqref{eq:cut}. Appendix~\ref{app:energy} proves
\begin{equation}\label{eq:energy}
 \sum_v z_v^2\le5\en(z),\qquad
 \sum_{v\in X}z_v^2\le (C_1/R)\en(z)\quad (|X|\le d)
\end{equation}
for an absolute constant $C_1$. The first inequality controls
all vertices together. The second is stronger by a factor of
order $R$ on any set small enough to be a neighborhood.

For the first inequality, each vertex with slack contributes
its squared value at least once on an edge to ground. A full
vertex $v$ has no such edge, but it has at least $d/2$ neighbors
$u$ with slack. Averaging $z_v^2\le 2(z_v-z_u)^2+2z_u^2$ over
these neighbors and summing over full vertices gives the bound,
since each $u$ occurs in at most $d$ averages.

\paragraph{The range of set sizes in the cut condition.}
For the second bound we need to control the largest $d$ squared
values. Sort the $|z_v|$ in decreasing order and pad with zeros
as needed. Let $a_j$ be the value at rank $jb$ for $1\le j\le R$,
where $b=\lceil d/2\rceil$. Our first goal is to bound $a_1$.
This will control every value except the few that strictly exceed
the value at rank $b$.

\emph{Starting at rank $Rb$.}
At least $Rb$ entries are at least $a_R$. The global estimate
already gives $Rb\,a_R^2\le 5\en(z)$. To obtain a comparable
bound at rank $b$, we must limit the total drop from $a_1$ to $a_R$.

\emph{Between consecutive ranks $jb$ and $(j+1)b$.}
Whenever $a_j>a_{j+1}$, the set above their midpoint has at least
$jb$ and fewer than $(j+1)b$ vertices. The set therefore lies in the range
where the cut condition guarantees at least $R^2d/16$ outgoing
edges, including edges to ground.

A crossing edge contributes little if its two values are close
to the midpoint. If only a few vertices lie near the midpoint,
many crossing edges must span a substantial part of the drop.
If many vertices lie there, each has at least $d/2$ positions
leading outside the open interval or to ground. Indeed, fewer
than $b$ values lie strictly between the two levels and real
neighbors are distinct. In both cases many edges span a constant
fraction of the drop.

The intervals for different drops have disjoint interiors. Thus
on each edge the sum of the squared lengths it spans in these
intervals is at most its squared difference.
Appendix~\ref{app:energy} makes this count precise, giving
\[
 \sum_{j=1}^{R-1}(a_j-a_{j+1})^2=O\!\left(\frac{\en(z)}{R^2d}\right).
\]
Cauchy--Schwarz now gives $a_1^2\le 2a_R^2+
2R\sum_{j=1}^{R-1}(a_j-a_{j+1})^2=O(\en(z)/(Rd))$.

\emph{Above the value at rank $b$.}
Fewer than $b$ vertices have positive excess $(|z_v|-a_1)_+$.
By simplicity, at least $d/2$ positions at each lead outside this
set or to ground. On each such edge the absolute difference is
at least the excess. The sum of squared excesses is therefore
at most $2\en(z)/d$. For any $|X|\le d$ this gives
\[
 \sum_{v\in X}z_v^2\le 2d a_1^2+
 2\sum_v (|z_v|-a_1)_+^2=O\!\left(\en(z)/R\right).
\]
This explains both limits in~\eqref{eq:cut}. Simplicity handles
the few values above $a_1$, and the global estimate controls $a_R$.

\paragraph{Passing to a pair of cuts.}
For labels $i,j$ we first restrict to edges eligible for both,
then to objects that actually kept $\{i,j\}$. The first restriction
is the harder one because a vertex's choice of side affects all
its incident edges.

The double cover with common ground of Chae et al.%
~\cite{CoRR:abs-2612-22370} represents a random cut by a choice
of vertex copies. Each vertex $v$ has copies $v^+,v^-$, both
with the same $h_v$ edges to ground. Each real edge $uv$ gives
$u^+v^-$ and $u^-v^+$. Selecting the copy indicated by the sign
of $v$ in cut $i$ therefore retains precisely the real edges
crossing that cut.

Now separate the selected copies according to whether the two
cut signs agree or disagree at their vertex. On an edge crossing
cut $i$, the first sign changes. The second sign changes exactly
when both endpoints belong to the same class. Thus the two
induced graphs give exactly the real edges crossing both cuts,
with the ground edges retained in each class.

The energy bounds transfer to the full cover by combining the
two values at each vertex in Euclidean norm. For each of the two
classes, Lemma~\ref{lem:sample} extends values on the selected
copies to the full cover by averaging over neighbors. The extension
agrees with the given values and increases the energy by at most
a constant factor. Thus a large value on the sample would also
be a large value on the full cover, where we already have the
bounds in~\eqref{eq:energy}.

The second restriction is simpler. Once the cuts are fixed, each
eligible object keeps the pair independently with probability at
least $2/t^2$. Matrix concentration gives~\eqref{core:receiver}.
The energy comparison loses at most a further factor of $t^2$,
and each constrained vertex retains at least $d/(8t^2)$ incidences
in the pair.

\paragraph{Bounding each coordinate.}
It remains to connect these estimates to one edge correction.
Write $M\phi=r$ for the signed system on one class, with
Laplacian $M$, potentials $\phi$ and signed demand $r$. Let
$h=M_{vv}$ and let $N$ consist of the nonground neighbors of $v$. The equation at $v$
and the symmetry of $M$ give
\[
 h\phi_v=r_v+\sum_{u\in N}\phi_u
        =r_v+(M^{-1}\vx_N)^\top r .
\]
Thus we only need to control the demand at $v$ and one weighted
sum of demands. The weights are fixed once the graph of the pair
is known. The stronger estimate in~\eqref{eq:energy} applies to
the copies of $N$ because $|N|\le d$.

For the transfers, we expose the graph for the class under
consideration while leaving the relevant transfer directions
random. Several terms may depend on the same vertex sign. This
is where the tree pairing helps. Partners with coefficients
$c,c'$ contribute a random sign times $c-c'$ because their signs
are opposite. The short, edge-disjoint tree paths bound the sum
of squared differences of the leading terms by the energy.
Lemmas~\ref{lem:flowtest} and~\ref{lem:cross} turn these estimates
into bounds on every potential and hence on each share correction.
For the rounding errors the same argument is simpler, since
conditional on the state before rounding, the errors are centered
and independent across vertices. With our choice of $t,R$ both
potential bounds are $O(1/\ell)$, so the corresponding endpoint
differences are at most $1/16$ for sufficiently large $n$.

\subsection{From fractional shares to a coloring}

\begin{proof}[Proof of Lemma~\ref{lem:core}]
Compute the shares in~\eqref{eq:mainflow} to error $O(\gamma)$
using Lemma~\ref{lem:solver}. For each pair, round the shares on
$i$ along trails in its bipartite graph, attaching a separate
unconstrained leaf to each one-ended column. Assign an object
to $i$ if its rounded value is one and to $j$ otherwise. At each
constrained vertex the computed sum is within $O(d\gamma)$ of
its integer target by Lemma~\ref{lem:adjust}. Unbiased rounding
misses that target with probability $O(d\gamma)$. A union bound
over the vertex counts and the edge assignments gives the required totals. After
discarding auxiliary edges, part $i$ has maximum degree at most
$r_i$.

To color a part of budget $r>1$, split its palette into sizes
$\lfloor r/2\rfloor$ and $\lceil r/2\rceil$. Apply the same
rounding to split the edges in these proportions and recurse on
both parts in parallel. At budget one the edges form a matching.
Appendix~\ref{app:bipartite} proves the degree bounds at every
level, including the effect of finite precision.

The palettes are disjoint and have total size $d$. The
$O(m_Bt)$ retained objects generate $O(m_Bt^2)$ transfer
records. The systems have disjoint column sets, and the recursive
splits have $O(\log d)$ levels with $O(m_B)$ records per level.
By Appendices~\ref{app:core}, \ref{app:integral} and~\ref{app:solver},
the work is $\widetilde O(m_B+n)$, the span is $\polylog(n)$, and
the total failure probability is $n^{-\Omega(\ell)}$.
\end{proof}
%
% !TeX root = ../Parallel-Edge-Coloring.tex
\section{Constructing the centers and reserved matchings}\label{sec:reserve}

We prove Lemma~\ref{lem:interface}. Recall that $J=G-F$ and
$H=J-C$. Deleting a center removes from consideration every set
containing it. For a set $X$ that survives, however, this deletion
changes no edge internal to $X$. By~\eqref{eq:deficit},
\[
 b_{H,d}(X)=d|X|-2|E(J[X])|=b_{J,d}(X).
\]
Thus deleting centers cannot improve the deficit of a surviving
set. We need a center in each set whose deficit might become too
small, and a bound on the deficit lost to the matchings elsewhere.

This determines the order of construction. We first locate dense
subgraphs in which to choose centers. We start the matchings on
the remaining edges, where there is less freedom to choose partners.
Once we have repaired the coverage of these matchings, we choose
the centers and complete the matchings inside the dense subgraphs.

\subsection{Finding dense subgraphs}\label{sec:patches}

We identify the sets that need a center in $G$, before either
deletion. Call $Y$ a \emph{target} if
\begin{equation}\label{eq:target}
 \Delta/4\le |Y|\le R\Delta,\qquad b_G(Y)\le R^{5/2}\Delta .
\end{equation}
For $H$, condition~\eqref{eq:cut} tests the interval $[b,Rb]$
with $b=\lceil d/2\rceil$. Since $\Delta/2\le d\le\Delta$,
this interval lies in $[\Delta/4,R\Delta]$. The larger deficit
threshold in~\eqref{eq:target} allows for losses on sets that survive.

The targets may overlap. We represent them by disjoint dense
subgraphs, the \emph{patches} of Section~\ref{ov:temp}. A patch
has vertex set $U$ and an internal graph $B_U$ of one of two types.
\begin{itemize}
\item In type~I, $B_U=G[U]$. Write $B_U^*$ for its bipartite
double cover, with edges $u_Lv_R,v_Lu_R$ for each edge $uv$.
\item In type~II, $U=P\mathbin{\dot\cup}Q$ and $B_U$ consists
of all edges between $P$ and $Q$. Here $B_U^*=B_U$.
\end{itemize}
We need a cut bound on each of these two graphs. In $B_U$ it
prevents a target from splitting a patch into two large pieces,
so a large overlap will imply that the target contains almost the
whole patch. In $B_U^*$ it guarantees enough internal edges for
the bipartite matching problems in Section~\ref{sec:inside}.

\paragraph{Parameters.}
We use $K$ to bound patch size in units of $\Delta$ and $\tau$
as a lower bound on the density required across large internal
cuts. The matching construction will partition a patch into
smaller blocks. The parameter $k_*$ sets their size, and $\xi$
limits how many competing choices for an edge these blocks
create across labels. Write $\sigma$ for the extra colors in the
temporary coloring. Set
\begin{equation}\label{eq:patch-parameters}
 K=4R,\quad \tau=R^{-128},\quad \xi=\tau/R^2,\quad
 k_*=R^5/\xi^2,\quad \sigma=R^2 .
\end{equation}
Thus $D=\Delta+\sigma$ and $w=\lfloor\xi\Delta/k_*\rfloor_2$,
as in~\eqref{eq:parameters}. In particular $wk_*/\Delta\le\xi$,
which controls the loss of edges when we make the blocks for
different labels edge-disjoint.

\begin{lemma}[Dense subgraphs]\label{lem:patch}
In $\widetilde O(m)$ work and $\polylog(n)$ span,
\textnormal{\textsc{Patches}} finds vertex-disjoint patches with the following
properties except with probability $n^{-\Omega(\ell)}$.
\begin{enumerate}[label=\textup{(\roman*)}]
\item Each patch has $|U|\le K\Delta$, minimum internal degree
at least $\Delta/2$, and a parameter $\tau\le\eta\le R^{-24}$ with
\[
 \sum_{u\in U}(\Delta-\deg_{B_U}(u))\le2^{-60}\eta\Delta^2 .
\]
In both $B_U$ and $B_U^*$ every cut with at least $\Delta/16$
vertices on each side has at least $\eta\Delta^2$ crossing edges.
\item Every target meets some patch in at least $\Delta/9$ vertices.
\end{enumerate}
\end{lemma}

\paragraph{Finding the patches without listing targets.}
A target has few outgoing edges and few unused positions.
Consequently most of its vertices have high degree and almost
all of their neighbors in the target. We sample vertices of
degree at least $\Delta/2$ and start a search from each sampled
vertex's closed neighborhood. With high probability every target
has a search starting almost entirely inside it. If the
current set still has large deficit, many edges lead to the rest
of the target. We grow the set by adding vertices with many
neighbors in it.

A dense set can still consist of two parts joined by very few
edges. To obtain the cut guarantees of the lemma we work in its
double cover, repeatedly finding a sparse cut when one exists
at the required scale and keeping the smaller side. To keep
these searches inexpensive, star contraction%
~\cite{DBLP:conf/focs/ApersEGLMN22} reduces them to graphs of
polylogarithmic size.

\paragraph{Recovering a patch from the cover.}
Separate vertices represented by both copies from those represented
by just one. To see why one group must be small, reverse the
signs of all the retained copies. The first group remains in
the reversed set and the second lies outside it. Every edge
between the groups thus crosses the boundary of the reversed
set. This boundary is small by symmetry, so the cut guarantee
precludes two large groups. After discarding that group,
there are two possibilities. If both copies remain for every
represented vertex, we identify the copies and obtain the induced
graph of type~I. If one copy remains per vertex, its sign determines
the side in type~II.

Finally we select a maximal disjoint family. Two intersecting
projected sets both contain most of the neighbors of a shared
vertex, so retaining one still gives substantial overlap with
the other. Appendix~\ref{app:patch} proves that the resulting
family meets every target as required by Lemma~\ref{lem:patch}.

\subsection{Starting and repairing the exterior matchings}\label{sec:outside}

A vertex is \emph{outside} if it lies in no patch. An edge is
\emph{exterior} if it belongs to no internal graph $B_U$. This
includes edges within one side of a type~II patch. The distinction
matters because an outside vertex has only exterior edges. Once
we finish this step, no internal matching can improve its coverage.

We begin with the temporary $D$-coloring $\psi$ of the exterior
edges. Each color is a label for one matching. A vertex is
\emph{free} in a label if the matching misses it, and we call
this vertex--label pair a \emph{vacancy}. Our goal is to select
$w$ matchings that cover outside vertices sufficiently often
while leaving the candidate centers free in every selected label.

\paragraph{Balancing vacancies before sampling.}
If one label misses many nearly full outside vertices in the same
neighborhood, all of them may later need the same few partners.
We first distribute the vacancies more evenly across labels.

At each patch vertex $v$ we account for the $h(v)=\Delta-\deg_G(v)$
positions already unused in $G$ by adding $h(v)$ auxiliary edges
to private leaves. Give them distinct labels missing at $v$.
This leaves exactly $\deg_{B_U}(v)+\sigma$ free labels at $v$.
We discard the auxiliary edges after completing the matchings.

Repeatedly pair the $D$ labels and flip each alternating path
independently with probability $1/2$. A flip exchanges which
label is missing at each path endpoint. Thus for any fixed
vertex set the two vacancy counts are averaged in expectation.
Lemma~\ref{lem:mixing} gives $O(\ell)$ rounds and bounds the
deviations. In particular, few nearly full outside neighbors
of any vertex miss the same label, and an outside vertex with
many patch neighbors has many free partners there in every label.

\paragraph{Sampling the matchings.}
Choose $w$ labels uniformly without replacement and let $E^*$
be the original edges in those classes. Besides coverage we
must preserve enough outgoing edges for the cut condition.
By~\eqref{eq:pool}, simultaneously for all sets $X$ with
$|X|\le R\Delta$ and $b_G(X)\ge R^{5/2}\Delta$,
\[
                 |\partial_{E^*}X|\le b_G(X)/4 .
\]
This simultaneous bound will apply even though we choose $C$
and hence $H$ after sampling.

\paragraph{Leaving the candidates free.}
Every outside neighbor of a candidate may need a spare color
when the center returns. To limit the number of such obligations
we consider only patch vertices of exterior degree at most
$R^{-16}\Delta$. Each excluded vertex contributes more than $R^{-16}\Delta$ to the
internal deficit in Lemma~\ref{lem:patch}, so only $o(\Delta)$
vertices per patch fail the test.

Mark each eligible vertex independently with probability $R^3/\Delta$.
To bound the number of batches later, discard a mark if its closed
radius-two neighborhood contains more than $R^7$ marks, testing
against the original sample. Let $C_0$ be the survivors. Remove
every selected edge incident to $C_0$, including auxiliary edges.
Each candidate can now use any selected label internally. Its
former partners may have lost coverage.

\paragraph{Identifying the repairs.}
For an outside vertex $v$ missing $a_v$ selected labels, the
current slack relative to $d$ is $1+h(v)-a_v$ by~\eqref{eq:slack}.
We need nonnegative slack everywhere and positive slack at each
outside neighbor of $C_0$. We call these neighbors \emph{protected}.
At equality $a_v=1+h(v)$, the degree bound holds but gives
no spare color. We therefore request coverage in \emph{every}
missing label whenever the slack is zero or negative. For each
requesting vertex, this test and~\eqref{eq:vacant} give
\[
          1+h(v)\le a_v\le h(v)/4+\ell^2 .
\]
In particular $h(v)\le 2\ell^2$ and $a_v\le 2\ell^2$. Only
nearly full vertices ask for repairs, and each asks for few.

\paragraph{Repairing the matchings in two stages.}
Call an outside vertex \emph{strong} if it has at least
$R^{-16}\Delta$ patch neighbors and \emph{weak} otherwise.
A strong vertex can obtain a missing label from a free patch
neighbor. A weak one may have to displace an existing edge.
We handle weak vertices first so that the second stage can
also cover any strong vertices they displace.

\begin{enumerate}[label=\textup{(\arabic*)}]
\item \emph{Weak vertices.}
For each request at $v$ in label $a$, choose an outside neighbor
$y$ with no request and with $vy$ unreserved. We plan to add
$vy$ in label $a$. If $y$ already has an edge $yz$ in that label,
we must delete $yz$. We exclude choices that would displace a
protected weak vertex $z$. A displaced patch vertex can use its
new vacancy in the internal completion. A displaced strong vertex
will recover the label in the next stage.
\item \emph{Strong vertices.}
Handle both the original requests at strong vertices and the
labels lost by displaced strong vertices. For each such vertex
$u$ and required label $a$, choose a patch neighbor outside $C_0$
that is free in $a$, unused by the first-stage choices, and
joined to $u$ by an unreserved edge. We add this edge in label
$a$. This ends the repair without displacing another vertex.
\end{enumerate}

\paragraph{Coordinating the repairs.}
We choose all paths before changing any matching. A first-stage
option consists of $y$ and its mate $z$ if present, and a
second-stage option consists of one patch neighbor. In each
stage, requests draw several options and discard those meeting
another request's draws. The load bound~\eqref{res:load} limits
the requests from any neighborhood to $R^5$ per label and
$wR^5\le\xi^3\Delta$ in total. Lemma~\ref{lem:disjointchoices}
then gives a surviving option for each request. The chosen changes
are alternating paths of length at most three.

Every requester recovers all its originally missing labels.
Among outside vertices, only an unprotected weak vertex may lose
a label without replacement, and it can lose at most one.
Such a vertex either had positive slack initially or has just
recovered all its missing labels. One loss therefore leaves
nonnegative slack. Every protected vertex ends with positive slack.
Appendix~\ref{res:repairs} proves these guarantees, including
that the matchings avoid $C_0$ and that at most $3\ell^2$ new
edges touch any vertex.

\subsection{Choosing the centers and completing the matchings}\label{sec:inside}

The set of selected exterior edges is now fixed. Inside each patch
we must cover the free vertices in each label. Parity can prevent
this in type~I, and unequal side sizes can prevent it in type~II.
We call a vertex deliberately left free in one label an
\emph{omission} in that label. Our choice of centers will limit
how many omissions can be adjacent to a center.

\paragraph{Choosing a side after the repairs.}
In type~I keep all candidates. An odd number of free vertices
requires one omission in that label. In type~II each internal
matching edge covers one free vertex on each side. Any excess
on either side must remain uncovered. We want the side containing
the centers' internal neighbors to have little excess, since
these are the neighbors that may need a spare color when an
edge returns.

Let $f_Z(i)$ count the free vertices on side $Z$ in label $i$.
The repairs can change the totals $\sum_i f_Z(i)$, so we compare
the two sides only now. Call the side with the larger total $P$,
breaking ties arbitrarily, and call the other side $Q$. Keep the
candidates in $P$ as centers. Their internal neighbors lie in $Q$.

The average of $f_P(i)-f_Q(i)$ over the labels is nonnegative,
but an individual label might still have a large excess on $Q$.
Two-color exchanges as in Shioura and Yagiura%
~\cite{DBLP:journals/jgaa/ShiouraY10} balance both the side counts
and their differences while preserving the selected edge set.
By Lemma~\ref{res:discrepancy}, each difference lies strictly
within two of its average. Integrality gives $f_Q(i)-f_P(i)\le1$.
Thus, when we omit the excess on the larger side in each label,
at most one omission per label can lie on $Q$.

\paragraph{Coordinating release times.}
Choose the omissions in each patch at distinct vertices outside
$C$, free in the omitted label and with no exterior edge to $C_0$.
This leaves only internal edges to centers to consider. For a
label $i$, let $y_i$ denote its omission in type~I or its omission
on $Q$ in type~II, if one exists.

The matching for $i$ misses $y_i$. Its release therefore provides
a spare color at $y_i$. To make this color available when an edge
$xy_i$ from a center returns, we must assign that edge a different
label in the same group. Number the $2s$ labels of each group
cyclically. Give the centers $x$ in a patch distinct nonzero
shifts $j_x$, possible since there are at most $R^5<2s$ centers.
In choosing $y_i$ require it to be free also in every label $i+j_x$
of the group. Prescribe label $i+j_x$ on every existing internal
edge $xy_i$.

At $x$ a fixed shift permutes the labels. At $y_i$ distinct
centers use distinct shifts. These \emph{mandatory edges} therefore
respect the matching constraints at both ends.
Appendix~\ref{res:omissions} proves that we can choose all
omissions with the required free labels simultaneously.

\paragraph{Completing all labels in parallel.}
For each label remove the vertices already occupied in it, the
omissions and the endpoints of its mandatory edges. The remaining
order in type~I is even, and in type~II the remaining sides have
equal size. Independently for each label, form random bipartite
blocks with $k_*$ to $2k_*$ vertices per side. Split each block
into equal halves in type~I and use equal numbers from $P,Q$
in type~II.

Two labels might now choose the same original edge, even if
each separately finds a perfect matching in every block. We
resolve this before computing any matching. Exclude mandatory
edges of every label and, if several blocks contain the same
eligible edge, keep it only in the block with the smallest label.
No other block can use this edge, even if the chosen block
ultimately leaves it unused.

This rule makes the blocks edge-disjoint. Lemma~\ref{lem:matching}
shows that every block still admits a perfect matching. A violation of
Hall's condition would yield a sparse cut in $B_U^*$, contradicting
Lemma~\ref{lem:patch}. We run Hopcroft and Karp's algorithm%
~\cite{DBLP:journals/siamcomp/HopcroftK73} in parallel across
these polylogarithmic instances and discard the auxiliary edges
to obtain $M_1,\ldots,M_w$.

\subsection{Verification of the degree and cut conditions}\label{sec:residual}

\begin{proof}[Proof of Lemma~\ref{lem:interface}]
Fix successful outcomes of \textsc{Patches} and the first call to \textsc{Color}.
Lemma~\ref{lem:reserve} in Appendix~\ref{app:reserve} collects
the quantitative guarantees of the construction. We first check
the degree and release conditions at individual vertices. For the
cut condition we show that every target contains a center and
that the matchings preserve enough deficit on all surviving sets.

\paragraph{Degree and release time.}
The construction leaves at most $R^4$ centers in any neighborhood
and at most $R^7$ in the closed radius-two neighborhood of any center.
This proves part~(ii). At a patch vertex $v$, the number $a_v$
of missing matchings counts the retained auxiliary edges and at
most one omission. Thus $a_v\le\min\{h(v),h(v)/4+\ell^2\}+1$,
and equality $a_v=h(v)+1$ requires an omission. Outside the patches
$a_v\le1+h(v)$ with strict inequality next to a center. In total,
by~\eqref{eq:slack},
\begin{equation}\label{eq:slackloss}
 \Delta(J)\le d,\qquad a_v\le h(v)/4+\ell^2+1 .
\end{equation}
If $x\in C$, $xv\in E(G)$ and $h_J(v)=0$, then $v$ is an
omission. It has no exterior edge to a center. The mandatory-edge
rule puts $xv$ in the group of the label omitted at $v$. This
proves part~(iii).

\paragraph{Neighborhood condition.}
A full vertex of $H$ is full in $J$. In patches it must therefore
be an omission, and each neighborhood contains $o(\Delta)$ such
vertices. Outside the patches the number of full vertices in each
neighborhood is at most $2\xi^2\Delta$. Since $d\ge\Delta/2$,
a full vertex of $H$ has at least $d/2$ neighbors of smaller degree.

\paragraph{Every target contains a center.}
Fix a target $Y$. Lemma~\ref{lem:patch} gives a patch $U$ with
$|U\cap Y|\ge\Delta/9$. If $|U\setminus Y|\ge\Delta/16$, the
internal cut of $U$ gives
\[
 \eta\Delta^2\le|\partial_GY|\le R^{5/2}\Delta ,
\]
contradicting $\eta\ge R^{-128}$ and $\Delta\ge R^{410}$. Each
vertex of $U\setminus Y$ therefore sends at least
$\Delta/2-\Delta/16$ edges into $Y$. The same boundary bound now
gives $|U\setminus Y|\le3R^{5/2}$.

It suffices to find more centers in $U$ than there are vertices
of $U$ outside $Y$. To check that enough candidates survive the
distance-two test, note that at most $2\Delta/\sqrt R$ vertices
of $Y$ have more than $R^3/2$ neighbors outside $Y$. From any
other vertex of $Y$, a walk of length at most two ending outside
$Y$ either leaves on its last step or first visits a neighbor
outside $Y$. Its closed radius-two neighborhood thus has size
at most
\[
 |Y|+|\partial_GY|+(R^3/2)\Delta<R^3\Delta.
\]
All but $o(\Delta)$ vertices of $U$ have such small neighborhoods,
since $|U\setminus Y|\le3R^{5/2}$. Each side has size at least
$\Delta/2$ by the internal minimum degree. Lemma~\ref{lem:reserve}
therefore supplies $R^3/10>3R^{5/2}$ centers in $U$, at least
one of which belongs to $Y$.

\paragraph{Cut condition on surviving sets.}
Take $X\subseteq V(H)$ in the range of~\eqref{eq:cut}. As $\Delta/2\le d\le\Delta$, we have
$\Delta/4\le |X|\le R\Delta$. No center is in $X$, so the preceding argument gives
$b_G(X)>R^{5/2}\Delta$. By Lemma~\ref{lem:reserve}(iv) the exterior matchings remove
at most $b_G(X)/4+3\ell^2|X|$ crossing edges.

It remains to bound the internal edges of the matchings that
cross the cut. Within a patch let $a$ be the smaller shore size
for the cut induced by $X$. If
$a<\Delta/16$, the internal boundary has size at least $a(\Delta/2-a)$ by simplicity, and at
most $wa$ of these edges are reserved. Otherwise at most $wK\Delta$ of at least $\eta\Delta^2$
edges are reserved. Since $wK/\Delta=o(\eta)$, at most a quarter
of the internal boundary is reserved in either case. The patches are
disjoint. Including the exterior bound gives
\[
 |\partial_F X|\le b_G(X)/4+3\ell^2|X|+|\partial_G X|/4 .
\]

For $X\subseteq V(H)$, deleting centers changes no edge internal to
$X$. Thus $b_{H,d}(X)=b_{J,d}(X)$. Passing from $G$ to $J$ removes the
reserved boundary edges and changes the slack at $v$ by $1-a_v$.
By~\eqref{eq:deficit},
\begin{equation}\label{eq:transfer}
 b_{H,d}(X)=b_G(X)-|\partial_F X|+\sum_{v\in X}(1-a_v).
\end{equation}
By~\eqref{eq:slackloss}, the final sum is at least
$-\frac14\sum_{v\in X}h(v)-\ell^2|X|$.
Combining this with the two boundary estimates and
$|\partial_G X|+\sum_{v\in X}h(v)=b_G(X)$, we obtain
\[
 b_{H,d}(X)\ge \tfrac12 b_G(X)-4\ell^2|X|>R^2d/16,
\]
where $b_G(X)>R^{5/2}\Delta$, $|X|\le R\Delta$ and $\ell^2=o(R)$.
This proves~\eqref{eq:cut} and completes part~(i).

\paragraph{Cost.}
The patch searches, exterior coloring and
matching construction each use $\widetilde O(m)$ work and
$\polylog(n)$ span. In particular $\Delta\sum_U|U|\le4m$ by the
minimum internal degree, so even $O(\Delta)$ records per patch
vertex fit in this bound. The three failure estimates combine
by a union bound.
\end{proof}
%
% !TeX root = ../Parallel-Edge-Coloring.tex
\section{Parallel extension and analysis of the algorithm}\label{sec:finish}

We prove Lemma~\ref{lem:restore} for one round and then assemble
the bounds for Theorem~\ref{thm:main}. Fix a batch $X$. Its
centers have disjoint closed neighborhoods, so local rotations
at different centers can proceed independently. The alternating
paths used for recoloring can still meet far from
$X$ (Figure~\ref{fig:tc-conflict}).

We first describe the choice of two leaves that makes a single
exchange possible. We then show how to perform many exchanges
at once when the color pairs are identical or disjoint. The main
task of the round is to arrange this last condition using a single
group of reserved colors.

\subsection{From holes to recoloring requests}\label{sec:round-requests}

Call the active colors at the beginning of the round \emph{old}.
We start with these colors alone. Suppose $\alpha$ is missing at
a center $x$, and we could place a hole at either of two leaves
missing $\beta\ne\alpha$. In the subgraph of colors $\alpha,\beta$,
the component of $x$ is a path ending at $x$ or an isolated
vertex. Either leaf, if reached, would have to be the other
endpoint of the path. Thus we can place a hole with its endpoints
in distinct components.

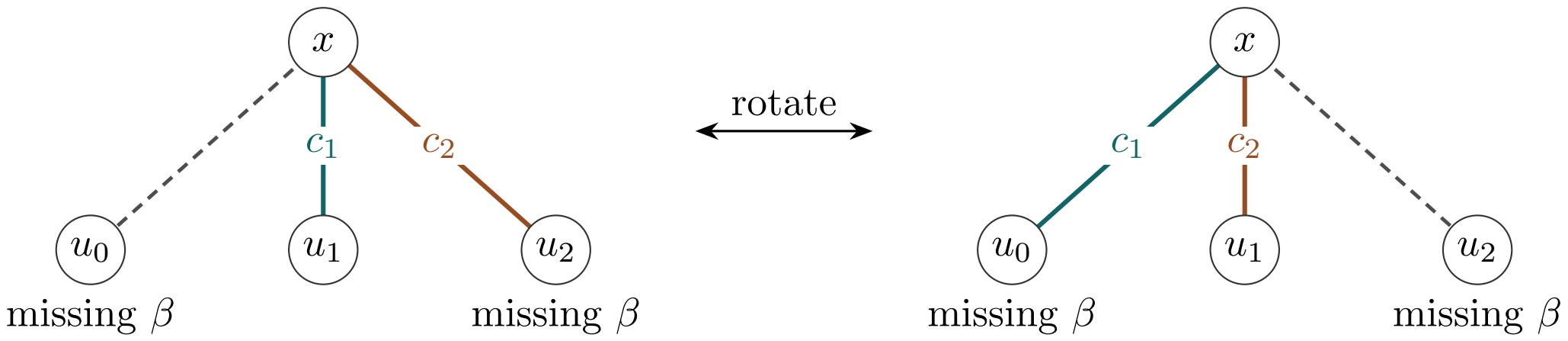
\begin{figure}[htbp]
\centering
\begin{tikzpicture}[x=1cm,y=1cm,font=\small,
 v/.style={circle,draw=black!80,fill=white,minimum size=17pt,inner sep=1pt},
 col/.style={inner sep=1.8pt,fill=white},
 spoke/.style={line width=1.15pt}, blank/.style={densely dashed,line width=.9pt,black!70}]
\foreach \off/\ori in {0/0,8/1}{
 \begin{scope}[xshift=\off cm]
 \coordinate (x) at (2.5,1.8);
 \coordinate (p) at (.48,0);
 \coordinate (u) at (2.5,0);
 \coordinate (v) at (4.52,0);
 \ifnum\ori=0
   \draw[blank] (x)--(p);
   \draw[spoke,accent] (x)--node[col] {$c_1$}(u);
   \draw[spoke,umber] (x)--node[col] {$c_2$}(v);
 \else
   \draw[spoke,accent] (x)--node[col] {$c_1$}(p);
   \draw[spoke,umber] (x)--node[col] {$c_2$}(u);
   \draw[blank] (x)--(v);
 \fi
 \node[v] at (x) {$x$};
 \node[v] at (p) {$u_0$};
 \node[v] at (u) {$u_1$};
 \node[v] at (v) {$u_2$};
 \node[below=8pt] at (p) {missing $\beta$};
 \node[below=8pt] at (v) {missing $\beta$};
 \end{scope}}
\draw[<->,>=Stealth,semithick] (5.73,1.03)--node[above]{rotate}(7.27,1.03);
\end{tikzpicture}
\caption{A reversible fan. The dashed edge is uncolored. Initially $u_0$ misses $c_1$ and $u_1$
misses $c_2$. Moving the two colors one edge to the left changes the position of the hole. Both
end leaves still miss $\beta$, and the set of colors used at $x$ is unchanged.}
\label{fig:fan}
\end{figure}

Two holes whose leaves lack the same color give this choice
directly. Figure~\ref{fig:fan} illustrates how a single hole
can also give two choices. In a \emph{reversible fan}
$xu_0,\ldots,xu_t$ the first edge is a hole and the color $c_i$
of $xu_i$ is missing at $u_{i-1}$ for $1\le i\le t$. Both end
leaves lack $\beta$, and the $c_i$ avoid $\alpha,\beta$.
A rotation moves the hole to $xu_t$ and its inverse moves it
back. Neither move changes the two-color graph used to choose
the leaf.

% !TeX root = ../Parallel-Edge-Coloring.tex

A \emph{request} records the center, the two candidate leaves,
the missing colors and the pair of holes or fan realizing the
choice. We call the three specified missing slots its \emph{marks}.
One mark records $\alpha$ at the center and the other two record
$\beta$ at the leaves. Requests at the same center have distinct
center marks and use disjoint sets of incident edges. Each
candidate leaf belongs to just one request.

\paragraph{Obtaining enough requests.}
To move a hole at $x$, choose a missing old color at its leaf.
If $x$ also lacks this color we can fill the hole. Otherwise
follow the color to its edge at $x$ and continue from that leaf.
Thus we use the positive slack in~\eqref{eq:release} at
\emph{every} current neighbor, including one on a colored edge.

Appendix~\ref{star:requests} carries out these searches together.
A path can end in a direct fill or enter a cycle that yields a
reversible fan. When paths meet, pairing them gives two holes
whose leaves lack a common color. For $\lambda$ initial holes,
the number $b_0$ of direct fills and the number $f$ of remaining
requests satisfy
\begin{equation}\label{eq:request-count}
                    b_0+f\ge\lambda/3 .
\end{equation}

\subsection{Simultaneous exchanges for identical or disjoint color pairs}\label{star:finish}

Consider a collection of requests. Each uses two distinct colors,
its \emph{working pair}. Assume that the pairs of different
requests are identical or disjoint and that all marks are
distinct. Also assume the internal colors of each fan avoid its
working pair and that orienting the fans preserves the working
components. In the application below, the working colors are
all new and the fan colors are all old.

For each request choose a leaf outside the center's component
and move the hole there if needed. Flipping exactly one of the
two components gives the endpoints a common missing color.
Several requests can use the same component, however, so we
must make a single flip decision for all of them.

\begin{lemma}[Simultaneous exchanges]\label{lem:finishpairs}
Under the preceding conditions, a deterministic procedure fills
at least two thirds of the selected requests using
$\widetilde O(m)$ work and $\polylog(n)$ span.
\end{lemma}

\begin{proof}
Represent each flip decision by a vertex of a multigraph.
A vertex specifies both a color pair and a component of that
pair. Each selected hole gives an edge joining its two components.
The choice of leaf excludes loops. A path has two missing slots
for its pair, an isolated vertex has two, and a cycle has none.
Since the marks are distinct, at most two selected holes can use
the same component. Thus the multigraph has maximum degree two.

Assign alternating bits along its paths and even cycles. On each
odd cycle allow equal bits across one edge. Every odd cycle has at
least three edges, so at least two thirds of all edges have unequal
endpoint bits. Flip the components assigned one, interchanging the
two missing slots formally at an isolated vertex. Each hole with
unequal bits can now be filled. Flips permute the slots at each
vertex, so the simultaneous fills use distinct slots. Each colored
edge belongs to at most one working pair. Computing components,
ordering paths and cycles, and applying the changes take the
stated work and span.
\end{proof}

\subsection{Using one group of reserved colors}\label{sec:round}

Two requests may have the same center color $\alpha$ but
different leaf colors, so their pairs share exactly one color.
To apply Lemma~\ref{lem:finishpairs} we must eliminate such overlaps. Write the $2s$ colors reserved for this round as
two lists $L_A,L_B$ of size $s$. We will change the colors missing
at the center and at its two leaves in two steps. In each pair
below, the second entry is missing at \emph{both} leaves.
\[
 (\alpha,\beta)
 \ \xrightarrow{\ \text{transfer}\ }\ (L_A[i],L_B[j])
 \ \xrightarrow{\ \text{align indices}\ }\ (L_A[u],L_B[u]).
\]
Two final pairs coincide if their indices agree and are disjoint
otherwise. We need to reach the last step for only a fraction
of the requests. The main difficulty in the first step is that
we must reuse the lists while other requests are still waiting.

\paragraph{Scheduling the requests.}
During one transfer, an old color should have only one new
partner. Otherwise two exchanges involving that old color could
conflict. We split the old colors into sides $A,B$ and retain
requests with $\alpha\in A$ and $\beta\in B$. Since the two colors
are distinct, a random split would retain a quarter in expectation.
Appendix~\ref{star:visits} gives a deterministic bit-by-bit split
that retains at least $f/4$.

Each list can accommodate at most $s$ distinct old colors at a
time. We partition each side into blocks of size at most $s$ and
process pairs of blocks, one from each side, in a fixed order.
Processing one pair is a \emph{visit}. Each retained request is
due at the unique visit containing its two old colors. There
are at most $\lceil q/s\rceil^2$ visits. A retained request is
\emph{pending} until its visit or until we discard it. We release
the group once before the visits, even if no request remains.
Both lists stay active throughout the round.

\paragraph{Transferring a mark.}
At a nonempty visit, map the two blocks injectively into $L_A$
and $L_B$, respectively. This gives disjoint pairs of old and
new colors. Consider a mark where the old color is missing.
Flipping its component in the corresponding pair makes the new
color missing there. If both colors are missing we simply change
which slot is marked. Thus a due request proposes at most
three component flips, one for its center and one for each leaf.

\paragraph{Protecting pending requests.}
Before computing these components we must account for the
requests due later. Each needs to keep all three old marks
and both choices of leaf. A proposed flip can occupy a marked slot, move
a color off a fan edge, or put that color at the leaf that would
receive it in a rotation. We say the component \emph{contacts}
a request if it can affect any of these positions. We count
contacts even with requests due at later visits.

To limit contacts, we orient every pending fan independently
by a fair coin at the start of each nonempty visit, before
computing the proposed flips. Both orientations preserve the
marks. For a fixed internal color, the choice determines which of two edges
at the center carries that color. A path approaching the center
from a leaf can continue along that color only if the choice
placed it at that leaf.

Tracing a path in both directions, as in Giliberti et al.%
~\cite{CoRR:abs-2611-38343}, accounts for every such fan edge.
Each is traversed toward its center in one direction. A path
through many distinct fans must therefore encounter many fresh
fair choices in at least one direction. Lemma~\ref{star:bound}
shows that with probability at least $1/2$ every proposed
component contacts at most $16\ell$ pending requests. We test
this bound before executing any flips and, if needed, try fresh
orientations from the same state.

\paragraph{Selecting compatible requests.}
Suppose $k$ pending requests are due. Join two of them if a
component proposed by either contacts the other. Each request
proposes at most three components, so its proposals contact at
most $D_0=48\ell$ requests. Many other requests might contact
it, but the whole conflict graph has at most $kD_0$ edges.
Deleting vertices of degree at least $4D_0$ leaves at least
$k/2$ vertices by the degree sum. A maximal independent set
among them accepts
\[
                        g\ge k/(8D_0)
\]
requests, since each chosen vertex covers at most $4D_0$
vertices in its closed neighborhood.

We perform the union of the accepted proposals, flipping a shared
component only once. All due requests leave the schedule. Among
requests due later, discard only those contacted by the executed
flips, at most $D_0g$ of them. Their holes remain for a later
round. Appendix~\ref{star:contacts} shows that each accepted
request obtains its new marks and that every remaining pending
request retains both choices.

\paragraph{Aligning the two new indices.}
An accepted request now lacks $L_A[i]$ at the center and $L_B[j]$
at both leaves. Since $s$ is a power of two, we can index each
list by bit strings of length $\log_2 s$. At the current bit,
pair the colors \emph{within} each list whose indices differ
only at that bit. Flipping one of their components toggles
that bit on its marks without disturbing any earlier agreement.

There is a constraint on the leaf list. If the two marked
components of a request make different decisions, the leaves
will no longer have a common marked color. We link those components
and call each connected group a \emph{class}. All components in
a class must make the same decision. On the center list each
component forms its own class.

A large class would couple too many requests. On the leaf list
we therefore split long paths and cycles of links by retiring
a few requests from that list, as detailed in
Appendix~\ref{star:align}. Retirement removes the requirement
to keep two marks equal and leaves the corresponding hole for
a later round.

\paragraph{Coordinating decisions across the lists.}
Two requests sharing a class may require different decisions.
To reduce these collisions, we sample a small subset of the $g$
accepted requests uniformly at the start of a trial. We keep
the same sample through all bits. At a given bit, a sampled request
can coordinate its two classes if it is still active on the
leaf list and is the only sampled request in each class.
Each such request pairs its two classes for this bit. No class
belongs to two pairs. For each pair we use one fresh fair coin.
\begin{itemize}
\item If the bits agree, flip both classes or neither, with equal
probability.
\item If the bits differ, flip exactly one class, choosing either
with equal probability.
\end{itemize}
In both cases the bits agree afterwards. Unpaired classes make
independent fair decisions. Although decisions across lists are coupled, each
class within one list uses a different fair coin. We can therefore
analyze collisions separately on each list.

\paragraph{Filling the selected holes.}
A sampled request paired at every bit finishes with equal indices.
Appendix~\ref{star:align} shows that with probability at least
$1/4$ a trial produces at least $g/(128\ell^2)$ such requests.
We repeat from the state just after the transfer, keeping the first
successful trial. With $O(\ell^2)$ independent trials the failure
probability is $n^{-\Omega(\ell)}$. The successful requests have
distinct marks, and their fans still use only old colors. By
Lemma~\ref{lem:finishpairs} we can fill at least $g/(192\ell^2)$
holes. These final exchanges use only new colors. Any rotation
acts on the accepted request's own edges and preserves the colors
used at its center. Thus the pending requests for the next visit
retain their old marks and both choices of leaf.

\begin{proof}[Proof of Lemma~\ref{lem:restore}]
For each visit $i$ let $g_i$ be its number of accepted requests.
Every retained request either reaches its visit or is discarded
at an earlier visit. At most $8D_0g_i$ requests reach visit $i$
as due requests, and at most $D_0g_i$ later requests are discarded
there. Charging each request once gives
\[
  f/4\le\sum_i(8D_0g_i+D_0g_i)=9D_0\sum_i g_i .
\]
Using~\eqref{eq:request-count}, the number of holes filled is at least
\[
 b_0+\frac{\sum_i g_i}{192\ell^2}
 \ \ge\ b_0+\frac{f}{4\cdot9\cdot48\cdot192\,\ell^3}
 \ \ge\ \frac{\lambda}{2^{20}\ell^3}.
\]
Rotations move holes only within their own stars. Each visit
uses $\widetilde O(m)$ work and $\polylog(n)$ span, including
the repeated trials of Appendix~\ref{star:sum}. All visits and
trials use the same released group. Since $q/s$ is polylogarithmic,
so is the number of visits. The conditional failure estimates
therefore give total failure probability $n^{-\Omega(\ell)}$
by a union bound.
\end{proof}

\subsection{Total work, span and probability of success}\label{sec:progress}

\begin{proof}[Proof of Theorem~\ref{thm:main}]
For $\Delta<R^{410}$, Algorithm~\ref{alg:main} uses the direct
extension in Appendix~\ref{sec:small} after the trivial case
$\Delta\le 1$. There are $O(q^5\ell)$ iterations, each using
$m\operatorname{poly}(q,\ell)$ work and $\operatorname{poly}(q,\ell)$
span. Since $q$ is polylogarithmic in this range, these bounds
suffice.

For $\Delta\ge R^{410}$ we first bound the number of rounds
assuming each call meets its guarantee. Each round uses one
group. Thus the same count bounds the cost of the extension
and verifies that the supply of groups suffices.

\paragraph{Batches.}
By Lemma~\ref{lem:interface}(ii) each vertex has at most $R^4$
adjacent centers. To form $G^2[C]$ we list all pairs of these
neighbors at each vertex, include adjacent pairs of centers,
then sort and remove duplicates. The number of records for
distance-two pairs is at most
$R^4\sum_v|N(v)\cap C|\le 2mR^4$.

The maximum degree of $G^2[C]$ is at most $R^7$. Each batch is
a maximal independent set among the remaining centers, so every
center left behind loses at least one neighbor. After at most
$R^7$ such deletions any remaining centers are isolated and all
enter the next batch. Thus at most $R^7+1$ batches suffice.

\paragraph{Number of groups.}
Equation~\eqref{eq:release} supplies the slack required by
\textsc{Round}. Put $p=2^{20}\ell^3$. By Lemma~\ref{lem:restore},
each call leaves at most a fraction $1-1/p$ of the current holes.
Consequently, $p$ rounds more than halve the number of holes,
since $(1-1/p)^p\le e^{-1}<1/2$. A batch starts with at most
$m<2^{2\ell}$ holes, so after at most $2\ell p$ rounds it has
no holes left. The number of groups needed is at most
\[
       (R^7+1)\,2\ell p\le2^{21}R^8\ell^4<R^9=w/(2s).
\]
Each batch therefore ends with a proper coloring of the present
graph. Releasing the unused groups completes the coloring of
$G$ with $d+w=\Delta+1$ colors.

\paragraph{Work and span.}
Lemma~\ref{lem:interface} accounts for Steps~1 and~2, including
the temporary coloring. Lemma~\ref{lem:core} accounts for the
residual coloring. Together these steps use $\widetilde O(m)$
work and $\polylog(n)$ span since $n\le 2m$. The construction
of $G^2[C]$, the maximal independent sets and the insertions
also fit these bounds. Step~4 makes only polylogarithmically
many calls to Lemma~\ref{lem:restore}, each within the same
bounds. Thus the entire algorithm uses $\widetilde O(m)$ work
and $\polylog(n)$ span on the stated event.

\paragraph{Probability of success.}
A later call can depend on earlier random choices. To bound the
probability of any failure we count the \emph{first} one. The
important distinction is when the randomness used in an estimate
is drawn.

\begin{itemize}
\item \emph{Fresh choices.} Fix any valid history just before
a call draws new random bits. A failure bound that holds for
every such history also bounds the probability that the first
failure occurs at this call. For instance, if the fan orientations
fail the contact test, we retry from the same state. For each
such checkable trial with constant success probability we allow
$O(\ell^2)$ independent attempts. The probability that all fail is
$\exp(-\Omega(\ell^2))$.

\item \emph{A sample used later.} The graph $H$ depends on the
sampled exterior matchings. We apply~\eqref{eq:pool} at the time
of sampling, when it gives one bound for \emph{all} relevant
sets simultaneously. In particular, it covers every set
we later test in $H$, even though the sample influences which
sets survive.

\item \emph{Choices shared between lists.} During index alignment
the two lists may use the same coin. Within either list the
decisions are independent fair bits conditional on the past,
and the next classes on that list depend only on its own state.
Even with the sample fixed, each list separately evolves as
if its classes used independent coins. Its class distribution
is therefore independent of the sample. Appendix~\ref{star:align}
bounds collisions on each list separately and adds their
expectations. Independence between the two lists is unnecessary.
\end{itemize}

There are only polynomially many events to count. A union bound
gives failure probability
$n^{O(1)}\exp(-\Omega(\ell^2))=n^{-\Omega(\ell)}$.
The checks in Section~\ref{sec:prelim} use $\widetilde O(m)$ work
and $\polylog(n)$ span. They pass on the success event, so the
two resource bounds hold together with high probability. On
every execution the checks and the sequential fallback ensure
a proper output.
\end{proof}
%
% !TeX root = ../Parallel-Edge-Coloring.tex
\section{Conclusion}\label{sec:conclusion}

For every maximum degree, we obtain a proper $(\Delta+1)$-edge
coloring in $\widetilde O(m)$ work and $\polylog(n)$ span with
high probability. The link between decomposition and extension
is the choice of which edges to color last. The centers exclude
sets of small deficit from the residual graph. The matchings
reduce its degree and determine when a spare color becomes
available at each neighbor of a center. These two properties
allow us to use the full budget of $d$ colors on the residual
graph and still coordinate the remaining recolorings in parallel.

It remains to reduce the logarithmic factors, particularly those
arising from the degree threshold and the size of the matching
blocks. A further question is whether the same work and span
can be achieved deterministically.
%

% \clearpage
% !TeX root = Parallel-Edge-Coloring.tex
\begingroup
\fontsize{9pt}{11.1pt}\selectfont
\phantomsection
\addcontentsline{toc}{section}{References}
\urlstyle{same}
\ExplSyntaxOn
\newcommand{\publicationlink}[1]{%
  \href{#1}{\textsc{\tl_if_in:nnTF{#1}{doi.org}{doi}{url}}}}
\ExplSyntaxOff
\setbibliographyfont{url}{\publicationlink}
\setlength{\emergencystretch}{2em}
\renewcommand*{\btxifchangecaseon}{\btxifchangecaseoff}
\btxifchangecaseoff
\setbibliographyfont{title}{\relax}
\setbibliographyfont{journal}{\emph}
\setbibliographyfont{jtitle}{\relax}
\AddToHookNext{cmd/thebibliography/after}{\setlength{\itemsep}{2pt}\setlength{\parskip}{0pt}\interlinepenalty=10000}
\bibliographystyle{babplain-fl}
\bibliography{Parallel-Edge-Coloring}
\endgroup

% \clearpage

\appendix
% !TeX root = ../Parallel-Edge-Coloring.tex
\section*{Appendix}
\phantomsection
\addcontentsline{toc}{section}{Appendix}
\subsection*{AI disclosure}
\phantomsection
\addcontentsline{toc}{subsection}{AI disclosure}
\label{app:ai}

We first used ChatGPT-6 Astra to explore a recursive approach to parallel edge
coloring. In our initial algorithm, we temporarily removed selected vertices and
edges to reduce the maximum degree. We then partitioned the remaining graph
into subgraphs, colored them recursively, and extended the coloring as we
restored the removed vertices and edges. Our analysis gave
$\widetilde O(mn^{2/5})$ work and $\widetilde O(n^{23/25})$ span.

With the assistance of ChatGPT-6.2 Astra, we refined the analysis of this
framework and obtained $\widetilde O(mn^{1/3})$ work and $\widetilde O(n^{1/2})$ span.
When further refinements yielded no improvement, we used ChatGPT-6.3 Astra
to explore and analyze additional techniques. This led to an algorithm with
$\widetilde O(m^{1+o(1)})$ work and $\widetilde O(n^{o(1)})$ span. Two recent preprints~\cite{CoRR:abs-2612-22370,CoRR:abs-2611-38343} helped us
obtain the bounds in Theorem~\ref{thm:main}.

ChatGPT-6.3 Astra also assisted with proof checking, drafting, and editing.
We used Codex separately to help draft the mathematical exposition and check
the references.
%
% !TeX root = ../Parallel-Edge-Coloring.tex
\section{Parameter bounds}\label{app:scales}

The coloring procedure uses $t=\ell^2$ cuts, and $R$ is the least
power of two at least $t^7$. The estimates below separate the
requirements of the coloring procedure from those of the matching
construction. The ambient $\ell$ stays fixed in every subproblem.

\paragraph{Coloring the two input graphs.}
With $t=\ell^2$, $R\ge t^7$ and $d>R^4$, the two terms in
Lemma~\ref{lem:flowtest} satisfy
\[
 \ell t^2/\sqrt d=o(1/\ell),\qquad t^3/\sqrt R\le1/\ell.
\]
This suffices both for the demand of the transfers and for the
independent rounding errors. The sampling rate $t/d$ in the
pairing gives failure probability $n\exp(-\Omega(t))=n^{-\Omega(\ell)}$.
The sum of polynomially many rounding failure probabilities of order
$d\,2^{-\ell^2}$ is $n^{-\Omega(\ell)}$.

\paragraph{Patches and matching blocks.}
For the large-degree construction, recall from Section~\ref{sec:patches}
that $K=4R$, $\tau=R^{-128}$, $\xi=R^{-130}$ and $k_*=R^{265}$.
We use $\Delta\ge R^{410}$ throughout the remaining estimates.
For the neighborhood searches, $\varepsilon=\tau/(8R)$ gives
$R^{5/2}=o(\varepsilon^2\Delta)$ and $R^4/\varepsilon=o(\Delta)$.
Each cut in the double cover halves the number of copies or better.
Consequently $a/\Delta^2\le32\tau(4K)^{90}=O(R^{-38})$,
so $\tau\le\eta=2^{72}a/\Delta^2\le R^{-24}$ for large $n$.
In particular $R^5\eta=o(1)$, as needed to exclude forbidden labels
at an omission.

The choice $\xi=\tau/R^2$ gives $K\xi/\eta\le4/R$. Thus the error
in extending a block cut in Lemma~\ref{lem:matching} is
$O(K\xi\Delta^2)=o(\eta\Delta^2)$. The common-neighbor
estimate requires $\ell^2=o(k_*\xi^2/K^4)$, which follows from
$k_*\xi^2/K^4=R/256$.

\paragraph{The number of matchings.}
We need large blocks for the matching algorithm and few previously
claimed pairs per vertex. Set $k_*=R^5/\xi^2$ and round
$\xi\Delta/k_*$ down to a power of two $w$. Then $wk_*/\Delta\le\xi$.
The large-degree assumption $\Delta\ge R^{15}k_*/\xi=R^{410}$
ensures $w\ge R^{15}$. Thus
\[
 s=w/(2R^9)>R^5,\qquad
 \Delta/s\le 4R^9 k_*/\xi .
\]
These estimates give enough labels for the shifts and a
polylogarithmic number of visits.

\paragraph{Exterior sampling and repairs.}
Since $w/\Delta\le\xi/k_*=R^{-395}$ and $\rho=w/D$, we have
$\rho(h+\sigma)\le (h/4+\ell^2/2)/100$ for every $h\ge0$.
The error in the occupied count per label is
$O(\ell^2\sqrt{K\Delta})=o(\eta\Delta)$ by $\eta\ge R^{-128}$.
The total imbalance after sampling and removing incidences at
candidate centers is at most
\[
 wK\sigma+O(\ell^3\sqrt{wK\Delta})+4wR^5=o(R^{-4}\Delta).
\]
For $L_0=R^5$ and $\lambda=R^{-16}$ we have
\[
 \frac{wL_0}{\Delta}\le R^5\xi/k_*=\xi^3,\qquad
 \ell^2 K=o(R^2),\qquad \ell^2 K R^2\xi=o(\lambda).
\]
Also $\xi^3\Delta\ge R^{20}$. Hence the first repair stage
uses at most $R^2\xi^3\Delta$ vertices per patch and neighborhood,
and the second at most $\xi^2\Delta/2$ per patch. In particular
$\xi^2=o(w\eta)$, so the repairs preserve the required total
occupancy bound.

\paragraph{Number of groups.}
There are at most $R^7+1\le R^8$ batches. The bound of
$2^{21}\ell^4<R$ rounds per batch in Section~\ref{sec:progress}
therefore gives fewer than $R^9$ groups in total.
%
% !TeX root = ../Parallel-Edge-Coloring.tex
\section{Sampling the cuts and choosing two labels}\label{app:core}

For the sampling in Section~\ref{sec:assign}, write $d$ for the
current budget, $m_B=|E(B)|$ and $A$ for the adjacency matrix of $B$.
We first bound the energy of the sampled graphs, then construct
the vertex pairing and the two-label assignment used in
Appendix~\ref{app:integral}.

\subsection{Energy bounds from neighborhoods and cuts}\label{app:energy}

We prove~\eqref{eq:energy} with $b=\lceil d/2\rceil$. A position at
$v$ is one of the $d$ incidences there, counting multiplicities.

\paragraph{Global estimate.}
Let $T$ be the vertices with slack. Each has at least one ground
edge, so $\sum_{u\in T}x_u^2$ is at most the energy on ground edges.
Each $v\notin T$ has at least $d/2$ neighbors in $T$. Average
$x_v^2\le2(x_v-x_u)^2+2x_u^2$ over them and sum over $v\notin T$.
Each real edge is used at most once and each $u\in T$ at most $d$
times. Thus
\[
 \sum_v x_v^2\le
 5\sum_{u\in T}x_u^2+\frac4d\sum_{uv\in E(B)}(x_v-x_u)^2
 \le5\en(x).
\]

\paragraph{Counting edges between consecutive levels.}
Order the absolute coordinates from largest to smallest, padding with zeros.
Taking absolute values cannot increase energy. Let $a_j$ be the
value at rank $jb$ for $1\le j\le R$. For a positive drop
$\delta_j=a_j-a_{j+1}$, the cut at its midpoint has between $jb$
and $(j+1)b-1$ vertices above it, so at least $b_*=R^2d/16$
edges cross, counting ground edges.

Call a vertex central if its value differs from the midpoint by
less than $\delta_j/4$. For at least $b_*/4$ edges, the interval
between their endpoint values overlaps $[a_{j+1},a_j]$ in length
at least $\delta_j/4$.
\begin{itemize}
\item If fewer than $b_*/(2d)$ vertices are central, at least
$b_*/2$ crossing edges avoid them and span the middle half.
\item Otherwise each central vertex has at least $d/2$ positions
leading outside the open interval. Indeed, fewer than $b$ vertices
lie strictly between the ranks and real neighbors are distinct.
Each such edge is counted once and spans at least $\delta_j/4$.
\end{itemize}
The intervals have disjoint interiors, so on each edge the squared
overlaps sum to at most its squared difference. Together with the
global estimate this gives
\[
 \en(x)\ge \frac{b_*}{64}\sum_{j=1}^{R-1}\delta_j^2,\qquad
 Rb\,a_R^2\le5\en(x).
\]
Cauchy--Schwarz now gives
\[
 a_1^2\le 2a_R^2+2R\sum_{j=1}^{R-1}\delta_j^2
       =O\bigl(\en(x)/(Rd)\bigr).
\]
This use of level sets follows the approach of spectral
partitioning~\cite{DBLP:conf/stoc/KwokLLGT13}.

Finally $z=(|x|-a_1)_+$ is supported on fewer than $b$ vertices. At least $d/2$ positions of
each such vertex lead to zero in $z$. Hence $(d/2)\|z\|_2^2\le\en(z)\le\en(x)$. For $|S|\le d$,
summing $x_v^2\le 2a_1^2+2z_v^2$ proves the second part of~\eqref{eq:energy}.

\subsection{Concentration estimates for random subgraphs}\label{app:concentration}

The sampled vertices will determine both a graph and the vector
on which we evaluate its energy. We therefore need one event on
which the quadratic form estimate holds for every vector.
We use the scalar Chernoff and Hoeffding bounds~\cite{DBLP:books/daglib/0035704} and
hypergeometric tail bounds for uniform sampling without replacement~\cite{DBLP:journals/dm/Chvatal79}. For a fixed positive definite quadratic form
$F$ on $N$ coordinates, let $X_i$ be independent random nonnegative quadratic forms with
$X_i\preceq h F$ and $\sum_i\EE X_i\preceq F$. Here $\preceq$ denotes comparison on all vectors.
For $h>0$ and $0<\varepsilon<1$,
\begin{equation}\label{eq:chernoff}
 \Pr\!\left[\exists y:\ \left|\sum_i (X_i(y)-\EE X_i(y))\right|>\varepsilon F(y)\right]
 \ \le\ 2N\exp\!\left(-\frac{\varepsilon^2}{3h}\right).
\end{equation}
Indeed, add $F-\sum_i\EE X_i$ in $\lceil1/h\rceil$ equal deterministic summands. In coordinates
where $F$ is the identity, the sum now has expectation $I$ and each summand has norm at most
$h$. The two matrix Chernoff tails~\cite{DBLP:journals/focm/Tropp12} give~\eqref{eq:chernoff}, since
the deterministic summands cancel upon centering. The simultaneous form allows $y$ to depend on
the sample.

\subsection{Extending values from a vertex sample}\label{app:extend}

We give a single argument for the random cuts and for the classes
defined by two cuts. The sample consists of copies of the original
vertices. We retain every edge between selected copies and every
edge from a selected copy to ground.

For a grounded Laplacian $M$, write $\en_M(x)=x^\top Mx$, with value zero
at ground. The Laplacian of the completed graph is $L=dI-A$, so $\en_L=\en$.
In the common-ground double cover of Chae et al.~\cite{CoRR:abs-2612-22370},
make two copies $v^+,v^-$ of each vertex, give both copies their $h_v$
ground edges and replace $uv$ by $u^+v^-$ and $u^-v^+$. Selecting one copy per
vertex induces precisely the crossing edges of the corresponding cut.
The full double cover has grounded Laplacian
\[
 L^\uparrow=\begin{pmatrix}dI&-A\\-A&dI\end{pmatrix}.
\]
Put $z_v=(x_{v,+}^2+x_{v,-}^2)^{1/2}$. The reverse triangle inequality
gives
\[
 (z_u-z_v)^2\le (x_{u,+}-x_{v,-})^2+(x_{u,-}-x_{v,+})^2 .
\]
Ground contributions agree, so $\en_L(z)\le\en_{L^\uparrow}(x)$. A set of at most
$d$ copies projects to at most $d$ vertices. Thus \eqref{eq:energy} gives
\begin{equation}\label{core:lift}
 \norm{x}_2^2\le5\en_{L^\uparrow}(x),\qquad
 \sum_{a\in S}x_a^2\le (C_1/R)\en_{L^\uparrow}(x)\quad (|S|\le d).
\end{equation}

\begin{lemma}[Vertex sampling]\label{lem:sample}
Partition the copies into fixed blocks of size at most four and sample a
subset of each block independently across blocks. Suppose every copy has
inclusion probability $\rho\ge1/8$. Whenever a real edge has both
ends in one block, assume that either both are sampled or neither is.
Let $V'$ be the sample and $M$ the grounded Laplacian of its induced
real edges and all its ground edges. With probability $1-n^{-\Omega(\ell)}$,
$M_{vv}\ge\rho d/2$ for every $v\in V'$, and every vector $x$ on $V'$
has an extension $y$ to all copies satisfying
\[
 y|_{V'}=x,\qquad \en_{L^\uparrow}(y)\le C_{\rm ext}\en_M(x)
\]
for an absolute constant $C_{\rm ext}$. In particular, both bounds in
\eqref{core:lift} hold on the sample with an extra factor $C_{\rm ext}$.
\end{lemma}

\begin{proof}
Write $E=\en_{L^\uparrow}$ and $E'=\en_M$. Treat ground as always
sampled with value zero. Let $P_v$ list the positions at $v$ leading
to sampled neighbors or ground. For all copies $v$, including those
outside the sample, $|P_v|\ge \rho d/2$ except with probability
$2n\exp(-\Omega(d))$. Indeed, omitting the at most three real neighbors
in the same block leaves independent contributions of size at most
four with total mean at least $\rho(d-3)$. Here each position leading
to ground contributes a separate deterministic unit. This proves the degree bound.

\paragraph{Averaging over neighbors.}
Given sampled values $x$, set
\[
 y_v=x_v\quad(v\in V'),\qquad
 y_v=\frac{1}{|P_v|}\sum_{u\in P_v}x_u\quad(v\notin V').
\]
We estimate the energy in two steps. First we bound the edges with
one missing endpoint. We then use the same argument to include edges
with both endpoints missing.

\paragraph{Variation among neighbors.}
Let $N_v$ be the list of all $d$ neighbor positions at a copy $v$.
For a sublist $P\subseteq N_v$ and values $z$ on the full cover, put
\[
 Q_v(P,z)=\frac1d\sum_{a,b\in P}(z_a-z_b)^2 .
\]
The sum is over ordered pairs, counting positions to ground with
multiplicity. For every $P$ we have two bounds,
\[
 Q_v(P,z)\le 4\sum_{a\in P}(z_a-z_v)^2,\qquad
 Q_v(P,z)\le 4\sum_{a\in P}z_a^2\le \frac{4C_1}{R}E(z).
\]
For the first, compare each pair of values through $z_v$. For the
second, compare them through zero and apply~\eqref{core:lift}, using
simplicity away from ground. Summed over any set of copies $v$,
the first bound gives at most $8E(z)$, since each edge has at most
two ends. If all these copies and the neighbor positions used are sampled,
the bound is $8E'(z|_{V'})$.

Here is the sampling estimate used in both steps. Take any fixed
collection of blocks and let $U$ consist of their copies. Fix
sublists $D_v\subseteq N_v$ for $v\in U$ before sampling these
blocks. The sublists may depend on the sample in the other blocks.
With high probability, simultaneously for all $z$,
\begin{equation}\label{core:variation}
 \rho\sum_{v\in U}Q_v(D_v,z)
 \le \sum_{v\in U\cap V'}Q_v(D_v,z)+E(z)/\ell .
\end{equation}
Indeed, conditional on the other blocks, the right-hand sum has
expectation equal to the left-hand side. Group its terms by block.
The resulting independent forms are bounded individually by
$16C_1 E/R$ and in sum by $8E$. Apply~\eqref{eq:chernoff} with
reference $8E$ and tolerance $1/(8\ell)$. The failure probability
is at most $4n\exp(-\Omega(R/\ell^2))$.

\paragraph{Edges with one missing endpoint.}
Let $X$ be their total energy, including ground edges at missing
copies. Since $y_v$ is an average, expanding the squares gives
\[
 X=\sum_{v\notin V'}\sum_{a\in P_v}(y_v-y_a)^2
   =\sum_{v\notin V'}\frac{d}{2|P_v|}Q_v(P_v,y)
   \le 8\sum_{v\notin V'}Q_v(P_v,y).
\]
To use~\eqref{core:variation}, we must know the sampled positions
before revealing which copies in $U$ are sampled. Color the blocks red
and blue, treating ground as blue. Use the red blocks for $U$, and
take $D_v$ to be the sampled blue positions at $v$. Once we reveal
the blue sample, these sublists are fixed. The sum over sampled red
copies in~\eqref{core:variation} is at most $8E'(x)$ for $z=y$.

Before sampling, fix $O(\ell)$ such colorings so that each choice
of a block and at most two other blocks has the first block red
and the others blue in at least a $1/16$ fraction of the colorings.
Independent fair colors give this pattern with probability at least
$1/8$, so Chernoff's bound and a union bound over the triples prove
existence. The colorings are used only in the proof.

If $v$ is missing, no position in $P_v$ belongs to its own block,
by the within-block assumption. Thus each term in $Q_v(P_v,y)$
appears in at least a $1/16$ fraction of the left-hand sums.
Take a union bound over the fixed family. Averaging~\eqref{core:variation} over the colorings yields
\[
 \frac{\rho}{16}\sum_{v\notin V'}Q_v(P_v,y)
 \le 8E'(x)+E(y)/\ell .
\]
Hence $X=O(E'(x))+O(E(y)/\ell)$.

\paragraph{All edges.}
Now apply~\eqref{core:variation} with all blocks and $D_v=N_v$.
At sampled copies, the incident edges have either both endpoints
sampled or just one. Summing the variation bound therefore gives
\[
 \rho\sum_v Q_v(N_v,y)
 \le 8\bigl(E'(x)+X\bigr)+E(y)/\ell .
\]
For a missing copy $v$, Jensen's inequality gives
\[
 \sum_{u\in N_v}(y_u-y_v)^2
 \le \frac1{|P_v|}\sum_{u\in N_v}\sum_{a\in P_v}(y_u-y_a)^2
 \le 16 Q_v(N_v,y).
\]
Every edge outside the sample has a missing endpoint. Adding the
last bound over missing copies to $E'(x)$ gives
$E(y)\le O(E'(x))+O(E(y)/\ell)$. Absorbing the final term proves
the lemma, since $\rho\ge1/8$ and all estimates hold simultaneously
for every choice of the sampled values.
\end{proof}

\subsection{Pairing vertices before drawing the cuts}\label{app:pairing}

To prove~\eqref{core:pairing} for Appendix~\ref{app:cross}, we pair
along a tree in a connected sample of low energy.

In any of the grounded graphs above with at least $d/8$ positions per
vertex and $\norm{x}_2^2=O(E(x))$, average
$x_v^2\le2(x_v-x_u)^2+2x_u^2$ over the positions at $v$. Simplicity
away from ground gives
\begin{equation}\label{core:point}
 x_v^2\le \frac{16}{d}\bigl(E(x)+\norm{x}_2^2\bigr)=O(E(x)/d).
\end{equation}
In particular, each individual edge contributes $O(E(x)/d)$.
This bound permits a uniform sampling rate in a sparsification
argument inspired by Spielman and Srivastava~\cite{DBLP:journals/siamcomp/SpielmanS11}.

Set $p=t/d$ with $t=\ell^2$. Independently retain each real edge
with probability $p$ and, at each $v$, one edge to ground with
probability $\min\{1,ph_v\}$. Only uniform integers below $d$ are needed.
For the analysis give a retained ground edge weight
$\max\{1,ph_v\}$ and all other edges weight one.

Expected energy is $p\en_L$. After dividing by $p$, the random
terms have expected sum at most $\en_L$ and each is bounded by
$O(1/t)\en_L$ by~\eqref{core:point}. Apply~\eqref{eq:chernoff}
with tolerance $1/2$ and restore the deterministic terms. With
high probability the weighted energy lies between $p\en_L/2$
and $2p\en_L$ for all vectors. The lower bound rules out a
component disjoint from ground by its indicator. Dropping weights
preserves connectivity and the upper bound.

Root a spanning tree of the sample at ground. At a nonroot vertex pair
the children passed up from below in arbitrary pairs. If one remains,
pair it with the vertex itself. Otherwise pass the vertex up. At ground
pair the remaining children, leaving any singleton joined to ground.
A vertex passes up precisely when its subtree has odd size, so subtree
sums and sibling ranks implement this rule in parallel. The paths for
the pairs and singletons are edge-disjoint and have length at most two.
The squared difference along each path costs at most twice its energy.
Thus for every vector $a$,
\begin{equation}\label{core:pairing}
 \sum_{\{v,w\}\ {\rm paired}}(a_v-a_w)^2
 +\sum_{v\ {\rm single}}a_v^2
 \le (4t/d)\en_L(a).
\end{equation}

Call a pair or singleton a \emph{sign block}. Use this pairing for all
cuts. In each cut give partners opposite signs in a uniformly random
order and each singleton a fair sign, independently across blocks and
cuts. For two specified cuts, the common eligible real edges
join complementary sign strings. For each complementary pair of strings
retain the positive copy at vertices with the first string, the negative
copy at vertices with the other, and neither copy elsewhere. This induces
exactly the corresponding part of the common graph with its ground edges.
Blocks for Lemma~\ref{lem:sample} consist of both copies of all vertices
of a sign block. Each copy has marginal $1/4$. A within-block
real edge joins partners, so retention of one endpoint implies retention
of the other.

Let $K$ be the product of the common unsigned incidence matrix and its
transpose. Signing the rows by the first cut converts each real column
to a difference up to sign, so conjugating $K$ by these signs gives a
grounded Laplacian. The parts for complementary strings are disjoint
after deleting the ground row. Lemma~\ref{lem:sample} and
\eqref{core:point} give, with high probability,
\begin{equation}\label{core:common}
 \norm{x}_2^2\le C_2 x^\top Kx,\qquad
 x_v^2\le (C_2/d)x^\top Kx\quad\text{for each }v .
\end{equation}
Both bounds hold for principal submatrices by extension by zero.

\subsection{Eligible pairs and the transfer rule}\label{app:shares}

Fix the budgets and sign blocks satisfying~\eqref{core:pairing}.
Draw $t=\ell^2$ independent cuts and write $s_i(v)$ for the sign
of $v$ in cut $i$. The eligible set $I_e$ has size $t$ for ground
edges and edges between partners, and binomial size of mean $t/2$
otherwise. Check that $|I_e|\ge t/3$ for every object. By a Chernoff
bound and a union bound this test fails with probability $n^{-\Omega(\ell)}$.

Keep equations on $S=\{v:\deg_B(v)>\min_i r_i\}$ as in
Section~\ref{sec:assign}. Assign real edges disjoint from $S$ any
eligible label and discard ground edges outside $S$. Expanding
those in $S$ costs $O(m_Bt)$ records since $d|S|\le2m_Bt$.
Write $u_e$ for the unsigned incidence column of a retained object,
restricted to $S$. Keep its original eligibility list even when
only one endpoint remains. If $S$ is empty, proceed
to Appendix~\ref{app:bipartite}.

\paragraph{One uniform pair per object.}
Independently choose $P_e$ by a uniform integer below
$\binom{|I_e|}{2}$ indexing the unordered pairs in $I_e$.
For $P_e=\{j,k\}$ split each discarded share $\theta_i=r_i/d$
between $j$ and $k$. Symmetry under exchanging sender and recipient
fixes the three amounts for $i,j,k$. Their incident sums must be
$\theta_i,\theta_j,\theta_k$, so adding the first two and
subtracting the third gives
\begin{equation}\label{core:exchange}
 \text{amount sent from }i\text{ to }j
 =\frac{\theta_i+\theta_j-\theta_k}{2}.
\end{equation}
Interchanging $j,k$ gives the other amount. The two sum to
$\theta_i$ and each is $1/(2t)+O(1/d)>0$ since $|r_i-d/t|\le1$.

\paragraph{Exact arithmetic on a binary grid.}
Before drawing cuts, round each $r_i/d$ down to a multiple of
$\gamma=2^{-B_0}$, where $B_0=\ell^2$. Add $\gamma$ to the
first few labels until the sum is one. The rounded shares, now denoted by
$\theta_i$, change by at most $\gamma$ and preserve the symmetry
of~\eqref{core:exchange} on the $\gamma/2$ grid.

Write $\beta_{e,ij}$ for the transfer from $i$ to $j$, negative
for the reverse transfer and zero if both labels are retained
or both discarded. Adding the $t-2$ incoming amounts to $\theta_j$
gives the final shares
\begin{equation}\label{core:unit}
 a_{ej}=\frac{1+(t-1)(\theta_j-\theta_k)}{2},\qquad
 a_{ek}=1-a_{ej},\qquad a_{ei}=0\quad(i\notin P_e).
\end{equation}
Since $|\theta_j-\theta_k|\le 1/d+2\gamma$, both retained shares
lie in $[1/4,3/4]$. For every $i$ we have
\begin{equation}\label{core:first}
 \sum_{j\ne i}\beta_{e,ij}=\theta_i-a_{ei},
 \qquad \beta_{e,ij}=-\beta_{e,ji}.
\end{equation}
%
% !TeX root = ../Parallel-Edge-Coloring.tex
\section{Feasibility and rounding of the edge assignment}\label{app:integral}

For Lemma~\ref{lem:adjust} we bound the corrections for transfers
and rounding separately, then compute both in one solve. We impose
constraints on $S$ from Section~\ref{sec:assign}. For $S=\varnothing$
go directly to Appendix~\ref{app:bipartite}.

For distinct labels $i,j$, the objects retaining $\{i,j\}$ are
\emph{flexible}. They must return the net transfer
$b_{ij}=\sum_e u_e\beta_{e,ij}$ to $i$. Their own $\beta_{e,ij}$
vanish, so we can expose the flexible graph before revealing the
directions of the transfers generating this demand.

\subsection{A bound on the change of each share}\label{app:two-labels}

Let $U_{ij}$ have the flexible columns $u_e$ and put $D=U_{ij}U_{ij}^\top$.
Here $D$ is local to the system of~\eqref{eq:mainflow}.
For any demand $b$ the changes $U_{ij}^\top D^{-1}b$ have the required
incident sums since $U_{ij}(U_{ij}^\top D^{-1}b)=b$. We will prove
invertibility and bound the size of the changes. We will use the same
bound again when the target counts are rounded to integers.

\paragraph{The graph of a pair.}
Partition the vertices by the product $s_i(v)s_j(v)$.
Fix one class $T$ and consider its constrained vertices $A=S\cap T$.
Every real edge eligible for both labels lies within one class.
In particular $D$ is block diagonal on the two classes. Multiply
each incidence row on $A$ by its sign $s_i(v)$.
Each two-end column now has opposite signs, and a single-end
column represents an edge to ground. Let $M$ be the resulting
grounded Laplacian of the flexible objects, and $K$ the corresponding
Laplacian of \emph{all} objects eligible for both labels.
In the notation of~\eqref{core:common}, this $K$ is the principal
submatrix on $A$ conjugated by the diagonal signs $s_i(v)$.
Extending vectors by zero and changing signs preserve their norms
and the absolute values of their coordinates. Thus the estimates
there apply on $A$. We omit empty blocks.

For a vector $x$ on $A$, write $\en_M(x)=x^\top Mx$ and similarly
for $K$. Extend $x$ by zero to the other vertices of $T$. Select
copy $s_i(v)$ at each $v\in T$ in the double cover, and neither copy
elsewhere. As in Appendix~\ref{app:core}, the energy on this sample
is $\en_K(x)$. With high probability,
\begin{equation}\label{eq:flexible}
 \en_K(x)\le t^2\en_M(x)\qquad\text{for every }x.
\end{equation}
Indeed, fix cuts with all eligibility lists of size at least $t/3$.
Each object eligible for both labels
independently keeps the pair with probability
$1/\binom{|I_e|}{2}\ge 2/t^2$. The flexible graph therefore contains
an independent sample of rate $2/t^2$, by using the same uniform
random number for the two inclusion tests on each edge.
By~\eqref{core:common}, an individual edge contributes $O(\en_K(x)/d)$.
Apply~\eqref{eq:chernoff} to the uniform sample, dividing its
contributions by the rate and taking reference $\en_K$ and tolerance
$1/2$. The failure probability is at most $2n\exp(-\Omega(d/t^2))$.
This proves~\eqref{eq:flexible} and positive definiteness.

Let $y$ be the extension of the sampled values by neighbor averages
in Lemma~\ref{lem:sample}, and put $E(y)=\en_{L^\uparrow}(y)$.
The estimates we need for this class are
\begin{equation}\label{core:receiver}
 E(y)\le C_{\rm ext}\en_K(x)\le C_{\rm ext}t^2\en_M(x),\qquad
 M_{aa}\ge d/(8t^2)\quad (a\in A).
\end{equation}
For the degree bound test~\eqref{eq:flexible} on a coordinate vector
and use the sampled degree bound $d/8$. Both conclusions concern
just the sample in this class and its flexible graph.

\paragraph{From a random demand to a small flow.}
Let $r$ be the restriction of a demand to $A$ after multiplying its
entries by $s_i$. A potential $\phi=M^{-1}r$ changes a share by the
difference of the two endpoint potentials, up to sign, with ground
at zero. We give a sufficient condition for every potential to be small.

\begin{lemma}[Bounding potentials by testing demands]\label{lem:flowtest}
Fix the graphs satisfying~\eqref{core:receiver}. Suppose that for each
fixed vertex $a$ and each fixed vector $x$ on $A$ the bounds
\begin{equation}\label{core:tests}
 |r_a|\le O(\ell\sqrt d),\qquad
 |x^\top r|\le O(\sqrt{d E(y)})
\end{equation}
hold except with probability $\exp(-\Omega(\ell^2))$ per test, where
$y$ extends $x$ as above. The second bound need only hold for an
individually specified $x$. Then with high probability
\[
 \|M^{-1}r\|_\infty
 \le O\!\left(\frac{\ell t^2}{\sqrt d}+\frac{t^3}{\sqrt R}\right)
 =O(1/\ell).
\]
\end{lemma}

\begin{proof}
The equation at $a$ says that its potential is the average of its
neighbors' potentials plus the local demand divided by its degree.
Let $h=M_{aa}$, and let $N$ be its nonground neighbors. The real
edges are simple, so $|N|\le h\le d$. With $x=M^{-1}\vx_N$,
symmetry gives
\[
 h\phi_a=r_a+\sum_{v\in N}\phi_v=r_a+x^\top r .
\]
Thus just one vector per vertex is needed, determined before the
demand is revealed. The local bound in~\eqref{core:lift} applies
to the copies of $N$. Consequently
\[
 E(y)\le C_{\rm ext}t^2\en_M(x)
 =C_{\rm ext}t^2\sum_{v\in N}x_v
 \le C_{\rm ext}t^2\sqrt{h C_1 E(y)/R}.
\]
It follows that $E(y)=O(t^4 h/R)$. Applying~\eqref{core:tests} and
dividing by $h$ gives
\[
 |\phi_a|\le O\!\left(\frac{\ell\sqrt d}{h}
             +t^2\sqrt{\frac{d}{hR}}\right).
\]
Use $h\ge d/(8t^2)$ and take a union bound over the vertices.
The last estimate follows from $t=\ell^2$, $R\ge t^7$ and $d>R^4$.
\end{proof}

\subsection{Cancellation of the transfers}\label{app:cross}

\begin{lemma}[Correction for the transfers]\label{lem:cross}
With probability $1-n^{-\Omega(\ell)}$, for every pair $i,j$,
each entry of $U_{ij}^\top D^{-1}b_{ij}$ has magnitude at most $1/16$.
\end{lemma}

\begin{proof}
We verify the two bounds in~\eqref{core:tests} for the signed
restriction $r$ of $b_{ij}$. Call the vertices of $T$ receivers
and the other vertices senders. Partners have opposite signs in
both cuts, so they always belong to the same class.

\paragraph{Leaving the directions random.}
Reveal the two classes, all other cuts, and the signs of $i,j$
at receivers. There are two possibilities for an object that
contributes to $r$.
\begin{enumerate}
\item \emph{Both labels are eligible.} For each such object in
$T$, including ground objects, reveal the chosen pair except that
the two choices $\{i,k\}$ and $\{j,k\}$ for any fixed third label
$k$ are left indistinguishable. They are equally likely and give
opposite transfers of the same magnitude by~\eqref{core:exchange}.
In particular we know exactly which objects kept $\{i,j\}$.
\item \emph{Exactly one label is eligible.} Such an edge $vw$ joins
a sender $v$ and a receiver $w$. Replace its one eligible label
among $i,j$ by a blank and reveal the uniform pair on this list.
If the blank is chosen with $k$, the magnitude is
$(\theta_i+\theta_j-\theta_k)/2$ whichever label fills the blank.
Otherwise the transfer is zero. If $s_i(v)=s_i(w)$ then $j$ is
eligible, so a nonzero transfer goes from $i$ to $j$. If the signs
differ the transfer is reversed. After signing the equation at $w$,
the contribution is therefore $s_i(v)|\beta_{vw,ij}|$ in both cases.
\end{enumerate}
The graphs $M,K$ and the extension rule are now fixed. The remaining
coins relevant to $r$ are independent, one per unresolved internal
choice and one per sender sign block. Indeed, for each sender block
we have exposed only the product of its two independent cut signs,
and the blank hides the eligible name. The many transfers from one
sender share a single coin. Their sum determines the coefficient of this coin in the concentration
bound.

We use this exposure before testing global success. For analysis
only, give an object with fewer than $t/3$ eligible labels no pair
and zero transfers, and allow draws also on discarded real edges.
The failure of any list-size test is charged separately. On edges
joining the classes, list size is independent of the name in the blank.
For a fixed receiver class $T$ we impose only the estimates
in~\eqref{core:receiver} for that class. They depend on the exposed
data alone. We analyze the other class with its own exposure and
take a union bound afterwards. Conditioning on success for both
classes at this step could bias the sender signs.

\paragraph{The local demand.}
At a vertex $a$ there are at most $d$ terms. An internal coin affects
one term, and a sender coin affects at most two terms by simplicity.
Each transfer has magnitude at most $1/t$. Hoeffding's inequality
therefore gives the first bound of~\eqref{core:tests}.

\paragraph{The weight of a sender.}
Write $z_{vw}=|\beta_{vw,ij}|\le1/t$. For each sender $v$ and
sign $\sigma$, with high probability
\begin{equation}\label{core:coefficient}
 B_{v,\sigma}:=\sum_{w\in T:\,w\sim_B v,\,s_i(w)=\sigma} z_{vw}
 =\alpha d+O\!\left(\frac{\ell\sqrt d+h_v+1}{t}\right)
\end{equation}
for a common $0\le\alpha\le1/t$. To see this, consider the experiment
before the exposure and fix all signs of $v$ with $v\notin T$. Each
neighbor outside its sign block has probability $1/4$ of belonging to
$T$ with the specified sign. Its crossings in the other cuts are
independent fair bits. Define $\alpha$ as the expected contribution
of one such neighbor, including the factor $1/4$ and a zero
contribution for a short list. It is the same for both signs and
independent of $v$. At most $h_v+1$
positions are missing. Different neighbor blocks contribute
independently, each in $[0,2/t]$. Hoeffding's inequality and a
union bound prove the estimate. Its truth is already determined
by the exposed data.

\paragraph{A weighted sum of demands.}
For a fixed $x$ and its extension $y$, we bound the sum of squares
of the coefficients of the remaining fair signs in $x^\top r$.
An internal coin has coefficient equal, up to its transfer size,
to a difference of endpoint values in $K$. All internal coins together
therefore contribute at most $\en_K(x)/t^2\le E(y)/t^2$.

For senders the coefficient before pairing is
\[
 C_v=\sum_{w\in T:\,w\sim_B v}z_{vw}y_{w,s_i(w)}.
\]
The value at an unconstrained receiver is zero. Let
$\bar y_v=(y_{v,+}+y_{v,-})/2$. We compare $C_v$ with
$2\alpha d\bar y_v$ in two steps.
\begin{enumerate}
\item Replace each receiver value by the value at the adjacent
copy of its sender. The sum of squared errors is at most
\[
 \sum_{v\notin T}\left(C_v-\sum_{\sigma=\pm1}
          B_{v,\sigma}y_{v,-\sigma}\right)^2
 \le (d/t^2)E(y).
\]
Indeed, there are at most $d$ weights of size at most $1/t$ in
each sum. Apply Cauchy--Schwarz and charge each cover edge once.
\item Replace both weights $B_{v,\sigma}$ by $\alpha d$.
By~\eqref{core:coefficient} the total squared error is at most
\[
 O(1)\sum_{v,\sigma}\frac{\ell^2 d+h_v^2}{t^2}y_{v,\sigma}^2
 =O(d/t)E(y).
\]
Here $\ell^2=t$, the global estimate in~\eqref{core:lift} bounds
the squared values, and $h_v^2\le dh_v$ uses the ground edges.
\end{enumerate}
Thus the errors in this comparison have total square $O(d/t)E(y)$.
Partners $v,v'$ use opposite signs, so their coin has coefficient
$C_v-C_{v'}$ up to sign. Taking differences at most doubles the
squared errors. For the leading terms the pairing bound
\eqref{core:pairing}, including singletons, gives at most
\[
 (2\alpha d)^2(4t/d)\en_L(\bar y)=O(d/t)E(y),
\]
since $2\en_L(\bar y)\le E(y)$ by averaging the two copies of each
edge. The total squared coefficient sum is therefore $O(d/t)E(y)$.
Hoeffding gives $|x^\top r|=O(\ell\sqrt{d E(y)/t})=O(\sqrt{d E(y)})$
except with probability $\exp(-\Omega(\ell^2))$.

Lemma~\ref{lem:flowtest} now bounds every potential by $O(1/\ell)$.
Each change in a share is a difference of two such potentials,
with the potential at ground set to zero.
A union bound over both classes and all pairs gives the assertion
for sufficiently large $n$.
\end{proof}

\subsection{Feasible counts before rounding}\label{app:counts}

For $i<j$ let $m_{ij}=m_{ji}=U_{ij}\vx$. The target counts of
Section~\ref{sec:correct} are
\begin{equation}\label{core:counts}
 z_{ij}=\sum_{e:\,P_e=\{i,j\}}u_e a_{ei}+b_{ij},
 \qquad z_{ji}=m_{ij}-z_{ij}.
\end{equation}
By antisymmetry and~\eqref{core:first}, for each $v\in S$,
\[
 \sum_{j\ne i}z_{ij}(v)
 =\sum_{e\ni v}\left(a_{ei}+
   \sum_{j\ne i}\beta_{e,ij}\right)
 =d\theta_i=r_i+O(d\gamma).
\]
To see feasibility, for each flexible column $u$ add
$u^\top D^{-1}b_{ij}$ to its share on $i$ and subtract the same
amount from its share on $j$.
Since $D=U_{ij}U_{ij}^\top$, this realizes~\eqref{core:counts}.
Each change is at most $1/16$ in magnitude by Lemma~\ref{lem:cross},
and initial shares lie in $[1/4,3/4]$. Thus $0\le z_{ij}\le m_{ij}$.
We compute the counts directly and defer the solve to~\eqref{core:combined}.

\subsection{Rounding counts and edge assignments}\label{app:rounding}

The same rounding rule applies to local counts, individual shares
and recursive splits of bipartite graphs.

\paragraph{Rounding along trails.}
We use binary rounding~\cite{DBLP:conf/swat/DoerrFKO06} with the
marginal expectation property of dependent rounding%
~\cite{DBLP:journals/jacm/GandhiKPS06}. Let a bipartite multigraph
have nonnegative dyadic edge values and integer capacities.
Make each constrained incident sum $z$ integral by adding an edge
of value $\lceil z\rceil-z$ and capacity one to a private
unconstrained leaf.

At denominator $2^j$ with $j\ge1$, mark edges with odd numerators.
Each constrained vertex has even marked degree since its sum is
integral, so we can pair the marked ends there.
Leave unconstrained ends unpaired. Along each resulting trail
alternately add and subtract one from the odd numerators, choosing
the first sign by an independent fair coin. Closed trails are even
by bipartiteness, so changes cancel at every paired occurrence.
Odd numerators lie strictly between even capacity bounds, making
either sign feasible. Halve the numerators and denominator and
repeat until integral, using sorting and list ranking per level.

Each update has conditional mean zero and total change per edge
is bounded by a finite partial sum of $\sum_{j\ge1}2^{-j}$, hence
is less than one. Each edge therefore rounds to its floor or
ceiling with its original expectation. Deleting the private edge
leaves $\lceil z\rceil$ minus its rounded value, giving the same
guarantee for $z$. For any integer $r$ with $|z-r|<1$, the
probability of missing $r$ is exactly $|z-r|$.

\paragraph{Local counts.}
At each $v\in S$ independently round the pair--label graph of
Section~\ref{sec:correct}, using capacity $m_{ij}(v)$ for both
$z_{ij}(v)$ and $z_{ji}(v)$ and constraining all original vertices.
By~\eqref{core:exchange} the grid is $\gamma/2$, so $B_0+1$ levels
suffice. The rounded $\widehat z_{ij}(v)$ preserve integer pair
totals and miss a given label total $r_i$ with probability $O(d\gamma)$.

\paragraph{Effect of rounding on the corrections.}
Fix the state before local rounding. For $i<j$ the entries of
$\varepsilon=\widehat z_{ij}-z_{ij}$ are centered, independent across
vertices and smaller than one in magnitude. We can use
Lemma~\ref{lem:flowtest} again. For the signed restriction $r$ of
$\varepsilon$ the first test is immediate. For each fixed $x$,
Hoeffding's inequality gives
\[
 |x^\top r|\le O(\ell\|x\|_2)
 \le O(\ell\sqrt{E(y)})\le O(\sqrt{d E(y)})
\]
except with probability $\exp(-\Omega(\ell^2))$, by~\eqref{core:lift}.
Thus all share changes due to rounding are at most $1/16$ in
absolute value with high probability. We take a union bound with the
label failures only after this estimate, preserving independence.
Together with Lemma~\ref{lem:cross} and the invertibility
established in Appendix~\ref{app:two-labels}, this proves
Lemma~\ref{lem:adjust}.

\paragraph{One solve per pair.}
Solve the combined system
\begin{equation}\label{core:combined}
 Dp=\widehat z_{ij}-\sum_{e:\,P_e=\{i,j\}}u_e a_{ei}
    = b_{ij}+\varepsilon,
 \qquad x_{ei}=a_{ei}+u_e^\top p,\quad x_{ej}=1-x_{ei}.
\end{equation}
The exact shares realize the integer counts and lie in $[1/8,7/8]$
since $1/4-2/16=1/8$. Signing the rows and columns of $D$ by cut $i$
gives a grounded Laplacian with one unit edge per column. A column
with one endpoint represents an edge to ground. Positive definiteness in~\eqref{eq:flexible}
implies connectivity to ground. The signed right-hand side is
dyadic with polynomial magnitude and polylogarithmic bit length.
Apply Lemma~\ref{lem:solver}, undo the signs and round $x_{ei}$
to spacing $\gamma$. This gives values in $[0,1]$ with $O(\gamma)$
error per object.

Use cut $i$ for the bipartition, replacing each missing endpoint
by a private unconstrained leaf on the opposite side. Round with
unit capacities and constraints on $S$, assigning ones to $i$ and
zeros to $j$. Each constrained sum differs from $\widehat z_{ij}(v)$ by
$O(d\gamma)$ before rounding, so it misses its target with
probability $O(d\gamma)$.
Counts for $j$ follow by complementation. Discarding ground edges
and restoring the other endpoints leaves the real edges in eligible
parts within their degree budgets on success.

\subsection{Bipartite edge coloring and work analysis}\label{app:bipartite}

Give the parts disjoint palettes of sizes $r_i$. A part of budget
one is a matching. For budget $r>1$ put $h=\lfloor r/2\rfloor$
and round the edge values $x=\gamma\lfloor h/(r\gamma)\rfloor$
with unit capacities, constraining every nonisolated vertex.
At degree $k\le r$ the number $Y$ of ones satisfies
\[
  Y\le\lceil kx\rceil\le h,\qquad
  \EE Y=kx\ge kh/r-k\gamma\ge k-(r-h)-k\gamma .
\]
Since $Y$ rounds $kx$ to its floor or ceiling, it falls below
$k-(r-h)$ with probability at most $k\gamma$. Recurse on both parts
with budgets $h,r-h$ and disjoint palettes. Conditional on previous
levels, summing over degrees gives failure at most $2m_B\gamma$
per level. Each of the $O(\log d)$ levels uses $O(m_B)$ records,
including one private edge per nonisolated vertex.

There are $O(m_Bt)$ objects after expansion. Each uses $O(t)$
transfer records, grouped by label pair and endpoint by sorting.
The local rounding graphs have $O(|S|t^2)$ records in total.
The $O(t^2)$ systems in~\eqref{core:combined} have disjoint flexible
column sets. All counts of cuts, binary levels and retries are
polylogarithmic. Including graph sampling, aggregation, the sparse
solves and all rounds of binary rounding, the work is
$\widetilde O(m_B+n)$ and the span is $\polylog(n)$. With $t=\ell^2$ and $d>R^4$ we have $d/t^2\ge t^{26}$.
A union bound over all trials,
systems and rounded sums, using the respective conditional estimates,
gives failure probability $n^{-\Omega(\ell)}$. These are the cost and precision bounds used
in the proof of Lemma~\ref{lem:core}.
%
% !TeX root = ../Parallel-Edge-Coloring.tex
\section{Construction of the dense subgraphs}\label{app:patch}

We prove Lemma~\ref{lem:patch}. For each target we need a
large overlap with one patch, and all patches used for the
matchings must be disjoint. We first grow candidate sets so
that each target contains almost all of some candidate. We then
extract a dense region with the required cut bound from each
candidate. The last step retains a maximal disjoint family.
The overlap guarantee holds simultaneously for all targets, so
none need to be enumerated.

\subsection{Growing dense subgraphs from neighborhoods}

Set $\varepsilon=\tau/(8R)$ and $L=R^4/\varepsilon$. A vertex of
degree at least $\Delta/2$ is called high. Independently mark each
vertex with probability $L/\Delta$ and use only high marked vertices
as starting points. If $m<\Delta^2/10$, skip the searches and
return no patches. Indeed, a target $Y$ would have
$2|E(G[Y])|=\Delta |Y|-b_G(Y)\ge\Delta^2/4-R^{5/2}\Delta$.

Run the searches in parallel. From each starting vertex $u$
initialize $U=N[u]$ and repeat the following steps.
\begin{enumerate}
\item Discard this search if $|U|>K\Delta$. If $b_G(U)\le\tau\Delta^2$,
return $U$ as a candidate.
\item Form the set $A$ of vertices outside $U$ with at least
$\varepsilon\Delta$ neighbors in $U$. If $|A|<\tau\Delta/2$, discard
this search. Otherwise add all of $A$ to $U$.
\end{enumerate}
There are at most $\lceil 2K/\tau\rceil+1$ iterations in any search,
since each enlargement adds at least $\tau\Delta/2$ vertices.
This growth rule uses a simple consequence of small deficit.
When $U$ lies almost entirely in a target $Y$ and $b_G(U)$ is
still large, many edges must lead from $U$ into $Y\setminus U$.
The next two paragraphs quantify this observation simultaneously
for all targets.

\paragraph{One sampling event for all targets.}
There are at most $4m/\Delta$ high vertices. With high probability at most
$8Lm/\Delta^2$ searches start, and every high vertex has at least
$L/4$ marked neighbors. These assertions follow from Chernoff bounds
and a union bound over vertices, using $m\ge\Delta^2/10$. Check the
bound on the number of searches before expanding any neighborhoods.

Fix any target $Y$, even one chosen after marking. Some $v\in Y$ has
at least $\Delta-4R^{5/2}$ neighbors in $Y$ by averaging. Thus $v$ is
high and at most $4R^{5/2}$ of its marked neighbors lie outside $Y$.
In all of $Y$ at most $4R^{5/2}/\varepsilon$ vertices have fewer than
$\Delta-\varepsilon\Delta/4$ neighbors in $Y$, by the deficit bound.
Together these two exceptional counts are less than $L/4$. Hence some
marked neighbor $u\in Y$ is high and satisfies
$|N[u]\setminus Y|\le\varepsilon\Delta/4$.

\paragraph{Growth inside a target.}
In this search we always have $|U\setminus Y|\le\varepsilon\Delta/2$.
Indeed, as long as this inequality holds, each new vertex outside
$Y$ has at least $\varepsilon\Delta/2$ neighbors in $U\cap Y$. The
vertices added outside $Y$ in all such iterations together account
for disjoint edges of $\partial_G Y$. Even including a putative first
violating iteration, their number is at most
$2R^{5/2}/\varepsilon=o(\varepsilon\Delta)$. This proves the inequality
by induction, and implies $|U|<K\Delta$.

Write $e_G(X,Z)$ for the number of edges joining disjoint sets $X,Z$.
At a step with $b_G(U)>\tau\Delta^2$, count the missing incidences
at $U\cap Y$ and at $U\setminus Y$ separately. This gives
\[
\begin{aligned}
 b_G(U)&\le b_G(Y)+e_G(U\cap Y,Y\setminus U)+\Delta|U\setminus Y|\\
       &\le R^{5/2}\Delta+\varepsilon\Delta |Y|
             +\Delta |A\cap Y|+\varepsilon\Delta^2/2 .
\end{aligned}
\]
The terms other than $\Delta|A\cap Y|$ sum to less than
$\tau\Delta^2/2$. Thus the search can always enlarge $U$ until it
finds a candidate. For every target we now have a candidate $V'$
with $|V'\setminus Y|\le\varepsilon\Delta/2=o(\Delta)$.

\subsection{Finding sparse cuts in the double cover}\label{app:cutsearch}

The matching procedure needs a lower bound on cuts in $B_U^*$.
We therefore search in a double cover before deciding which of
the two types of patch to return.

From a candidate $V'$ delete in one step the vertices of induced degree below $.9\Delta$. At
most $10b_G(V')/\Delta$ vertices leave. The remaining graph has minimum degree at least
$.89\Delta$ and deficit at most $11b_G(V')$. Its double cover $D^*$ has at most $2K\Delta$
copies and deficit at most $22\tau\Delta^2$. Write $b^*=b_{D^*,\Delta}$.

We find a dense region by repeatedly cutting off a smaller one.
Start with all copies in $S$ and $a=32\tau\Delta^2$. Throughout the
search, $D^*[S]$ has minimum degree at least $.89\Delta$ and
$b^*(S)\le a$. At a given step put $B=2^{79}a$. We seek a cut with
at most $128B$ crossing edges whose two sides have size at least
$.8\Delta$. If the search finds none, we return $S$. We show below
that, with high probability, every cut of this final set with both
sides of size at least $\Delta/16$ has more than $B$ edges.

\paragraph{Keeping the smaller side.}
Given such a cut, take its smaller side $P$. Since
$b^*(P)\le b^*(S)+128B$, deleting all copies of induced degree below
$.9\Delta$ in one step removes at most $10(a+128B)/\Delta$ copies.
Replace $S$ by the remainder and $a$ by $2^{90}a$. This preserves the
deficit bound since $11(a+128B)\le 2^{90}a$ in the old units.
Each successful step keeps at most half the copies. Starting with
at most $2K\Delta$ copies, the invariant permits at most
$\log_2(4K)$ such steps. Indeed, throughout this range
\[
 a\le 32\tau\Delta^2(4K)^{90}=O(R^{-38})\Delta^2 .
\]
Thus only $o(\Delta)$ copies are deleted, the remaining set is nonempty
and its minimum degree is at least $.89\Delta$. This proves the invariant
by induction and the step bound by the minimum degree.

\paragraph{Finding a cut.}
Use $\ell^2$ independent trials of star contraction%
~\cite{DBLP:conf/focs/ApersEGLMN22} in $D^*[S]$, with fresh coins at
each step. Mark each copy as a leader independently with probability
$\ell^3/\Delta$. Leaders keep themselves. Each nonleader independently
chooses a uniform neighboring leader and joins its group.
Skip a trial if any choice is impossible, if there are fewer than two
or more than $8K\ell^3$ groups, or if a group has size below
$\Delta/(10\ell^3)$. Contract the groups, keeping the edge count
between each pair as its weight. Compute a global minimum cut of this
quotient, using a zero cut if it is disconnected.
If its weight is at most $128B$, use the corresponding cut
of $S$.

Every accepted cut has two large sides. Indeed, the smaller side
has size $q\ge\Delta/(10\ell^3)$ since it contains a group. If
$q<.8\Delta$, its vertices have at least $.09\Delta$ neighbors each
across the cut by simplicity and the minimum degree bound. This would
give $\Omega(\Delta^2/\ell^3)>128B$ crossing edges.

\paragraph{Probability of detection.}
Condition on the state before this step. Suppose a cut of size at most
$B$ with both sides of size at least $\Delta/16$ exists and fix one
before marking the leaders. With high probability each side contains
a leader, there are at most $8K\ell^3$ leaders, and every copy has
between one and $2\ell^3$ neighboring leaders, by Chernoff bounds.
Fix marks satisfying these conditions. Each leader has at least
$.8\Delta$ nonleader neighbors, each choosing it independently with
probability at least $1/(2\ell^3)$. Hence the group size test succeeds
with high probability as well.

Before conditioning on the marks, the neighbor chosen by a nonleader
is uniform among its neighbors conditional on having any neighboring
leader, by symmetry. Counting a failed choice as no move, the expected
number of assignments across the fixed cut is thus at most
$2B/(.89\Delta)$. By Markov's inequality, with constant probability all
tests pass and at most $16B/\Delta$ copies change sides when assigned
to the side of their leader. Both sides remain nonempty and the
resulting quotient cut has weight at most $B+16B=17B$. Thus a minimum
cut succeeds with constant probability per trial. Repetition and a
union bound over the steps and candidates give the required guarantee.

\subsection{Recovering the two types of patch}

The double cover lets us represent a bipartite region by choosing one sign per
vertex~\cite{DBLP:conf/icml/MacgregorS21}. It can also select both copies. We show that one of these two cases
accounts for almost the entire set.

Write $\overline S$ for the image of the returned set under sign
reversal. Consider $I=S\cap\overline S$ and $J'=S\setminus\overline S$.
Every edge between them leaves $\overline S$, so there are at most
$b^*(\overline S)\le a$ such edges. One part therefore has fewer
than $\Delta/16$ copies. Each of its members sends at least
$(.89-1/16)\Delta$ edges to the other part. Delete the smaller part,
losing at most $2a/\Delta$ copies. The surviving graph has minimum
degree at least $.88\Delta$ and deficit at most $3a$.

A cut of the surviving graph extends to the previous set by placing
all removed copies on one shore. Each removed copy can cost at most
$\Delta$ crossing edges. If $I$ remains, identify the copies of each vertex and keep all induced edges, obtaining type~I.
The surviving cover is exactly $B_U^*$, and any cut of $B_U$ lifts to twice as many edges. If
$J'$ remains, use the retained signs for the two sides of type~II. The surviving cover is
isomorphic to $B_U=B_U^*$. Both graphs therefore have at least $(2^{79}-2)a/2$ edges in every
required cut.

Set $\eta=2^{72}a/\Delta^2$. The bounds on $a$ give
$\tau\le\eta\le R^{-24}$ for large $n$. Projection leaves internal
deficit at most $3a\le 2^{-60}\eta\Delta^2$, and the cut bound just
proved is at least $\eta\Delta^2$.

\subsection{Selecting disjoint patches and bounding the cost}
Take a maximal disjoint family of projected sets. If two projected
sets share a vertex, each contains at least $.88\Delta$ of its
neighbors. Since it has at most $\Delta$ neighbors in $G$, the two
sets share at least $.76\Delta$ vertices. For each target the
corresponding candidate gives a projected set of size at least
$.88\Delta$ with only $o(\Delta)$ vertices outside the target.
Either we keep it, or we keep another set intersecting it. In either
case a kept set meets the target in at least $\Delta/9$ vertices.

To find this family, apply the random-priority algorithm of
Section~\ref{sec:prelim} to the intersection graph, with one node per
projected set. We need only the incidences of sets and vertices.
Each vertex records the highest priority among sets containing it.
A set is selected if it wins at all its vertices. Mark the vertices
of selected sets and remove all sets meeting a marked vertex.
Sorting and segmented scans implement each round even if a vertex
belongs to many sets.

For completeness, in the current intersection graph let $d_i$ be
the degree of node $i$. For adjacent $i,j$, node $i$ has highest
priority in the union of their two closed neighborhoods with
probability at least $1/(d_i+d_j)$. This event removes $j$, and
for fixed $j$ the events over neighbors $i$ are disjoint.
Weight the removal of $j$ by $d_j$. Each edge contributes at least
$(d_i+d_j)/(d_i+d_j)=1$ to the expected removed degree sum.
Each removed edge is counted at most twice. Hence the expected
number of edges halves per round, and isolated nodes are always
selected. This gives constant success probability in $O(\ell)$ rounds
per attempt and high probability by the repetition in
Section~\ref{sec:prelim}.

\paragraph{Work and span.}
Each search stores at most $K\Delta$ vertices before an expansion.
Scan their adjacency lists and sort by the other endpoint to count
internal degrees and find $A$, using $\widetilde O(\Delta^2)$ work
per iteration. Check the new size before the next scan.
There are $O(Lm/\Delta^2)$ searches. Each produces at most one
candidate, whose double cover also uses $\widetilde O(\Delta^2)$
work per step. For each quotient, fix a vertex and minimize its
cut to each other vertex, taking the smallest result. This gives
a global minimum cut since every nontrivial cut separates the
fixed vertex from some other vertex. Use the Edmonds--Karp algorithm%
~\cite{DBLP:journals/jacm/EdmondsK72} on each quotient, which has
only polylogarithmically many vertices and weighted links.
All search lengths, trial counts and quotient computations are
polylogarithmic. The number of incidences used for the disjoint
family is at most $K\Delta$ per search. Together these bounds give
$\widetilde O(m)$ work and $\polylog(n)$ span. This
proves Lemma~\ref{lem:patch}.
%
% !TeX root = ../Parallel-Edge-Coloring.tex
\section{Construction of the reserved matchings}\label{app:reserve}

We prove the bounds used in Section~\ref{sec:residual}. Fix the
patches of Lemma~\ref{lem:patch} and the exterior $D$-coloring. A type~I patch has one side $U$.
An omission leaves a vertex deliberately unmatched in one label
as in Section~\ref{sec:inside}.

\begin{lemma}[Coverage and boundary bounds]\label{lem:reserve}
Given the patches and the exterior coloring, we can construct a center set $C$ in the
patches and $w$ pairwise edge-disjoint matchings, grouped as in Section~\ref{sec:framework}. Write $F$
for their union, $J=G-F$, and $a_v$ for the number of matchings missing $v$. Except with probability
$n^{-\Omega(\ell)}$, all the following hold.
\begin{enumerate}[label=\textup{(\roman*)}]
\item Suppose that on each side of a patch at least $\Delta/4$
vertices have closed radius-two neighborhoods of size at most $R^3\Delta$.
The patch then contains at least $R^3/10$ centers. In all cases,
every neighborhood in $G$ contains at most $R^4$ centers and
the closed radius-two neighborhood of any center contains at
most $R^7$ centers.
\item In a patch, $a_v$ is the number of auxiliary edges retained at $v$ plus
the number of omissions there. The former is at most $\min\{h(v),h(v)/4+\ell^2\}$
and the latter is at most one. There are at most $R^{-3}\Delta+2w$ omissions per
patch, and each neighborhood in $G$ contains $o(\Delta)$
omitted vertices. No omitted vertex has an exterior edge to a center. Every internal edge between a center
and a vertex omitted in color $i$ belongs to the group of $i$.
\item At an outside vertex, $a_v\le 1+h(v)$, with strict inequality for neighbors of $C$.
Moreover $a_v\le h(v)/4+\ell^2+1$. In each neighborhood at most $2\xi^2\Delta$
outside vertices have $a_v=1+h(v)$.
\item The exterior portion of $F$ is contained in the union of an edge set $E^*$ and a graph of maximum degree $3\ell^2$. For
every $X$ with $|X|\le R\Delta$ and $b_G(X)\ge R^{5/2}\Delta$, we have $|\partial_{E^*}X|\le
b_G(X)/4$.
\end{enumerate}
The work is $\widetilde O(m)$ and the span is $\polylog(n)$.
\end{lemma}

We prove these bounds in construction order. After sampling we
index the selected labels by $[w]$. The original matchings determine
release times even if their edges are later recolored.

\paragraph{A tail bound for weighted samples.}
For $0\le a_i\le1$ let $X_i$ indicate membership in a sample of rate
$p$, either independent or uniform of size $pN$ among $N$ items.
Put $S=\sum_i a_iX_i$ and $\mu=p\sum_i a_i$. In both cases
\begin{equation}\label{res:weighted}
 \Pr[S\ge u]\le\exp(-u/40)\quad\text{whenever }u\ge 3\mu/2 .
\end{equation}
Any $j$ prescribed items are included with probability at most $p^j$,
also under sampling without replacement. Since $2^a\le1+a$ on
$[0,1]$, expanding the product gives
\[
 \EE 2^S\le\EE\prod_i(1+a_iX_i)
 \le\prod_i(1+pa_i)\le e^\mu .
\]
Apply Markov's inequality and use $\ln 2-2/3>1/40$.

\subsection{Balancing vacancies in the exterior coloring}\label{res:mixing}

As in Section~\ref{sec:outside}, add $h(v)$ auxiliary edges from
each patch vertex $v$ to private leaves. Distinct missing labels
suffice since its exterior degree is at most $\Delta-h(v)$.
The internal minimum degree and disjointness give
$\Delta\sum_U |U|\le4m$, so there are $O(m)$ auxiliary edges.
We balance vacancies simultaneously on neighborhoods and patch sides.

\begin{lemma}[Balancing vacancies]\label{lem:mixing}
Fix polynomially many sets $Z$ of original vertices. Let $\mu_Z$ be
the total number of vacancies in $Z$ divided by $D$. In
$\widetilde O(m)$ work and $\polylog(n)$ span we can recolor the
exterior and auxiliary edges so that, except with probability
$n^{-\Omega(\ell)}$, the number of vertices of $Z$ free in label $i$
is
\begin{equation}\label{res:split}
 \mu_Z+O\bigl(\ell^2\sqrt{\mu_Z}+\ell^4\bigr)
 \qquad\text{for every $Z$ and $i$.}
\end{equation}
\end{lemma}

\begin{proof}
In round $j=0,\ldots,10\ell-1$ pair label $i$ with
$i'=(2^j-1-i)\bmod D$. Leave fixed points of this involution unchanged.
For each pair of distinct labels flip each two-color path independently with
probability $1/2$, leaving cycles unchanged.

\paragraph{Exact averaging.}
If paired counts are averaged exactly, one unit starting at $a$
is uniform after round $j$ on the multiset
\[
 \bigl\{\,\pm a+r \pmod D:0\le r<2^j\,\bigr\},
\]
counting both signs. Round zero gives $a$ and $-a$. At the next
round each position keeps half its mass and reflects the rest,
taking offsets $0,\ldots,2^j-1$ to $2^j,\ldots,2^{j+1}-1$ in
reverse order, even with coincidences modulo $D$. For instance,
with $D=5$ a unit at $1$ splits between $1,4$ and then spreads
equally over $0,1,2,4$.

Residue counts in a consecutive interval differ by at most one.
Thus the final mass per label differs from $1/D$ by at most
$2^{1-10\ell}$. Summing over at most $nD$ initial vacancies gives
error at most $nD\,2^{1-10\ell}=o(1)$ from $\mu_Z$.

\paragraph{Error from path flips.}
Fix a set $Z$ and condition on the coloring before a round.
If the two counts are $a,b$, the new count $c$ for either label
has mean $(a+b)/2$. A vertex free in both labels contributes one
to each, and a vertex free in just one is an endpoint of a path.
A path coin controls at most two such endpoints, so the sum of
squared ranges of its independent path contributions is at most
$2(a+b)$. By Hoeffding's inequality~\cite{DBLP:books/daglib/0035704},
except with probability $\exp(-\Omega(\ell^2))$,
\[
 |c-(a+b)/2|=O(\ell\sqrt{a+b}),\qquad
 \left|\sqrt c-\sqrt{(a+b)/2}\right|=O(\ell).
\]
For the second inequality divide by $\sqrt c+\sqrt{(a+b)/2}$
when $a+b>0$. Take a union bound over the sets, labels and rounds.

On square roots, exact averaging of the counts maps $u,v$ to
$\sqrt{u^2+v^2}/\sqrt2$. Moving each input by at most $e$ moves
the output by at most $e$, by the triangle inequality. Hence the
maximum difference between the actual and ideal square roots
grows by at most $O(\ell)$ per round. After all rounds it is
$O(\ell^2)$. Squaring gives~\eqref{res:split}. Each round uses
list ranking on disjoint edge records. The sets $Z$ occur only in
the analysis.
\end{proof}

Write $\widetilde M_i$ for the resulting matching in label $i$,
including auxiliary edges. We use the lemma on the following sets.

\paragraph{Outside vertices of high degree.}
For every vertex $v$, take the outside neighbors $u$ of $v$ with
$h(u)\le2\ell^2$. Each such $u$ has $\sigma+h(u)$ vacancies,
since all its edges are exterior. The average count on this set
is at most $\Delta(\sigma+2\ell^2)/D$. By~\eqref{res:split}, at
most $R^3$ of these vertices are free in any one label.

\paragraph{Neighbors in patches.}
Let $X_v$ consist of all patch neighbors of an outside vertex $v$.
Put $\lambda=R^{-16}$. Call $v$ \emph{strong} if
$|X_v|\ge\lambda\Delta$, and \emph{weak} otherwise.
Every patch vertex has at least $\Delta/2$ internal neighbors, so
its exterior and auxiliary edges together occupy at most $\Delta/2$
labels. Thus $\mu_{X_v}\ge |X_v|/2$. Since
$\ell^4=o(\lambda\Delta)$, for all strong $v$ and all $i$ we have
\begin{equation}\label{res:available}
 |\{x\in X_v:x\text{ is free in }\widetilde M_i\}|\ge .4|X_v|.
\end{equation}

\paragraph{Patch sides.}
For a patch side $Z$ write $r_Z(i)$ for the number of vertices
occupied by exterior or auxiliary edges in label $i$, and
$f_Z(i)=|Z|-r_Z(i)$ for the number free. We use these counts
also for later palettes. At this stage
\begin{equation}\label{res:initial}
 \sum_{i=1}^D r_Z(i)\le 2^{-60}\eta\Delta^2,\qquad
 f_Z(i)=\mu_Z+O(\ell^2\sqrt{K\Delta}).
\end{equation}
Indeed, at $v$ the occupied count is $\Delta-\deg_{B_U}(v)$,
and the second bound follows from~\eqref{res:split} and
$|Z|\le K\Delta$. In type~II the sums of internal degrees on $P$
and $Q$ are equal. Since a vertex has $\sigma+\deg_{B_U}(v)$
vacancies, it follows that
\[
 \mu_P-\mu_Q=\frac{\sigma}{D}(|P|-|Q|),\qquad
 |\mu_P-\mu_Q|\le K\sigma .
\]

\subsection{Sampling the exterior matchings}\label{res:sample}

Choose a uniform set $I_*$ of $w$ labels without replacement, put
$\rho=w/D$, and let $E^*$ consist of their original edges.
We bound vacancies and sampled boundaries before choosing centers,
so the boundary bound must hold simultaneously for all relevant sets.

\paragraph{Free counts on the two sides.}
For every patch side and every label, \eqref{res:initial} gives
\[
 r_Z(i)\le 2^{-60}\eta\Delta^2/D+O(\ell^2\sqrt{K\Delta})
 \le 2^{-59}\eta\Delta ,
\]
since $\ell^2\sqrt{K\Delta}=o(\eta\Delta)$. In type~II each
$f_P(i)-f_Q(i)$ is within $O(\ell^2\sqrt{K\Delta})$ of a mean of
absolute value at most $K\sigma$. With high probability,
\begin{equation}\label{res:imbalance}
 \left|\sum_{i\in I_*}(f_P(i)-f_Q(i))\right|
 \le wK\sigma+O(\ell^3\sqrt{wK\Delta})\le R^{-4}\Delta .
\end{equation}
Indeed, expose $w$ entries of a uniform permutation. Swapping two
possible next labels couples their completions, so the corresponding
conditional expectations of the sum differ by at most the range
$O(\ell^2\sqrt{K\Delta})$ of one difference. Hoeffding's bound
applied conditionally to the $w$ increments gives failure
$\exp(-\Omega(\ell^2))$, sufficient for a union bound over patches.

\paragraph{Missing labels and auxiliary edges.}
At an outside vertex count the selected labels in which it is free.
At a patch vertex count its selected auxiliary edges. The respective
means are $\rho(h(v)+\sigma)$ and $\rho h(v)$. Both are at most
$(h(v)/4+\ell^2/2)/100$. Thus by~\eqref{res:weighted} each count
is at most $h(v)/4+\ell^2/2$ simultaneously with high probability.

\paragraph{Preservation of boundaries.}
We prove that, simultaneously for all sets in the indicated range,
\begin{equation}\label{eq:pool}
 |\partial_{E^*}X|\le b_G(X)/4
 \qquad\text{if }|X|\le R\Delta\text{ and }b_G(X)\ge R^{5/2}\Delta .
\end{equation}
Fix $X$ in this range and write $b=b_G(X)$.
We will approximate $X$ by a set $Y$ from a fixed family small enough
to use a union bound. Sample each member of $X$ with probability
$\ell^2/\Delta$ independently to form a list $S$. Let
\[
 Y(S)=\{v:|N(v)\cap S|\ge\ell^2/2\}.
\]
There exists a list of size at most $2R\ell^2$ for which $Y=Y(S)$
includes every vertex with at least $3\Delta/4$ neighbors in $X$
and excludes every vertex with at most $\Delta/4$ neighbors in $X$.
Indeed, by Chernoff bounds the probability of violating any of these
requirements or the size bound is at most $(n+1)\exp(-\Omega(\ell^2))$.
This sampling argument is only used to prove existence.

Each $v\in X\setminus Y$ contributes at least $\Delta/4$ to
$b=\sum_{v\in X}(\Delta-\deg_{G[X]}v)$. Each $v\in Y\setminus X$
is incident to at least $\Delta/4$ edges of $\partial_G X$.
Thus $|X\triangle Y|\le 8b/\Delta$. Changing the membership of
one vertex changes the boundary by at most $\Delta$, so
$|\partial_GY|\le9b$.

\paragraph{Sampling matching colors.}
For \emph{every} list of size at most $2R\ell^2$ we have
$|Y(S)|\ell^2/2\le\Delta |S|$, by counting incidences, so
$|Y(S)|\le4R\Delta$. A matching contributes at most one
edge per vertex of $Y=Y(S)$ to its boundary. Apply
\eqref{res:weighted} with weights
$|\partial_{\widetilde M_i\cap E(G)}Y|/(4R\Delta)$. This gives
\[
 |\partial_{E^*}Y|\le
  2\rho|\partial_GY|+R^{5/2}\Delta/8
\]
except with probability $\exp(-\Omega(R^{3/2}))$, since the normalized
threshold is at least twice the mean and at least $R^{3/2}/32$.
There are at most $n^{O(R\ell^2)}$ lists. Since $\ell^3=o(\sqrt R)$,
a union bound gives failure probability $n^{-\Omega(\ell)}$.

For any $X$ as above choose its approximating list. Now each vertex
meets at most $w$ sampled edges, one per matching. Consequently
\[
 |\partial_{E^*}X|
 \le |\partial_{E^*}Y|+w|X\triangle Y|
 \le (18\rho+1/8+8w/\Delta)b\le b/4 ,
\]
since $w/\Delta=o(1)$. This holds even for sets $X$ chosen after
sampling. No lists are computed.

\subsection{Pruning the candidates and identifying repairs}\label{res:sampleC}

\paragraph{Pruning the sample.}
With fresh independent coins, mark each patch vertex of exterior
degree at most $\lambda\Delta$ with probability $R^3/\Delta$.
The set $C_0$ retains marks with at most $R^7$ original marks
in their closed radius-two neighborhoods.

By binomial tails and $|U|\le K\Delta$, with high probability
each neighborhood contains at most $R^4$ marks and each patch
at most $R^5$. Check the former bound before forwarding each
vertex's marked neighbors to its neighbors. Include the marked direct neighbors and the vertex itself if
marked. Sorting and deduplicating the lists gives all pruning
counts in $\widetilde O(m)$ work.

A closed radius-two neighborhood of size at most $R^3\Delta$
has expected mark count at most $R^6$, so with high probability
every marked vertex with such a neighborhood survives. The internal
deficit excludes at most
$2^{-60}\eta\Delta/\lambda=o(\Delta)$ vertices per patch by
exterior degree. Hence a side with $\Delta/4$ or more vertices
having such small neighborhoods retains at least $R^3/10$ marks
with high probability, by a binomial tail bound and a union bound
over sides.

\paragraph{Removing incidences at the candidates.}
Delete all selected exterior and auxiliary edges incident to $C_0$.
Name the resulting matchings $F^0_a$, $a\in[w]$, in increasing order
of the sampled labels. Write $F^0$ for their union.
Every outside vertex has at most $w$ neighbors on selected edges.
Conditional on the coloring and selected labels, the number marked
among them has mean at most $wR^3/\Delta=o(1)$. With high probability
the deletion costs at most $\ell^2/2$ labels per outside vertex.
Combining this with the earlier sample estimate, the number of missing
labels at an outside vertex or retained auxiliary edges at a patch
vertex is at most
\begin{equation}\label{eq:vacant}
 h(v)/4+\ell^2 .
\end{equation}

For a patch side $Z$ and any fixed selected matching, a vertex of $Z$
can lose its edge only if it or its mate was marked. The set of
possible original endpoints has size at most $2K\Delta$ and is
fixed before marking. It contains at most $R^5$ marks with high
probability, so each side loses at most $2R^5$ occupied positions
per matching. In particular, the imbalance in~\eqref{res:imbalance}
increases by at most $4wR^5=o(R^{-4}\Delta)$.

\paragraph{Outside neighbors of candidates.}
Call an outside neighbor of $C_0$ \emph{protected}. We will keep
positive slack at every protected vertex. For every $v,i$ let
$Z_{vi}$ be the set of mates in $\widetilde M_i$ of the matched
outside neighbors of $v$. These sets are fixed before marking and
have size at most $\Delta$. With high probability,
\begin{equation}\label{res:mates}
 \begin{aligned}
 |U\cap\{u:u\text{ has an exterior edge to }C_0\}|
       &\le R^{-12}\Delta &&\text{for every patch }U,\\
 |Z_{vi}\cap\{z:z\text{ is weak and protected}\}|
       &\le R^{-12}\Delta &&\text{for every }v,i .
 \end{aligned}
\end{equation}
Count exterior incidences from marked vertices into $U$ or into the
weak members of $Z_{vi}$. The expected counts are at most
$2^{-60}R^3\eta\Delta$ and $R^3\lambda\Delta$, respectively, by the
internal deficit bound and the definition of weakness. Both means
are $o(R^{-12}\Delta)$. Each marked vertex contributes at most
$\lambda\Delta$. Divide by this quantity and use~\eqref{res:weighted}
with $u=R^4$, then take a union bound. Pruning can only decrease the
counts.

\paragraph{Outside vertices requiring repair.}
Let $S_0$ be the outside vertices with nonpositive slack in $F^0$.
Each such source $v$ requests $(v,a)$ for every missing label $a$.
By~\eqref{eq:vacant} it misses between $1+h(v)$ and $h(v)/4+\ell^2$
labels, so both $h(v)$ and its number of requests are at most $2\ell^2$.

For every vertex $y$ and label $a$, with $L_0=R^5$,
\begin{equation}\label{res:load}
 \begin{aligned}
 |\{(v,a)\text{ requested}:v\in N(y)\}|&\le L_0,\\
 |\{(v,b)\text{ requested}:v\in N(y),\ b\in[w]\}|&\le wL_0\le\xi^3\Delta .
 \end{aligned}
\end{equation}
By Lemma~\ref{lem:mixing}, at most $R^3$ outside neighbors of $y$
with $h(v)\le2\ell^2$ initially miss the sampled label $i$
corresponding to $a$. Any further loss requires a marked mate in
$Z_{yi}$. Its expected mark count is at most $R^3$, hence at most
$R^4$ marks occur for every $y,i$ with high probability. Now
$R^3+R^4\le L_0$, and summing over labels gives the second bound
and $|N(y)\cap S_0|\le wL_0$.

\subsection{Repairing the exterior matchings}\label{res:repairs}

In both stages of Section~\ref{sec:outside} we keep $F^0$ fixed
until all choices are made. An unreserved edge lies outside $F^0$.
We use the same sampling lemma for both stages and for omissions.

\begin{lemma}[Disjoint choices]\label{lem:disjointchoices}
Each request has a list of at least $b$ options. An option consists of
one or two vertices. Each vertex occurs in at most two options of any
one list and at most $L$ options overall. Suppose $\ell^2=o(b)$ and
$\ell^2L=o(b)$. Draw $\ell^2$ uniform options with replacement from each list,
independently across requests and draws. Discard each draw meeting any draw of a different
request. With probability $1-n^{-\Omega(\ell)}$ every request retains
a draw. Moreover, for any polynomial number of sets $A$ fixed before
sampling, the number of distinct vertices drawn in $A$, including those
in discarded draws, is simultaneously at most
\begin{equation}\label{eq:drawload}
  8\ell^2(1+|A|L/b).
\end{equation}
Here and below the number of requests is polynomial in $n$.
\end{lemma}

\begin{proof}
For fixed $A$, count the draws meeting $A$. These are independent
indicators with total mean at most $\ell^2|A|L/b$, by summing over
the occurrences of vertices of $A$. A Chernoff bound gives at most $4\ell^2(1+|A|L/b)$ such
draws except with probability $\exp(-\Omega(\ell^2))$. Counting two
vertices per draw gives~\eqref{eq:drawload}. The bound also holds when omitting
all draws from one specified list.

Fix a list of length $r$ and expose only the other lists' draws. Apply
this last bound to the set of at most $2r$ vertices in the fixed list.
Except with probability $\exp(-\Omega(\ell^2))$, they touch
$O(\ell^2(1+rL/b))=o(r)$ of these vertices. Each touched vertex
forbids at most two options, so at least half the list is still usable.
The conditional probability that all its draws fail is at most
$2^{-\ell^2}$. Take a union bound. Choosing one surviving draw per
request gives disjoint options.
\end{proof}

\paragraph{First stage.}
For a weak source $v$ requesting $a$, list all outside neighbors
$y\notin S_0$ with $vy$ unreserved. The option is $\{y\}$ if
$y$ is free in $F^0_a$ and $\{y,z\}$ if $y$ has a mate $z$.
Exclude the latter option if $z$ is both weak and protected.
Record which vertex is $y$ to insert $vy$ in label $a$ and delete
$yz$ if present. No mate lies in $C_0$.

Starting from degree at least $\Delta-2\ell^2$, we exclude at most
$\lambda\Delta+w+wL_0$ patch neighbors, reserved incidences and
neighbors in $S_0$ in total. Excluded mates lie in $Z_{vi}$ for
the sampled label $i$ corresponding to $a$. By injectivity and
\eqref{res:mates} these cost at most $R^{-12}\Delta$ more choices,
leaving at least $\Delta/2$ options.

\paragraph{Choosing disjoint first-stage options.}
A vertex occurs at most once as $y$ and once as $z$ in one list, by
injectivity of the mate map. For any $y$, at most $wL_0$ requests
have a source adjacent to $y$, by~\eqref{res:load}. For a fixed $z$
and label $a$ there is at most one mate $y$ and at most $L_0$ requests
for $a$ adjacent to that $y$. Thus $z$ also occurs at most $wL_0$ times
over all labels. Use Lemma~\ref{lem:disjointchoices} with
$b=\Delta/2$ and $L=2wL_0$. By~\eqref{eq:drawload}, in each neighborhood
and each patch at most
\[
  8\ell^2(1+4K wL_0)\le R^2\xi^3\Delta
\]
vertices occur in chosen options. The inequality uses
$wL_0\le\xi^3\Delta$ and $\Delta\ge R^{410}$.

\paragraph{Second stage.}
Fix the first-stage choices. For each original strong request and each
displaced strong vertex, let $u$ be the vertex needing label $a$.
Its list consists of vertices $x\in X_u\setminus C_0$ free in $a$
with $ux$ unreserved, excluding all vertices chosen in the first stage. We plan
to insert $ux$ in $a$. By~\eqref{res:available} and the neighborhood
bound just proved there are at least
\[
 .4|X_u|-R^4-w-R^2\xi^3\Delta \ge |X_u|/5\ge \lambda\Delta/10
\]
choices. At a given $x$, at most $wL_0$ lists come from original
strong requests, by~\eqref{res:load}. At most $R^2\xi^3\Delta$ come
from displaced strong vertices, since each was chosen only once in
the first stage. Apply Lemma~\ref{lem:disjointchoices} with fresh
randomness, $b=\lambda\Delta/10$ and $L=2R^2\xi^3\Delta$.
Each patch contains at most
\[
 8\ell^2(1+20K\Delta R^2\xi^3/\lambda)\le \xi^2\Delta/2
\]
chosen vertices, since $\ell^2 K R^2\xi=o(\lambda)$.
The two stages together use at most $\xi^2\Delta$ vertices in any patch.

\paragraph{Coverage and imbalance.}
Execute the changes simultaneously. First-stage options are disjoint,
no intermediate neighbor $y$ is a source, and the second-stage patch
vertices are distinct and avoid all first-stage options. A displaced
source loses a label it held in $F^0$ and requests only labels it
lacked. Thus each inserted edge is distinct and unreserved, and the
matchings remain proper. Extending a path at a displaced strong vertex
gives length at most three. At most $2\ell^2+1$ new edges meet any
vertex.

Every source recovers its original missing labels. Among outside vertices only an unprotected
weak vertex can lose a label without replacement, and only one.
A source has slack $1+h(v)$ after recovery before subtracting any
such loss. Every other outside vertex started with positive slack. Thus outside slack stays nonnegative
and is positive at protected vertices. Only displaced mates can have
zero slack, at most $R^2\xi^3\Delta\le\xi^2\Delta$ per neighborhood.
By~\eqref{eq:vacant} outside vertices miss at most $h(v)/4+\ell^2+1$
labels and patch vertices retain at most $\min\{h(v),h(v)/4+\ell^2\}$
auxiliary edges.

The exterior matchings still avoid $C_0$. Every original edge
they contain belongs to $E^*$ or was added during the repairs.
At most $\xi^2\Delta$ patch vertices per patch participate in the
repairs. A displaced patch vertex in the first stage gains one free
position, whereas an endpoint in the second stage loses one. The
two sets are disjoint. Before the repairs
each side had at most $2^{-59}w\eta\Delta$ occupied positions
and the imbalance was at most $2R^{-4}\Delta$.
Using $\xi^2=o(w\eta)$, we obtain
\begin{equation}\label{res:totals}
 \sum_{i=1}^w r_Z(i)\le 2^{-50} w\eta\Delta,\qquad
 \left|\sum_{i=1}^w \bigl(f_P(i)-f_Q(i)\bigr)\right|\le R^{-3}\Delta
\end{equation}
for each side and each type~II patch, respectively.

\paragraph{Exterior cost.}
Each averaging round uses list ranking on $O(m)$ edges. Isolated
positions need no flip records. Degrees in $F^0$ identify the sources,
each of degree at least $\Delta-2\ell^2$ in $G$. Scanning all $w$ labels
per source therefore costs $O(m)$ work. Scanning each weak source's
neighborhood once per request with sorted lookups costs
$\widetilde O(m)$ since there are at most $2\ell^2$ requests per source.

Index each $X_u$ once. For each second-stage draw take the first
valid choice among $\ell^2$ independent uniform trials from $X_u$,
tested by sorted lookups. At least a fifth are valid, so this simulates
unlimited sampling except with probability $\exp(-\Omega(\ell^2))$
per draw. In both stages a draw survives at a vertex precisely when
the minimum and maximum request identifiers there agree. The sets
$Z_{vi}$ are used only in the proof. Including the temporary coloring,
the work is $\widetilde O(m)$ and the span $\polylog(n)$.

\subsection{Balancing the two sides of a patch}\label{res:side}

In each type~II patch fix $P$ as the side with larger total free
count, breaking ties arbitrarily, and $Q$ as the other. Exchanges
preserve all exterior and auxiliary edges and the number of occupied
labels at every vertex, hence the outside and boundary guarantees
of Lemma~\ref{lem:reserve}.

\begin{lemma}[Signed discrepancy]\label{res:discrepancy}
One can make each $f_Z(i)$ differ from its average over labels by strictly
less than two, and simultaneously make each $f_P(i)-f_Q(i)$ differ from
its average by strictly less than two. The work is $\widetilde O(m)$ and the
span $\polylog(n)$.
\end{lemma}

\begin{proof}
Bisect the labels and pair them across the halves. We require error at most
one from half the total in each row and in the difference of the two rows
of each type~II patch. Make one row for each patch side and a separate
row for each remaining endpoint occurrence. Each two-color path gives a
link between its endpoint rows, possibly a loop. Its flip determines the
two vacancy indicators for the first half. As before, pairs with both
labels present or both absent at a vertex contribute no error.

At each row pair the link ends arbitrarily, leaving one end unpaired
when the degree is odd. We want the two vacancy indicators in each
pair to be opposite, so that their contributions sum to one. This
gives the trails of Section~\ref{sec:prelim}.

\paragraph{Choosing flips on a trail.}
Choose either flip on the first link. At each successive pairing
the preceding indicator determines the flip on the next link.
An open trail satisfies every pairing. After fixing all open trails,
each odd row has one unpaired contribution of $\pm1/2$ relative to
its target. On a closed trail, only the final pairing can fail.
If it fails, its two indicators are both zero or both one, giving
error $-1$ or $+1$ at that single row. Complementing every flip
on the trail changes the sign of this error and affects no other
row total. This also covers a trail consisting of one loop.

\paragraph{Balancing the two sides.}
At each row cancel these whole-unit errors in pairs by choosing
opposite signs. If one remains at an odd row, choose its sign to
offset the unpaired half-unit. Thus every odd row has error of
magnitude $1/2$ and every even row has error zero or one in
magnitude. Each surviving whole unit at an even row has a sign
we can still choose independently.

For paired rows $P,Q$, errors of magnitude at most $1/2$ already
differ by at most one. If just one has magnitude one, give it
the sign of the other nonzero error, using either sign if the
other is zero. If both have magnitude one choose both positive.
The complementary half has the negatives of all errors.

Recurse on both halves. The final errors for individual counts
and their differences are bounded by $\sum_{j=0}^{\log_2 w-1}2^{-j}<2$.
At a common level the palette subproblems use disjoint edge records.
Each propagation step either copies or complements a bit. Sorting,
list ranking and prefix parity thus give the stated costs.
\end{proof}

Consequently, by~\eqref{res:totals}, each color occupies at most
$2^{-49}\eta\Delta$ vertices of each side, including auxiliary edges. In type~II put
$d_i=f_P(i)-f_Q(i)$. The average of the $d_i$ is nonnegative, so strict
discrepancy and integrality give
\begin{equation}\label{eq:balance}
 d_i\ge -1,\qquad \sum_{i=1}^w |d_i|\le R^{-3}\Delta+2w .
\end{equation}
Also $d_i\le 2^{-45}\eta\Delta$. Indeed, the internal degree sums of $P,Q$
are equal, so $\Delta\bigl||P|-|Q|\bigr|$ is bounded by the total internal
deficit. Add the per-color occupancy bound on the two sides.

\subsection{Choosing centers and prescribing incident edges}\label{res:omissions}

Use the centers of Section~\ref{sec:inside}, namely all candidates
in type~I and those on $P$ in type~II. All $w$ labels are free
at every center. In type~I omit one vertex in label $i$ if its
free count is odd. In type~II omit $|d_i|$ vertices on the side
with more free vertices, and none in a tie.
Only omissions on $Q$ can have internal edges to centers in type~II,
and by~\eqref{eq:balance} there is at most one per label. Write $y_i$
for this omission or the type~I omission, when present.

Choose distinct omissions outside $C$, free in their label and
with no exterior edge to $C_0$. For $y_i$ also require every
shifted label $i+j_x$ to be free, using distinct shifts
$1\le j_x\le |C\cap U|\le R^5<2s$ modulo the group size $2s$.
Prescribe $i+j_x$ on each existing internal edge $xy_i$.
The shift permutes labels at $x$, and the shifts at $y_i$ are
distinct and nonzero. Thus each label has at most $R^5$ mandatory
edges per patch, forming a matching on free, nonomitted vertices.
Each returns in the same group as its corresponding omission.

Each request has at least $\Delta/3$ choices. Of at least $\Delta/2$
vertices on its side, at most $R^{-12}\Delta$ have forbidden exterior
contacts, at most $R^5$ are centers, and at most $(R^5+1)2^{-49}\eta\Delta$
fail a required label test. Together these exclusions cost $o(\Delta)$.
By~\eqref{eq:balance} or the type~I bound of $w$, a patch has at most
$R^{-3}\Delta+2w$ requests. Apply Lemma~\ref{lem:disjointchoices}
to single vertices with $b=\Delta/3$ and $L=R^{-3}\Delta+2w$,
so $\ell^2L=o(b)$. As patches are disjoint, \eqref{eq:drawload}
applies across all patches. Every neighborhood contains at most
$8\ell^2(1+3(R^{-3}\Delta+2w))=o(\Delta)$ omitted vertices.

For each of $O(\sum_U |U|)$ requests, $\ell^2$ uniform trials on
its side per draw suffice with high probability. Sorted lookups
test the required labels in $\polylog(n)$ work per trial, giving
$\widetilde O(m)$ work and $\polylog(n)$ span.

\subsection{Completing the matchings in disjoint blocks}\label{res:blocks}

Fix the exterior incidences, omissions and mandatory edges. Remove
occupied and omitted vertices and mandatory endpoints in each
label as in Section~\ref{sec:inside}, leaving
even order in type~I and equal sides in type~II.

Use independent uniform orders for different colors. In type~II
order the sides independently and align blocks of $k_*$ vertices.
In type~I order the vertices, form blocks of size $2k_*$, then
split each into equal halves. In both cases merge short tails
into the preceding block before splitting or matching. Each side
of a block has $k_*\le k\le2k_*$ vertices. Type~I halves are
disjoint and each is marginally uniform.

List internal edges across each block, excluding all mandatory
edges. Sort by unordered endpoints and color, keeping each pair
only in the smallest color claiming it, even if unused there.
We seek a perfect matching in each remaining block.

\begin{lemma}[Block matching]\label{lem:matching}
Except with probability $n^{-\Omega(\ell)}$, every block admits a perfect
matching. These matchings use disjoint original edges and can be found
in $\widetilde O(m)$ work and $\polylog(n)$ span.
\end{lemma}

\begin{proof}
\emph{Conditioning on earlier colors.}
For color $i$ reveal all orders for colors less than $i$. Delete the pairs
they claimed before drawing the order of $i$. At a given vertex each
earlier color can have claimed at most $2k_*$ partners, for every history.
Later colors cannot remove a pair of $i$. This exposure order is used
only in the proof.

In type~II let $B'$ be the resulting bipartite graph for this color.
In type~I take the double cover on the remaining original vertices,
deleting both copies of each forbidden pair. In either case write
$L,R'$ for the two sides of $B'$, each of size $N\le K\Delta$.
The graph assigned to a block is exactly the subgraph of $B'$
induced by its two sampled sides. We have
\begin{equation}\label{res:graph}
 \delta(B')\ge .48\Delta,\qquad
 \sum_{v\in V(B')}(\Delta-\deg_{B'}v)\le 2^{-35}\eta\Delta^2,\qquad
 |\partial_{B'}Z|\ge \eta\Delta^2/2 ,
\end{equation}
where both shores in the last bound must have size at least $\Delta/16$.

Indeed, the occupancy bound, the bounds $-1\le d_i\le2^{-45}\eta\Delta$
and the at most $R^5$ mandatory edges per color remove fewer than
$2^{-41}\eta\Delta$ vertices per side, counting copies on each side in type~I.
In particular there are enough vertices for full blocks. The initial
deficit in $B_U^*$ is at most $2^{-59}\eta\Delta^2$. At each remaining
vertex the mandatory edges over all colors cost at most $w+R^5$ pairs,
since a center uses at most one per label and each omitted vertex is
chosen only once. Including earlier claims, at most $w+R^5+2wk_*$
pairs are forbidden there. Over both sides this costs
$O(K\Delta wk_*)=o(\eta\Delta^2)$, using $wk_*\le\xi\Delta$ and $K\xi=o(\eta)$.
These losses imply the degree and deficit bounds. Extending a cut to
$B_U^*$ by assigning deleted vertices to either shore loses at most one
crossing per deleted edge, proving the last bound by Lemma~\ref{lem:patch}.

\paragraph{Sampling degrees and common neighbors.}
A violation of Hall's condition would give a small cut in the block,
as in the study of Hall witnesses by Goel et al.~\cite{DBLP:conf/soda/GoelKK09}.
We extend such a cut to $B'$ by counting walks of length three. Only counts of common neighbors need
to concentrate.

Fix a block with sides $L_b,R_b$ and let $p=k/N$, $\varepsilon=\xi/K$.
Write $c(u,v)$ for the number of common neighbors in $B'$ of two
vertices on the same side and $c_b(u,v)$ for the number among the
sampled vertices on the opposite side. Include $u=v$, so
$d_b(v)=c_b(v,v)$ counts the sampled neighbors of every vertex of $B'$.
With high probability, simultaneously for all these pairs,
\begin{equation}\label{res:common}
 |c_b(u,v)-p c(u,v)|\le\varepsilon p\Delta,\qquad
 .45p\Delta\le d_b(v)\le 2p\Delta .
\end{equation}
In type~I the two sampled sides are dependent. We fix a block
index and test every pair of original vertices on each side of
$B'$ before conditioning on membership in the block. Each test uses
only the opposite side, which is marginally uniform in both types.
The hypergeometric tail bound is
$\exp(-\Omega(\varepsilon^2p^2\Delta^2/k))\le
\exp(-\Omega(k\xi^2/K^4))$.
Since $\ell^2=o(k_*\xi^2/K^4)$, a union bound over the pairs suffices.
The degree bounds follow
from~\eqref{res:graph}.

For $a\in L$ and $z\in R'$, let $W(a,z)$ count the walks of length
three between them in $B'$, and $W_b(a,z)$ those with both internal
vertices sampled. To count the latter, sum over the first internal
vertex, then exchange the order of summation. By~\eqref{res:common},
\[
 \begin{aligned}
 W_b(a,z)
 &=\sum_{v\in N(a)\cap R_b}c_b(v,z)\\
 &=p\sum_{u\in N(z)}c_b(a,u)\ \pm\ 2\varepsilon p^2\Delta^2\\
 &=p^2 W(a,z)\ \pm\ 3\varepsilon p^2\Delta^2 .
 \end{aligned}
\]
Here neighborhoods are in $B'$. The two errors use
$d_b(a)\le 2p\Delta$ and $|N(z)|\le\Delta$. This calculation
does not require independence between the two sides.

\paragraph{A small cut from a Hall violation.}
Suppose $A\subseteq L_b$ has neighbor set $D\subseteq R_b$ in the block
with $|D|<|A|$. The cut with shore $A\cup D$ has more than
$.45p\Delta$ vertices on each side, since $A$ and $R_b\setminus D$
are nonempty and have no edges between them. Its size $h$ equals
the degree sum of $D$ minus that of $A$. By~\eqref{res:common},
\[
 h\le p\sum_{u\in L_b}(\Delta-\deg_{B'}u)+2k\varepsilon p\Delta .
\]
The sum here equals $k\Delta-\sum_{v\in R'}d_b(v)$. Applying the
degree estimate once more and using~\eqref{res:graph} gives
\[
 h\le(2^{-35}\eta+3K\varepsilon)p^2\Delta^2
 \le 2^{-34}\eta p^2\Delta^2 .
\]

\paragraph{Extending the cut.}
Independently assign each vertex of $B'$, including each sampled
vertex, to the side of a uniformly chosen sampled neighbor. Let $T$ denote
the set assigned to the side of $A\cup D$. Each side has expected size at least
\[
 (.45p\Delta)\,\frac{.48\Delta}{2p\Delta}>\Delta/10,
\]
by counting incidences with its sampled vertices. By Chernoff's bound
both sides have size at least $\Delta/16$ with probability greater
than $1/2$. Hence the expected boundary in $B'$ is at least
$\eta\Delta^2/4$ by~\eqref{res:graph}.

On the other hand, an edge crosses precisely when its endpoints choose
sampled neighbors on different sides. These two choices and the edge
form a walk of length three. For example, if $v$ chooses $a$ in
$A\cup D$ and $u$ chooses $z$ outside $A\cup D$, then $v\in T$ and
$u\notin T$.
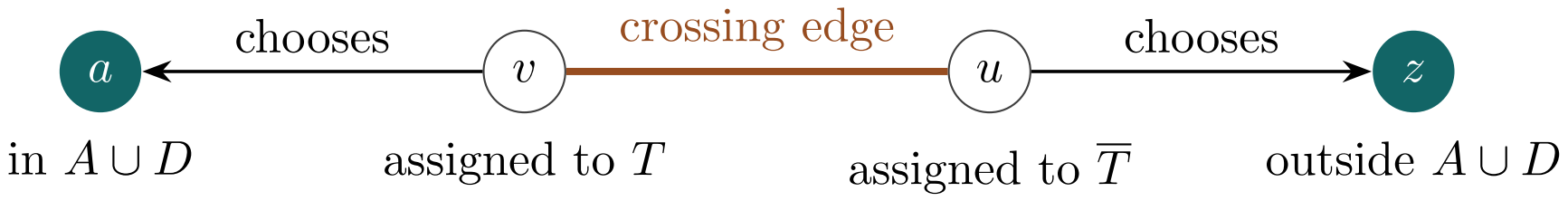
\begin{center}
\begin{tikzpicture}[x=1cm,y=1cm,>=Stealth,font=\small,
 sampled/.style={circle,fill=accent,text=white,minimum size=17pt,inner sep=1pt},
 inner/.style={circle,draw=black!75,fill=white,minimum size=17pt,inner sep=1pt}]
 \node[sampled] (a) at (0,0) {$a$};
 \node[inner] (v) at (3.1,0) {$v$};
 \node[inner] (u) at (6.5,0) {$u$};
 \node[sampled] (z) at (9.6,0) {$z$};
 \draw[->,line width=.68pt] (v)--node[above]{chooses} (a);
 \draw[->,line width=.68pt] (u)--node[above]{chooses} (z);
 \draw[umber,line width=1.5pt] (v)--node[above,font=\small,text=umber]{crossing edge} (u);
 \node[below=2pt of a] {in $A\cup D$};
 \node[below=2pt of v] {assigned to $T$};
 \node[below=2pt of u] {assigned to $\overline T$};
 \node[below=2pt of z] {outside $A\cup D$};
\end{tikzpicture}
\end{center}
Let the sums below range over
$a\in L_b,z\in R_b$ on opposite sides of the block cut.
Each corresponding walk occurs with probability at most
$1/(.45p\Delta)^2\le 5/(p\Delta)^2$. In the block, each such walk
uses one of the $h$ cut edges, which can occupy any of three positions.
With its position fixed, the direction is determined and there are
at most $(2p\Delta)^2$ completions. Therefore
\[
 \begin{aligned}
 \EE|\partial_{B'}T|
 &\le \frac{5}{p^2\Delta^2}\sum W(a,z)\\
 &\le \frac{5}{p^4\Delta^2}
    \left(3h(2p\Delta)^2+3k^2\varepsilon p^2\Delta^2\right)\\
 &\le 60h/p^2+15K^2\varepsilon\Delta^2<\eta\Delta^2/4 ,
 \end{aligned}
\]
since $K^2\varepsilon=K\xi=o(\eta)$. This contradiction proves
Hall's condition, so a perfect matching exists
(see Diestel~\cite{DBLP:books/daglib/0030488-6}).
The estimate is uniform over earlier histories. A union bound covers
all blocks. The walks and the random assignments are only for the proof.

\emph{Cost and disjointness.}
All orders are generated in parallel. The number of participants is at most
$w\sum_U |U|=O(m)$, and there are $O(k_* w\sum_U |U|)$ candidate records.
Sorted lookups check adjacency and mandatory exclusions. Hopcroft and Karp's algorithm~\cite{DBLP:journals/siamcomp/HopcroftK73}
takes time polynomial in $k_*$ in each block. All blocks run in
parallel on disjoint records. Every remaining vertex occurs in exactly
one block per color in which it participates. The priority rule prevents
reuse of any original edge across colors.
\end{proof}

Adjoin the mandatory edges and block matchings to the exterior classes and
discard the auxiliary edges. Each patch vertex now misses exactly the labels of
its retained auxiliary edges and its at most one omission. The exterior incidences at
outside vertices and the prescribed group of every mandatory edge are
unchanged. By the pruning bound in Appendix~\ref{res:sampleC}, a patch
satisfying part~(i) has enough survivors on every side, including
the one eventually selected. The omission bounds of
Appendix~\ref{res:omissions} give part~(ii), and the exterior
estimates for parts~(iii) and~(iv) are unchanged. This proves
Lemma~\ref{lem:reserve}.
%
% !TeX root = ../Parallel-Edge-Coloring.tex
\section{Parallel extension with one group of reserved colors}\label{app:stars}

We prove the request count, contact bound and probability of agreement
used in Section~\ref{sec:round} to establish Lemma~\ref{lem:restore}.
Write $J_0$ and $\mathcal D$ for the graph and palette before the round.
A spoke $xu$ joins a current center $x$ to a leaf $u$ private to $x$
by disjointness of the closed neighborhoods. We call colors in
$\mathcal D$ old and those released this round new.

\paragraph{The degree condition at the leaves.}
Allowing degree $|\mathcal D|$ at the leaves can prevent completion. In a five-cycle, color four consecutive
edges alternately with two colors and take one endpoint of the hole as
center. Release two matchings partitioning a four-edge path in the
complementary five-cycle of $K_5$. The nine resulting edges cannot fit
in four color classes of size at most two.

\subsection{Requests and reversible fans}\label{star:requests}

At each leaf choose a missing old color. The degree bound
$\deg_{J_0}(u)\le |\mathcal D|-1$ guarantees a choice even
on a colored edge. At $x$ draw an arrow from each spoke to the spoke of
its chosen color, or to a sink named by that color if $x$ lacks it.
Create one sink per distinct missing color requested by an arrow at $x$. Place a token on each
uncolored edge.
No arrow enters a hole. To \emph{rotate} along a simple directed list
starting at a hole, give each spoke the color of its successor and leave
the last edge uncolored. The arrows certify that the leaves can receive these
colors, and the set of colors used at $x$ stays fixed.

Record the following operations from the initial coloring, separately in
each weak component of the arrows. Ignore components without tokens.

\paragraph{Components with one token.}
Follow its arrows. If they reach a sink, rotate to the last spoke and
request a direct fill with the sink color. Otherwise let $xu_0$ be the first
spoke on the cycle, let $xy$ be its predecessor on the incoming path, and
write $xu_0,\ldots,xu_t$ in cycle order. There are no self-loops since a
leaf lacks its chosen color. Rotate to $xy$. Both $y$ and $u_t$ lack the
color $\beta$ of $xu_0$, so move $\beta$ to $xy$. This produces a
\emph{reversible fan} with
\begin{equation}\label{star:fan}
 \begin{gathered}
 xu_0\text{ uncolored},\qquad xu_i\text{ of color }c_i,\qquad
 u_{i-1}\text{ missing }c_i\quad(1\le i\le t),\\
 u_0\text{ and }u_t\text{ both missing }\beta .
 \end{gathered}
\end{equation}
The distinct $c_i$ avoid $\beta$. Moving each $c_i$ to $xu_{i-1}$
moves the hole to $xu_t$ and reversing the moves restores it
(Figure~\ref{fig:fan}). In either orientation, $c_i$ is missing at
the other of its two possible leaves, called its \emph{alternate leaf}.
This gives the choice in Section~\ref{sec:round-requests}.

\paragraph{Components with multiple tokens.}
For $k\ge2$ tokens, delete one cycle arrow if necessary to get a tree
directed to a root. At each node pair the incoming tokens in a fixed order,
passing up one leftover precisely when the subtree token count is odd.
A token starts at its own node. When two tokens meet, stop their paths
at the two children immediately below their common parent. These last leaves lack
the same old color $\beta$, the color of the parent edge or the label of the sink.
Only a continuing token uses the parent itself. Thus the retained paths
are disjoint, and rotating along them gives two holes whose leaves both
lack $\beta$. Ignore a possible unpaired token at the
root. This gives $\lfloor k/2\rfloor\ge k/3$ pairs of holes.

The subtree parities determine locally which child, if any, continues at a
node. Sorting children and using tree sums, pointer doubling and list ranking
therefore constructs all the lists in parallel. Their total length is at
most the number of spokes. Execute the recorded rotations and the moves
of $\beta$ in the one-token cycles. At each center these operations use
disjoint sets of spokes and preserve the used colors. Perform the direct
fills. Their colors are distinct at a center because equal sinks were merged.

Each reversible fan and each pair of holes obtained above defines one
recoloring request. Its two candidate leaves are $u_0,u_t$ in the fan
case and the leaves of the two holes otherwise.
At each center assign the requests distinct missing old colors
$\alpha$. There are enough since the current degree, counting holes, is
at most $|\mathcal D|$. If $\alpha=\beta$ for a pair of holes, fill one
immediately and leave the other for a later round. In a fan, $\beta$ is
already used at $xy$. Each remaining request has a \emph{primary mark}
$\alpha$ missing at $x$ and two \emph{end marks} $\beta\ne\alpha$ missing
at its private end leaves. Its internal colors, if any, avoid both marks.
For $b_0$ immediate fills and $f$ remaining requests, the component counts
give
$b_0+f\ge\lambda/3$, proving~\eqref{eq:request-count}. All these fills and rotations use only old colors.

\subsection{Scheduling recoloring requests}\label{star:visits}

\paragraph{Separating the old colors.}
Start all old colors on one side. Give them distinct $\ell$-bit identifiers
and group the $f$ requests of~\eqref{eq:request-count} by the last
position where $\alpha$ and $\beta$ differ. Process positions in order.
At position $j$, switching every color with bit $j$ equal to one
interchanges the separated and unseparated requests of group $j$.
A parallel count tells us which choice separates at least half.
Later switches move both colors of each such request together or
leave both fixed. Thus at least $f/2$ requests end up separated.
Name the sides $A,B$ so that at least $f/4$ requests have
$\alpha\in A$ and $\beta\in B$, and retain these requests.

\paragraph{Visits to pairs of blocks.}
As in Section~\ref{sec:round}, form blocks of at most $s$ colors
in label order on each side and visit all block pairs in fixed order.
Release $L_A,L_B$ and their matchings once before the visits. Each
retained request is pending until its block pair is visited or an
earlier visit discards it. We maintain that $\alpha$
is missing at its center and $\beta$ at both leaves. A pair of holes
keeps both holes, and a fan retains one orientation of~\eqref{star:fan}
with each internal color missing at its alternate leaf.

At a nonempty visit fix the injections into $L_A,L_B$ and orient
\emph{all} pending fans by independent fair coins. This preserves
the invariant. Each due request proposes the components of its
three marks in their respective old--new pairs. For a proposed
component with old color $a$, record a contact with every pending
request, including a proposer, for which the component
\begin{itemize}
 \item uses the edge currently carrying the internal color $a$ in the request's fan or contains the
 missing slot for $a$ at its alternate leaf, or
 \item contains a primary or end mark of color $a$.
\end{itemize}
Count missing slots even at isolated vertices. A flip can affect a
fan color only at its occupied spoke or alternate leaf, so these
tests cover every way to invalidate a pending request.

\subsection{Conflict bounds and selection of requests}\label{star:contacts}

\begin{lemma}[Contact bound]\label{star:bound}
Conditionally on the state and injections before a visit's orientations,
with probability at least $1/2$ every proposed component contacts
at most $16\ell$ distinct requests, including its proposers.
\end{lemma}

\begin{proof}
We trace paths in both directions as in Giliberti et al.%
~\cite{CoRR:abs-2611-38343}, counting contacts even with later requests.

Fix an old color $a$ and its assigned new color. The new matching is
fixed. For the old matching, only the positions of $a$ inside pending
fans are random. In each such fan, the edge of color $a$ joins its
center to one of two possible leaves, chosen by a fair coin. The
other leaf lacks $a$. For this fixed pair the choices concern distinct
centers and disjoint pairs of leaves.

Fix a start vertex and a first color. Without checking whether the start
is an endpoint, follow alternating edges until a color is missing or
a vertex would repeat. Expose a fan's coin only on a query that needs it.
Whenever we traverse a random edge from a leaf to its center, we have
passed a fresh fair test. Indeed, a previous query of $a$ at either
candidate leaf would have terminated the trace or visited the center.
A query of $a$ at the center would also have visited it. No other query
can reveal this coin. The next test, if reached, is determined before
its coin is exposed. The probability of passing at least $r$ such tests
is therefore at most $2^{-r}$.

A proposed component has a missing slot, so it is an isolated vertex
or a path. Each random edge on a path is traversed toward its center
in one of the two directions. The component's two missing slots account for
at most four more contacts, by privacy of leaves
and distinct primary marks at a center. More than $16\ell$ contacts
therefore require at least $8\ell-4$ successful tests in one direction.
A union bound over every possible start, pair and first color gives
failure at most $2nq^2\,2^{-(8\ell-4)}<1/2$.
This includes endpoints that depend on the orientations.
\end{proof}

\paragraph{Selecting requests.}
Try up to $\ell^2$ independent orientations from the same saved
state, testing Lemma~\ref{star:bound} before executing any flip.
Conditional on the state, all trials fail with probability at most
$2^{-\ell^2}$.

Compute component identifiers for each color pair and vertex,
including required singletons. Register both positions of each
relevant internal color and each mark at its vertex. Removing
duplicate component--request pairs counts each proposer once per
proposed component through its own mark. Only after checking the counts
do we expand each proposal into at most $16\ell$ contacts. Sort the resulting pairs of distinct due requests and remove
duplicates to obtain the conflict graph. This takes $O(m\ell)$
records since each old color has only one partner.
Marking executed components in the same records identifies later
requests to discard.

For $k>0$ due requests the selection rule of Section~\ref{sec:round}
with $D_0=48\ell$ accepts $g\ge k/(8D_0)$ and discards at most
$D_0g$ later requests. Use the maximal independent set procedure of
Section~\ref{sec:prelim}. Each accepted request's own flips transfer
its marks without touching its internal colors. Since the accepted requests form an independent set, no other
accepted request contacts them. Shared components flip only once. Surviving later requests are untouched. Subsequent
exchanges involve only new colors, and rotations use only accepted
spokes and preserve the colors at each center. Thus the invariant
holds at the next visit and unfilled holes stay at their centers.

\subsection{Making the two color indices agree}\label{star:align}

For a visit with $g>0$ accepted requests, set $L=\log_2 s$,
$L_+=\max\{1,L\}$ and $B_0=8L_+$. Draw a uniform sample $S$ of
$a_0=\lceil g/(64L_+^2)\rceil$ requests once per trial.
We bound how many can coordinate their decisions at all $L$ bits.

\paragraph{Classes and retirements.}
At the current bit pair indices differing only there, separately
within $L_A$ and $L_B$. A flip permutes missing slots, also at
an isolated vertex where we simply swap the two slots. On each
list form an incidence graph by joining each active request to the
two-color component of each mark, retaining parallel incidences. Components are keyed
by color pair. As in Lemma~\ref{lem:finishpairs}, paths and isolated
vertices have two missing slots and cycles have none, so this
incidence graph has maximum degree two.

Each connected component of the incidence graph is a class.
A common decision within each class keeps both leaf marks equal. Each center class contains at most two
requests since each request has degree one there. On the leaf list
order any path or cycle with $r>B_0$ requests by traversal, breaking
ties by fixed identifiers. Remove every $B_0$th request node and
also the last if there is a remainder. This retires at most
$2r/B_0$ requests on this list alone and leaves at most $B_0$ per
class even on a cycle. No original edge changes. All these choices
use only the state of the list in question.

\paragraph{Pairing classes.}
A sampled request pairs its two classes if it remains active on
the leaf list and is the only sample in each class. Test uniqueness
on the center list using all of $S$, including requests retired
on the leaf list. No class is paired twice. Apply the coin rule
of Section~\ref{sec:round} with an independent fair coin for each
pair. For equal bits flip both classes or neither. For unequal bits
flip one class or the other. Both outcomes give agreement. Unpaired classes flip independently with probability
$1/2$. A collision does not retire a request. A request paired
at every bit finishes with equal indices since later flips
preserve earlier bits.

\paragraph{Independence on each list.}
Fix $S$ and the full history up to the current coin tosses.
Within either list, every class uses a different fresh fair coin,
possibly with its outcome reversed. Thus the decisions on that list
are independent fair bits, whatever the pairing between lists.
Each list forms its next classes and retirements from its own state
alone. Induction shows that the sequence of classes and retirements
on either list separately is independent of $S$. The two sequences
can be dependent. We only add their expected collision counts.

\paragraph{Counting successes.}
At most $2Lg/B_0\le g/4$ requests retire, so at most $a_0/4$
sampled requests retire in expectation. At each bit a request shares a class with at most one other
request on the center list and at most $B_0-1$ on the leaf list. This gives at most $LgB_0$ ordered pairs of distinct
requests sharing a class, counting repetitions across bits.
Condition on each list's class history separately. For $g>1$ a
given pair is sampled with probability
\[
  \frac{a_0}{g}\frac{a_0-1}{g-1}
  \le\frac{a_0}{g}\frac{1}{64L_+^2},
  \qquad a_0-1=\left\lfloor\frac{g-1}{64L_+^2}\right\rfloor .
\]
For $g=1$ there are no pairs. Summing the two expectations gives
at most $LgB_0(a_0/g)/(64L_+^2)\le a_0/8$ sampled ordered pairs.

Each sampled request that misses a pairing either retires or occurs
first in such a pair. Thus at most $3a_0/8$ fail in expectation.
By Markov's inequality, with probability at least $1/4$ at least
$a_0/2$ finish with equal indices. This is automatic for $L=0$.
Keep the first success in $O(\ell^2)$ independent trials from the
state after the proposed flips, reusing the same colors. The
failure probability is $n^{-\Omega(\ell)}$.

\paragraph{Recoloring after agreement.}
Keep the successful requests. For each final color pair compute its
components and choose a leaf outside the component of the center
as in Section~\ref{star:finish}. Any required rotations use only old
colors and preserve these components. The primary slots are distinct
because every exchange permuted slots, and leaf slots are private.
Lemma~\ref{lem:finishpairs} fills at least $a_0/3\ge g/(192\ell^2)$ holes.

\subsection{Cost and failure probability of a round}\label{star:sum}

Each edge participates in at most one color pair at a time.
List ranking, sorting and segmented counts on edges, requests and
marked slots implement the component operations, cuts and class
decisions. Including selection and retries, a visit costs
$\widetilde O(m)$ work and $\polylog(n)$ span. Since $q/s$ is
polylogarithmic, these bounds hold over all visits. The conditional
failure bounds hold at every valid state, so a union bound gives
$n^{-\Omega(\ell)}$ failure per round, as used in the proof of
Lemma~\ref{lem:restore} in Section~\ref{sec:round}.

\subsection{Edge coloring at small maximum degree}\label{sec:small}

For $\Delta<R^{410}$, the palette size $q=\Delta+1$ is polylogarithmic.
We use the scheduling principle of Karloff and Shmoys~\cite{DBLP:journals/jal/KarloffS87}. The vertices of
an independent set in the square of the graph have disjoint neighborhoods for fan rotations.
Start with all edges of $G$ uncolored and all $q$ colors active. In an iteration
with $\lambda>0$ holes, nominate one endpoint per hole and keep one
nomination per nominated center. The set $X$ of these centers has size at
least $\lambda/q$. Take a maximal independent set in $G^2[X]$, where
distances are measured in the full graph $G$. Each closed neighborhood
in the square has size at most $1+\Delta^2\le q^2$, so at least
$\lambda/q^3$ centers survive.

At each selected center follow the arrows from the chosen hole alone. Other holes have
no incoming arrows, so the one-token construction applies. If at least half
the choices are direct, carry out those rotations and fills. Otherwise form
the reversible fans for the cyclic choices, assign missing center colors and
keep a most frequent ordered pair $(\alpha,\beta)$. This retains at least
$\lambda/(2q^5)$ fans. Compute the components of this pair after forming
the fans. Move each hole to the leaf outside the center's component as in
Section~\ref{star:finish}. All these rotations avoid the common pair,
so the components stay fixed. Lemma~\ref{lem:finishpairs} fills at least
$\lambda/(3q^5)$ holes.

There are $O(q^5\ell)$ iterations since $m<2^{2\ell}$. Enumerating
length-two walks and sorting suffices to construct the square. Including
the independent sets and fan operations, each iteration costs
$m\operatorname{poly}(q,\ell)$ work and $\operatorname{poly}(q,\ell)$
span. This branch uses no reserved matchings.
%
% !TeX root = ../Parallel-Edge-Coloring.tex
\section{Finite-precision solution of grounded Laplacian systems}\label{app:solver}

Rounding in~\eqref{eq:mainflow} requires simultaneous accuracy
at all vertices. We analyze the parallel elimination method of
Sachdeva and Zhao~\cite{DBLP:conf/spaa/SachdevaZ23}, using the
input graph's $n$ and $\ell$ throughout.

\begin{lemma}[Grounded solver]\label{lem:solver}
Let $M$ be the Laplacian obtained by grounding one vertex of a connected
loopless multigraph on at most $n+1$ vertices. The input lists its
$p\le n^{O(1)}$ unit edges, counting parallel edges separately. For a dyadic
vector $b$ of polynomial magnitude and polylogarithmic bit length per
entry, a randomized PRAM with logarithmic-bit words computes a dyadic
vector $\widehat x$ satisfying
\[
 \norm{\widehat x-M^{-1}b}_\infty\le 2^{-10\ell^2}
\]
with failure probability $n^{-\Omega(\ell)}$, work $\widetilde O(p+1)$ and
span $\polylog(n)$.
\end{lemma}

\begin{proof}
Exact elimination can join every pair of neighbors. We limit the
number of edges by letting each current edge generate at most one
edge at the next level. The sampled graphs approximate successive
Schur complements and give an approximate inverse that reduces the
error by a constant factor per iteration.

Assume the system is nonempty. Each column in~\eqref{core:combined}
gives one unit edge, possibly to ground. Keep parallel edges separate.
Set $h=\ell^3$ and store each conductance $c_e$ on the grid $2^{-h}$,
so walks use integer weights $2^h c_e$. Write $s_e=1/c_e$ for resistance.

\subsection{Elimination by sampling walks}\label{sol:elimination}

\paragraph{Energy and resistance.}
For conductances $c_e$ and ground value zero the energy is
$\en_M(x)=\sum_{e=uv}c_e(x_u-x_v)^2$. Initially
\begin{equation}\label{sol:scales}
 n^{-O(1)}\norm{x}_2^2\le\en_M(x)\le n^{O(1)}\norm{x}_2^2 .
\end{equation}
For the lower bound apply Cauchy--Schwarz along a path of length
at most $n$ from each vertex to ground, then sum over vertices. The maximum weighted degree
gives the upper bound. The Schur complement on terminals minimizes
energy over the other coordinates, keeping ground fixed. Thus the
lower bound persists, as does the upper bound by extension by zero.

For $b_{uv}=e_u-e_v$ with $e_{\rm ground}=0$, effective resistance is
\[
 R_M(u,v)=\max_{x\ne0}\frac{(x_u-x_v)^2}{\en_M(x)}
          = b_{uv}^{\top}M^{-1}b_{uv}.
\]
The identity follows by Cauchy--Schwarz in the energy inner product,
with equality at $M^{-1}b_{uv}$ for $u\ne v$. Minimizing the
denominator preserves terminal resistances under elimination.
A direct edge of conductance $c$ gives $R_M(u,v)\le1/c$.

For the triangle inequality put $z=M^{-1}b_{uv}$. The equation
at ground follows by balance. All vertices except $u,v$ average
their neighbors' values with conductance weights. By connectivity
and the positive injection at $u$, the minimum is attained at $v$.
Thus $b_{uv}^\top M^{-1}b_{vw}=z_v-z_w\le0$, giving the inequality
on expanding the quadratic form for $b_{uw}=b_{uv}+b_{vw}$.

To limit each edge's energy contribution as in resistance-based
sparsification~\cite{DBLP:journals/siamcomp/SpielmanS11}, split each
unit edge into $r=2^{\lceil8\log_2\ell\rceil}$ parallel edges of
resistance $r$. Their conductances $1/r$ sum to one and lie on the
grid for large $n$. This preserves $M$ using $\widetilde O(p)$ records.
Write $R_0=R_M$. The original unit edge gives $R_0(u,v)\le1$, hence
\begin{equation}\label{sol:piece}
 R_0(u,v)\le s_e/r \qquad(e=uv).
\end{equation}

\paragraph{Choosing the vertices to eliminate.}
Among $N>0$ nonground vertices, mark each independently with
probability $1/16$. Retain in $F$ the marked vertices sending at
most a quarter of their conductance to marked vertices. Conditional
on a mark, the expected fraction is at most $1/16$ by looplessness.
Thus Markov's inequality gives $\EE|F|\ge3N/64$. Since $|F|\le N$,
we obtain $|F|\ge N/64$ with constant probability. Report failure
if $\ell^2$ independent attempts fail. This gives $O(\ell)$ levels.
The terminals $C$ are all vertices outside $F$, including ground.

\paragraph{At most one output per input edge.}
Run independent walks from both ends of every edge $e$, choosing
edges proportionally to conductance. Each walk stops at its first
vertex in $C$, immediately if it starts there. Discard coincident
terminals. Otherwise join the walks through $e$ and sum the
resistances, counting all occurrences including $e$. For sum $s$,
the ideal output joins the terminals with conductance $1/s$.
Store $2^{-h}\lfloor 2^h/s\rfloor$, discarding zeros. This leaves
at most $pr$ records per level. By~\eqref{sol:piece} and the
triangle inequality along the walk, $R_0(u,v)\le s/r$ for its
terminals. Rounding down only raises resistance, preserving
\eqref{sol:piece} at the next level.

For example, eliminating $x$ from a unit path $u,x,v$ gives
conductance $1/2$. Each of the $2r$ records reaches the opposite
terminal with probability $1/2$ and then contributes $1/(2r)$,
giving the same conductance in expectation.

\paragraph{Expected conductance for a general walk.}
Condition on the stored graph and $F$. For unlimited walks let $Y$
be the ideal grounded output matrix before rounding. To show
that $\EE Y$ is the Schur complement onto $C$ with ground deleted,
fix distinct terminals $u,v$. For a walk
$W=(x_0,e_1,x_1,\ldots,e_k,x_k)$ from $u$ to $v$ with all
internal positions in $F$, set
\[
 w(W)=\frac{\prod_{i=1}^k c_{e_i}}
              {\prod_{i=1}^{k-1}\deg_c(x_i)},\qquad
 s(W)=\sum_{i=1}^k s_{e_i},
\]
where $\deg_c$ is total incident conductance. The sum of $w(W)$ is
the Schur complement conductance between $u,v$. Indeed, the eliminated
block is $A=D-T$ with $D$ diagonal and $T$ the internal weighted
adjacency matrix. The row sums of $D^{-1}T$ are at most $1/4$, so
\[
 A^{-1}=\sum_{j\ge0}(D^{-1}T)^jD^{-1}.
\]
In the Schur complement each term gives the walks with $j$ internal
edges, in addition to the direct edges from the terminal block. This
expansion also holds with the ground row and column present.

When occurrence $e_i$ generates $W$, the walks follow the prefix
backwards and the suffix forwards. This has probability $w(W)s_{e_i}$,
since only $c_{e_i}$ is omitted. Repeated occurrences of the same
record give disjoint events because orientation from $u$ to $v$
and the length on the $u$ side identify the occurrence. Thus $W$
contributes in expectation
\[
 \sum_{i=1}^k w(W)\frac{s_{e_i}}{s(W)}=w(W).
\]
All terms are nonnegative. Summing, including terminal pairs with ground,
also determines the diagonal of the grounded matrix.

\subsection{Accumulated error in the Schur complements}
Use $\varepsilon=\ell^{-2}$. Write $M_j$ for the current grounded matrix,
$M_0=M$, and $S_j$ for its Schur complement at level $j$. We require
$(1-\varepsilon)S_j\preceq M_{j+1}\preceq(1+\varepsilon)S_j$ whenever variables
remain. If all previous comparisons hold, minimizing comparable energies
over the same variables shows that $M_j$ lies between $(1-\varepsilon)^j$ and
$(1+\varepsilon)^j$ times the exact Schur complement of $M$ on the current
vertices. These factors stay in $[0.9,1.1]$ for large $n$. Hence
$R_{S_j}(u,v)\le 2R_0(u,v)$ for every terminal pair.

Each independent ideal output of resistance $s$ contributes
\[
 \frac{(x_u-x_v)^2}{s}
 \le \frac{R_{S_j}(u,v)}{s}\en_{S_j}(x)
 \le \frac{2}{r}\en_{S_j}(x).
\]
Since $\EE Y=S_j$, equation~\eqref{eq:chernoff} with tolerance
$\varepsilon/2$ gives
\[
 (1-\varepsilon/2)S_j\preceq Y\preceq(1+\varepsilon/2)S_j
\]
except with probability $2n\exp(-r\varepsilon^2/24)$.

Rounding costs at most $2^{-h}(x_u-x_v)^2$ per output, even if
we discard the edge. Since $(x_u-x_v)^2\le2\norm{x}_2^2$,
\[
 0\preceq Y-M_{j+1}\preceq 2pr\,2^{-h}I
 \preceq (\varepsilon/2)S_j .
\]
The last inequality follows from~\eqref{sol:scales} and the
comparisons at earlier levels, which imply
$S_j\succeq n^{-O(1)}I$. This proves the desired comparison for the
stored matrix. Summing the probabilities of a first failure over
all levels gives $n^{-\Omega(\ell)}$. In particular every nonempty
system remains connected to ground on this event. Check connectivity
before continuing and report failure if the check fails.

\paragraph{Sampling and storing an edge.}
Choose a uniform integer below the sum of incident weights $2^h c_e$
and locate the edge by prefix sums. A walk exceeds $\ell^2$ steps
with probability at most $4^{-\ell^2}$, since each step stays in
$F$ with probability at most $1/4$. Each integer draw fails with
probability at most $2^{-\ell^2}$ by Section~\ref{sec:prelim}.
Couple to the ideal walks until the first exhausted limit and take
a union bound over polynomially many walks and draws. This keeps
the expectation and concentration estimates unconditional on length.

Stored positive conductances stay in $[2^{-h},1]$ since no output
exceeds its input conductance. Sum the reciprocals for at most
$1+2\ell^2$ occurrences exactly, then round the reciprocal of that
sum down by integer division. Even the product of all denominators
uses $O(\ell^2h)$ bits. Only the rounded value is retained.

\subsection{Solving with the approximate inverse}
First consider exact arithmetic. Write the blocks of $M_j$ on eliminated
and retained coordinates as $A_j,B_j,B_j^\top,D_j$. Completing a square
gives
\[
 \en_{M_j}(u,v)
 =\en_{A_j}(u+A_j^{-1}B_jv)+\en_{S_j}(v),\qquad
 S_j=D_j-B_j^\top A_j^{-1}B_j .
\]
Define $P_j$ by keeping the first term and replacing the second by
$\en_{P_{j+1}}(v)$, with the second term absent at the last level.
Adding the same nonnegative square preserves any comparison with lower
factor at most one and upper factor at least one. Induction from the
last level therefore accumulates at most one factor $1\pm\varepsilon$ per
level, giving $0.9M\preceq P_0\preceq1.1M$. Eliminating the first
block in the system with matrix $P_j$ and right-hand side
$\binom{f}{g}$ gives the solution $\binom{u}{v}$ via
\[
 y=A_j^{-1}f,\qquad
 v=P_{j+1}^{-1}(g-B_j^\top y),\qquad
 u=y-A_j^{-1}B_jv .
\]
There is one recursive call, omitted when $u$ is the last block.

Starting at zero, iterate $x\gets x+P_0^{-1}(b-Mx)$. To measure
the error $e$ in energy norm, write $z=M^{1/2}e$, so
$\norm{z}_2^2=\en_M(e)$. One step sends $z$ to
$(I-M^{1/2}P_0^{-1}M^{1/2})z$. Inverting the comparison above gives
\[
 \tfrac{1}{1.1}I\preceq M^{1/2}P_0^{-1}M^{1/2}\preceq\tfrac{1}{0.9}I .
\]
The symmetric error matrix therefore has eigenvalues between
$-1/9$ and $1/11$. Thus one exact step reduces the energy norm
of the error by a factor of at least nine. We next bound the
effect of approximate block solves.

\paragraph{Solving a diagonal block.}
By~\eqref{sol:scales} and the level comparisons, each $M_j$ and its
principal blocks have eigenvalues in $[n^{-O(1)},n^{O(1)}]$.
Thus $A_j^{-1}$ and all blocks have polynomial operator norm
in the maximum norm, since restriction cannot increase the Euclidean
operator norm and changing norms costs at most a factor $\sqrt n$.

Round each diagonal entry of $A_j$ up to the next power of two
(or leave it unchanged if already a power of two) to form $H$.
Starting at zero, repeat $y\gets y+H^{-1}(f-A_j y)$ for $h$ steps.
Multiplication by $H^{-1}$ is a binary shift. By the choice of $F$,
the off-diagonal absolute row sum is at most a quarter of the diagonal.
Thus $I-H^{-1}A_j$ is nonnegative with row sums at most
$1-(1-1/4)/2=5/8$. The operator error is at most
$(5/8)^h\norm{A_j^{-1}}_\infty=n^{O(1)}2^{-\Omega(h)}$.

\paragraph{Error in one application of the inverse.}
Let $Q$ implement $P_0^{-1}$ with these block solves. With one
recursive call per level, the computation is a product of $O(\ell)$
linear maps, carrying saved vectors and counting each block solve
as one map. Every map has polynomial norm and error at most
$n^{O(1)}2^{-\Omega(h)}$. Replacing one map at a time, the other
factors amplify each error by at most $n^{O(\ell)}=2^{O(\ell^2)}$.
Hence
\[
 \|Q-P_0^{-1}\|_\infty
 \le 2^{O(\ell^2)}2^{-\Omega(h)}=2^{-\Omega(\ell^3)} .
\]
At every outer iteration compute $b-Mx$ using the original unit
edges of $M$, so the residual is exact. The update $x\gets x+Q(b-Mx)$
has error map
$I-QM=(I-P_0^{-1}M)+(P_0^{-1}-Q)M$.
By~\eqref{sol:scales} the second term has norm $o(1)$ also in the
energy norm of $M$. The first has norm at most $1/9$ there, so
the implemented step contracts by a factor at most $3/4$.
After $h$ steps the maximum-norm error is at most
$n^{O(1)}(3/4)^h\le 2^{-10\ell^2}$ for sufficiently large $n$.

\subsection{Precision, work and span}
In a sparse product, multiplying by fixed binary coefficients and
aligning denominators adds at most $O(h+\ell)$ fractional bits.
Summing polynomially many terms adds $O(\ell)$ integer bits.
With $O(h^2\ell)$ successive products and additions across the inner and
outer iterations at all levels, exact intermediate values therefore
use only polylogarithmically many bits.

Each level uses at most $pr$ records. Sorting, prefix sums and
indexed reads implement connectivity checks, sparse products and
simultaneous walk queries. The bit lengths, including those of $b$,
and the bounds on levels, trials, walk lengths and iterations are
polylogarithmic. Thus the work is $\widetilde O(p+1)$ and the span
is $\polylog(n)$.
\end{proof}

\end{document}